%% file: Article.tex
\documentclass[aps,pra,reprint,amsmath,amssymb,nofootinbib,longbibliography,floatfix]{revtex4-2}
\input{preamble}
\hypersetup{pdftitle={Exponential Predictive Advantage of Qubits over Bits},pdfauthor={Anubhav Chaturvedi}}
\begin{document}\frenchspacing
\title{Exponential Predictive Advantage of Qubits over Bits}
\authorblock
\begin{abstract}
A learner that keeps $q$ qubits after training can outscore the best learner with $2^{q/2}$ classical bits by exponentially many correct answers on average, although its gain in accuracy at any specified step is exponentially small. Both learners train on the same classical data and answer yes-or-no questions without feedback. We draw the questions independently from a known distribution common to all labelling rules and training samples. Four classical bits per qubit suffice to keep the gain in accuracy below one third at any one step. Keeping the expected lead below one third of an answer over the whole test takes order $2^q$ bits in the worst case. Over finite problems and test lengths, the supremum of the lead over $m$ bits is of order $\sqrt{2^q/(m\ln m)}$ for $q\le m\le 2^{(1-\varepsilon)q}$ and fixed $0<\varepsilon<1$. On a linear classification task the quantum learner attains this order in $2^q-1$ questions by probing one direction of its register at a time, even if the classical learner knows the weights before choosing what to store. If we fix the problem and give both learners the same fixed memory dimension, even the optimal total lead tends to zero as the test grows.
\end{abstract}
\maketitle

\section{Prediction after training}\label{intro}

Two learners train on the same classical sample, each with unrestricted use of a quantum computer. When they give up access to the sample, one keeps $q$ qubits and the other $m$ classical bits. The quantum learner can wait for the question before deciding how to measure its register~\cite{KMR}, but must answer the next question with what remains.

The quantum learner's \emph{lead} is its expected total score minus the best classical score. When $m=q$, the qubits can hold the classical learner's message. Why can't the learner keep an early lead by switching strategies? Even a correct answer can destroy the information needed to choose the right message.

In a finite problem $\mathcal P$, a rule $R$ and sample $s$ have a known joint law. We draw $N$ questions $X_t$ independently from a known distribution common to all $(R,s)$. Both learners know $N$. At step $t$ each uses only $t$, its memory and $X_t$ to answer $Y_t$ and update its memory, without feedback. Any history it retains counts towards its memory limit.

The expected score at step $t$ is $A_t=\Pr[Y_t=R(X_t)]$ or, more generally, $A_t=\E g(R,X_t,Y_t)$ for $0\le g\le1$. With $M=2^m$ classical memory values the best single score $C_M$ is attainable at every step. Updates cannot improve it since the learner could simulate the earlier steps during training and keep the resulting value.

\begin{theorem}\label{many}\pdfbookmark[2]{Theorem 1. The lead over m bits}{jump-many}
As $q\to\infty$, uniformly for $q\le m\le 2^{(1-\varepsilon)q}$ with fixed $0<\varepsilon<1$, the supremum of the lead over finite problems and test lengths satisfies
\begin{equation}\begin{aligned}
G(q,m)&=\sup_{\mathcal P,N,\text{strategies}}\sum_{t=1}^N(A_t-C_{2^m})
\\&=\Theta_\varepsilon\!\left(\sqrt{\frac{2^q}{m\ln m}}\right).
\end{aligned}
 \label{exponent}
\end{equation}

For large $q$ and $m\ge c_0\,2^q$ with $c_0$ absolute,
\begin{equation}
 \ln\frac1{G(q,m)}=\Theta\!\left(\frac{m}{2^q}\right).
 \label{tail}
\end{equation}
For any sequence $m=m(q)\ge q$, $G(q,m)$ tends to zero if and only if $m/2^q\to\infty$.
\end{theorem}

\input{law}

Against $\lfloor 2^{q/2}\rfloor$ bits our classifier earns order $2^{q/4}/\sqrt q$ extra correct answers in $d=2^q-1$ questions (Fig.~\ref{fig:law}). It can sustain a mean gain of order $2^{-3q/4}/\sqrt q$ per question because each question probes just one random direction of the register.

The classifier grows with $q$. If we hold the problem and the common memory dimension fixed, the optimal total lead vanishes as the test grows (Theorem~\ref{fixed}).

A quantum message can be exponentially shorter when the question depends on the data~\cite{GKKRW} or admits many answers~\cite{BYJK}. In the latter case matching $q$ qubits at fixed accuracy can require order $2^q$ bits~\cite{ADGG}. For independent questions with a unique binary answer the exponential cost comes from counting errors over the whole test (Sec.~\ref{binarytest}).

Quantum memory can help during training on quantum systems~\cite{Chen} or classical data~\cite{Zhao}. Some quantum models can predict classically after training~\cite{Shadows}, whereas measuring quantum data in advance can limit learning~\cite{MeasureFirst}. Kretschmer \emph{et al.}~\cite{KGD} found a memory advantage in sampling scored by linear cross-entropy. Here both learners can use quantum computation during training, which isolates the value of the state they keep.

\subsection*{How the lead accumulates}

In our classifier the weights and the entries of a question are $d$ signs each. The label is positive when their scalar product exceeds a threshold $\theta$. Without information about the weights the best answer is negative, with a bias of order $\theta/\sqrt d$ in its favour. Even given the weights before choosing its $m$ bits, the classical learner benefits from a positive answer only when the evidence outweighs this bias.

The quantum learner can use much weaker evidence. It stores its estimates in $d$ amplitudes and reserves one level as a reference. With full transfer, probing one direction reduces the coherence with the reference by a fraction $1/d$ on average. After $d$ questions a fraction $(1-1/d)^d\to1/e$ remains.

If the probability of a positive answer without a signal is $u^2$, interference earns order $u/\sqrt d$ while the bias costs order $u^2\theta/\sqrt d$. Taking $u$ proportional to $1/\theta$ gives a gain of order $1/(\theta\sqrt d)$ per prediction. For $\theta$ a sufficiently large multiple of $\sqrt{m\ln m}$, the classical learner can reverse the bias so rarely that its gain is negligible even on this scale. Summing over $d$ questions gives the order in Eq.~\eqref{exponent}.

For the converse, the classical learner can run the test during training because it knows how the questions are drawn. It prepares the quantum state and tries the strategy on questions it draws itself. The entire history of this \emph{rehearsal} is one measurement outcome. The $q$-bit index of an entry on a shared random list suffices to reproduce its distribution (Lemma~\ref{lem:advance}).

The classical learner can also measure the state left after the rehearsal. Following its eigenvalues bounds the lead by order $\sqrt{2^q}$ (Sec.~\ref{root}). The sharper bound in Eq.~\eqref{exponent} follows by encoding information about this state together with the history (Sec.~\ref{construct}).

With $m<q$ the lead is unbounded. The learner can store a uniform $q$-bit word in $D=2^q$ orthogonal states. With fewer messages some words share a message and differ on at least one bit, so a uniform bit request carries a positive error probability at every step. For $m\ge q$, writing $z_+=\max(z,0)$, we obtain the growth rate in Fig.~\ref{fig:law},
\begin{equation}
 \log_2(1+G(q,m))=\tfrac12(q-\log_2 m)_++O(\log q).
 \label{allrates}
\end{equation}
At a fixed positive ratio $m/2^q$ the lead stays of order one. Between this regime and Eq.~\eqref{exponent}, the exact order remains open, in particular near $m=2^q/q$. Table~\ref{tab:lead} summarizes the bounds, with $G(q)=G(q,q)$.

\begin{table}[!tb]
\caption{\label{tab:lead}Largest expected total lead over $m$ bits, with $D=2^q$ and rounding implicit. Here $a$ exceeds an absolute constant. Roman numerals refer to the supplement. The fifty-qubit lower bound uses $16(2^{50}-1)$ questions.}
\centering
\begin{tabular}{@{}l@{\enspace}l@{\enspace}l@{}}
\toprule
Classical bits $m$ & Total lead $G(q,m)$ & Source\\
\midrule
$m<q$ & Unbounded & Sec.~\ref{intro}\\
$q$ & $\Theta(\sqrt{D/(q\ln q)})$ & Eq.~\eqref{exponent}\\
$\sqrt D$ & $\Theta(D^{1/4}/\sqrt q)$ & Eq.~\eqref{exponent}\\
$D$ & $\Theta(1)$ & Suppl.~\ref{sec:linearbits}\\
$aD$ & $2^{-\Theta(a)}$ & Eq.~\eqref{tail}\\
\midrule
$q=m=50$ & $169\,000<G(50)<26\,353\,642$ & \ref{sec:finiteD}, \ref{more:fifty}\\
\bottomrule
\end{tabular}
\end{table}

\subsection*{Repeated prediction on a fixed problem}

Given $s$, we write $g_s(x,y)=\E[g(R,x,y)\mid s]$ for the expected score of answer $y$ on question $x$. A classical message specifies a table $b$ with score $u_s(b)=\E_X g_s(X,b(X))$. The learner chooses its $M$ tables before training and stores the index of a best one for $s$. Thus
\[
 C_M=\max_{b_1,\ldots,b_M}\E_s\max_j u_s(b_j).
\]
A shared random choice cannot improve on its best realization. Even in an optimal collection, two tables can tie on the same sample until the question arrives. If training reveals $01$ and either bit is equally likely to be requested, the two constant answers tie. Each question favours just one of them.

When the two memory dimensions are equal to $D$, we write $C=C_D$. The largest lead on $\mathcal P$ after $N$ questions is
\begin{equation}
 J_N(\mathcal P,D)=\sup_{\text{strategies}}\sum_{t=1}^N(A_t-C),
 \label{net}
\end{equation}
where the quantum encoding, measurements and updates may depend on $N$. Orthogonal states can store the classical index, so $J_N\ge0$.

\begin{theorem}\label{fixed}\pdfbookmark[2]{Theorem 2. The lead on a fixed problem}{jump-fixed}
For every fixed finite problem and memory dimension there is a constant $\kappa\ge0$ such that
\begin{equation}
 J_N=\frac{\kappa(\mathcal P,D)}{N}+o(1/N).
 \label{vanish}
\end{equation}
The coefficient $\kappa$ is positive exactly when two tables in some optimal collection tie for best on the same sample $s$ but give different scores $g_s$ on some question $x$. Both $s$ and $x$ must have positive probability. Otherwise $J_N=O(e^{-pN/4}/N)$, where $p$ is the least positive question probability. If the optimal collection is unique up to permutation and each supported sample has a unique best table in it, $J_N=0$ for all sufficiently large $N$.
\end{theorem}

A learner can store a superposition of the tied indices and tilt its measurement by a small angle $\phi$ towards the answer favoured by the question. Interference gives a gain linear in $\phi$. On samples stored as definite indices the same tilt selects the wrong index with probability of order $\phi^2$, which can spoil all $N$ answers. Balancing the gain against this cost gives an angle, and a lead, of order $1/N$.

\subsection*{Two bits in one qubit}\label{qrac}

The word $01$ is one of four equally likely samples when training reveals two independent fair bits~\cite{QRAC}. Each question asks for one bit with equal probability. The same analysis applies to two mutually unbiased balanced Boolean functions of a uniform string~\cite{MUB}, since averaging the encodings at fixed values of the functions preserves every score.

\input{square}

With one bit of memory the learner can choose between the two constant tables. On $00$ and $11$ it is always right, while on $01$ and $10$ the tables tie. The average accuracy is $3/4$. No two tables can do better since they match at most two words exactly.

The qubit encodes $00,11$ in orthogonal states and $01,10$ in their normalized sum and difference (Fig.~\ref{fig:one}). Measuring along the requested axis scores $a=\cos^2(\pi/8)$ initially. Repeating this answer scores $a$ on words with equal bits and $1/2$ on the other two. Thus the expected total after three questions is $2a+1/2<9/4$, already below the classical score.

The learner can protect its later predictions by rotating the $00,11$ basis through $\phi$ for the first bit and $-\phi$ for the second. It repeats the outcome thereafter. On $01,10$ the first accuracy rises to $(1+\sin 2\phi)/2$ and either answer is right half the time on later questions. On $00,11$ a wrong choice costs all $N$ predictions. The mean lead is $\sin(2\phi)/4-N\sin^2\phi/2$, largest at $\tan(2\phi)=1/N$.

A less disturbing measurement can do better on two questions~\cite{Mohan}, and other strategies beat $3/4$ at every step of a test of any length fixed in advance~\cite{BC,SKD}. For these two fair bits, however, measuring only on the first question already gives the optimal leading coefficient,
\begin{equation}
 \frac{\sqrt{N^2+1}-N}{4}\le J_N=\frac{1}{8N}+O(N^{-3}).
 \label{twoasym}
\end{equation}
To bound what a second measurement could add, we use the relation between random access and nonlocal correlations~\cite{CPH}. Writing the word as $(a,a\oplus i)$, the answer to question $j\in\{0,1\}$ is $a\oplus ij$, as in the Clauser--Horne--Shimony--Holt (CHSH) game~\cite{Silva,CHSH}.

For this correspondence to work, the qubit should reveal nothing about the parity $i$~\cite{POM,CFW}. If $\bar w$ is obtained by flipping both bits of $w$, we average $\rho_w$ with the complementary preparation $\Id-\rho_{\bar w}$~\cite{SC}. For each question the two effects for opposite answers sum to $\Id$, so averaging over the four words leaves each $A_t$ unchanged. The two states of either parity now average to $\Id/2$, so a measurement on half of an entangled pair can prepare either ensemble. We use this construction to derive Dong's bound on successive CHSH values~\cite{Dong} and prove Eq.~\eqref{twoasym} (Supplemental Material, Sec.~\ref{sm:two-bits}). Even with unlimited memory after the first question, positive gains sum to at most $(\sqrt2-1)/4$, which the first question alone can reach.

A small change to the question distribution removes the tie~\cite{Biased}. If the first bit is requested with probability $1/2<r<1$, storing it and guessing the other scores $(1+r)/2$, the classical optimum. Either guess is optimal, so several collections attain this score. A qubit helps at every finite $N$, with
\begin{equation}
 J_N\sim\frac{(1-r)^{2N}}{4rN} .\label{unequal}
\end{equation}
The learner encodes the second bit in a small Bloch component $\beta$ perpendicular to the first. It reads the first bit on request and guesses the second until the last round. Reading $\beta$ then helps only if every request was for the second bit. Balancing a gain proportional to $\beta(1-r)^N$ against a cost of order $Nr\beta^2$ explains the exponent $2N$ in Eq.~\eqref{unequal} (Supplemental Material, Sec.~\ref{sm:two-bits}).

\section{Why the lead vanishes on a fixed problem}\label{finite}

The calculation for $01$ used only that the tables tie on average and the question sometimes breaks the tie.

For a tied sample $s$ of probability $\pi_s>0$, the learner stores the equal superposition of the two indices. Let $d_x$ be the difference of the two scores at $x$. Tilting by $\phi$ towards the better answer earns $|d_x|\sin(2\phi)/2$ over a fair choice of index. After that first answer the learner stores the observed index in the original basis. Since the tables tie on a fresh question, either choice is optimal thereafter.

Every other sample uses a definite best index. The rotation changes it with probability at most $\sin^2\phi$, at a cost of at most $N$ answers. Thus, with $a=\pi_s\E_x|d_x|>0$,
\[
 J_N\ge\max_\phi\left\{\tfrac a2\sin(2\phi)-N\sin^2\phi\right\}
 =\frac{\sqrt{N^2+a^2}-N}{2}.
\]
In particular $\kappa\ge a^2/4$ once the limit in Eq.~\eqref{vanish} is established.

For the converse, a learner may apply any quantum instrument at each step. For each question the completely positive maps associated with its answers sum to a trace-preserving map. The classical learner can run these same instruments during training, starting with the trained state $\rho_s$ and drawing questions of its own.

\begin{lemma}\label{lem:advance}\pdfbookmark[2]{Lemma 1. A measurement before the question}{jump-lem-advance}
A prediction that uses only the fresh question and the outcome of a measurement made on the trained state before that question arrived scores at most $C$.
\end{lemma}

A measurement made in advance can have many more than $D$ outcomes. Nevertheless, by Frenkel and Weiner~\cite{FW}, its statistics can be reproduced by choosing one of $D$ entries on a shared random list. The list is independent of the sample. The encoder uses $s$ to choose an index and the decoder uses the corresponding outcome to answer the question (Fig.~\ref{fig:sim}). Some fixed list scores at least as well as the average, so only the index has to be stored. As in the communication task of Rout \emph{et al.}~\cite{Wires}, the receiver needs no input to select an entire answer table. Here shared randomness suffices where their model also allows shared entanglement.

\input{simulate}

Earlier questions can influence later predictions, unlike in the model of Monr\`as, Sent\'is and Wittek~\cite{MSW}. Even so, the probability of any complete history $H_t=(X^t,Y^t)$ is linear in $\rho_s$ and these probabilities sum to one. The entire history therefore qualifies as a single outcome in Lemma~\ref{lem:advance}.

After observing $H_t$, the learner can choose the best table for that history. We denote its expected score on a fresh question, averaged over histories, by $V_t$. With no history $V_0=C_1$. Ignoring a new observation is always possible, so $V_{t-1}\le V_t\le C$, where the upper bound follows from Lemma~\ref{lem:advance}.

If the fresh question matches the last rehearsed one, the learner can repeat $Y_t$. For uniform questions the chance of a match is the same for every question. For a general law $p_x=\Pr[X=x]$, we retain a match with probability $p/p_x$, where $p$ is the smallest positive $p_x$. Now every question has the same chance $p$ of using the rehearsed answer. Otherwise the learner uses its best table given $H_{t-1}$. The resulting score is $pA_t+(1-p)V_{t-1}$, so
\begin{equation}
 V_t-V_{t-1}\ge p(A_t-V_{t-1}).
 \label{repeat}
\end{equation}
Since $V_t\le C$, the positive part of $A_t-C$ is at most $(p^{-1}-1)(V_t-V_{t-1})$. These increments telescope. Thus even if we add only the gains and forgive all losses, the sum $P$ of the gains is at most $1/p$.

If there are $k$ possible questions and $r$ possible answers, tracking the questions separately gives a bound without $p$ (Supplemental Material, Sec.~\ref{more:repeat}),
\begin{equation}
 P\equiv\sum_t(A_t-C)_+
\le \left(1-\frac1r\right)\frac{N(k-1)}{N+k-1},
 \label{table}
\end{equation}
where $z_+=\max(z,0)$. A losing step can be omitted by including its average update in the preceding operation or in the preparation if it comes first. Conversely, extending a shorter test cannot reduce $P$. Thus the largest $P$ in Eq.~\eqref{table} equals $\max_{n\le N}J_n$, whereas the lead in Eq.~\eqref{net} includes the losses at the prescribed length $N$.

\subsection*{What the second half requires of the first}

A learner can always tie the classical score. We therefore consider only strategies whose losses sum to at most $P$. We can also assume $D\ge2$ and $C_{D-1}<C$. Otherwise the memory is trivial or adding any table to an optimal collection of $D-1$ tables gains nothing. In the latter case the collection already attains the best score available from the full sample.

Suppose we ask for an answer table twice, once from the history of the first half of the test and once from the history of the second half alone. Both must score nearly $C$, yet the second half starts with only the memory left by the first. Losing even one of the $D$ classical indices would lower the optimum to $C_{D-1}$. We will use the two tables to find $D$ states that can still be distinguished at the midpoint.

We split the test after $\ell=\lfloor N/2\rfloor$ questions and rewrite Eq.~\eqref{repeat} as
\[
 C-V_t\le(1-p)(C-V_{t-1})+p\,(C-A_t)_+ .
\]
A loss at step $t$ contributes to successive deficits with weights $p,p(1-p),\ldots$ whose sum is one. The midpoint deficit is no greater than its average over the second quarter because the deficits never increase. In this average the initial deficit contributes $O(e^{-pN/4}/N)$ by the geometric series and the losses contribute $O(P/N)$. We write $C-V_\ell=O(\eta)$ with
\[
 \eta=\frac{P+e^{-pN/4}}N .
\]
By Eq.~\eqref{repeat} the gains after the midpoint sum to at most $(C-V_\ell)/p=O(\eta)$, so only gains in the first half remain. A rehearsal of the second half alone, applied to the state that the first half leaves behind, has the same deficit $O(\eta)$ at its end.

\emph{Finding the indices.} Each half reports a table. We arrange their joint outcomes in an array, resolving the first instrument into Kraus operators $K_i$ and the second measurement into rank-one effects $f_jf_j^\dagger$. Each row and column carries a table label, which may recur. The entry $(i,j)$ has effect $u_{ij}u_{ij}^\dagger$ on the initial memory with $u_{ij}=K_i^\dagger f_j$. At most $D^2$ rows and $D$ columns per table suffice.

The list in Lemma~\ref{lem:advance} selects $D$ entries from this array. Two entries in the same row would leave at most $D-1$ distinct choices for the first table, and two in the same column would do the same for the second. Both events must be rare. Indeed, either repetition costs at least $C-C_{D-1}$ in the corresponding list optimum, and each deficit is $O(\eta)$.

The reason this tells us about the state is the way the list is drawn~\cite{FW}. The probability of a set of $D$ entries is the squared modulus of the determinant of their vectors. The effects sum to the identity, so these probabilities sum to one. Two distinct entries $u,v$ occur together with probability $\|u\|^2\|v\|^2-|u^\dagger v|^2$, the squared area they span. Thus this area squared is $O(\eta)$ within each row and within each column.

Since the number of choices is bounded, some $D$ entries have determinant bounded away from zero in modulus. We denote their unit directions by $x_r$ and their positions by $(i_r,j_r)$. The row estimate places each $u_{i_rj}$ within $O(\sqrt\eta)$ of the line through $x_r$. Its coefficient on that line is $y_r^\dagger f_j$, with $y_r=K_{i_r}x_r$. These $y_r$ have norms bounded below by the norms of the selected entries. Since the selected lines are separated, the column estimate now gives
\[
 |y_r^\dagger f_j|\,|y_s^\dagger f_j|=O(\sqrt\eta)
 \quad(r\ne s).
\]
Summing over $j$ gives $y_r^\dagger y_s=O(\sqrt\eta)$. After normalization the $y_r$ are therefore within $O(\sqrt\eta)$ of an orthonormal basis.

This basis also works on branches outside the selected rows. For any $i$, the column estimate places $(f_j^\dagger y_r)u_{ij}$ within $O(\sqrt\eta)$ of the line through $x_r$. Summing over $j$ gives the same for $K_i^\dagger y_r$. Consequently each midpoint basis projector, pulled back through the first half, has trace only $O(\eta)$ off its corresponding line. Each effect is at most the identity, and their traces sum to $D$. Hence they identify the $D$ test states $x_r$ with individual error $O(\eta)$. These test states probe the channel. They need not occur in training.

\emph{Counting changes of index.} We can test the memory at any earlier step $t$ by evolving it to the midpoint and making the same measurement. If the effects pulled back in this way are $M_j^t$, the observable $T_t=\sum_j jM_j^t$ gives the mean label. Each evolved test state still gives its own label with probability $1-O(\eta)$. At zero error the $D$ states in dimension $D$ form a basis, with the $M_j^t$ its projectors. By compactness, for small $\eta$ the uniform mixture $\mu_t$ of the evolved states is at least $\Id/(2D)$ and the ordered eigenvalues of $T_t$ are within $1/4$ of their labels.

A change of index means a transition between different labels in the successive eigenbases. To count these transitions without counting any disturbance twice, we use the second moment $W_t=\tr(\mu_t T_t^2)$. On test state $j$ this moment lies between the square of the mean label and the mean of the squared label, both $j^2+O(\eta)$. Thus $W_t$ varies by only $O(\eta)$. Including $\sqrt{p_x}$ in each step operator $K$, we have $\sum_K K^\dagger T_{t+1}K=T_t$. Expanding the square gives
\[
 W_{t+1}-W_t=\sum_K\tr(\mu_t Z_K^\dagger Z_K),
 \quad Z_K=T_{t+1}K-KT_t .
\]
Each off-diagonal entry of $K$ occurs in $Z_K$ multiplied by an eigenvalue difference of magnitude at least $1/2$. Hence $a_t^2=\sum_K\sum_{i\ne j}|K_{ij}|^2\le8D(W_{t+1}-W_t)$. Summing through the first half gives $\sum_t a_t^2=O(\eta)$.

\emph{Why a gain requires a change of index.} If we discard the off-diagonal entries of the state in the basis at $t$, its diagonal is a distribution on $D$ classical indices and the score is at most $C$. A coherence between $i$ and $j$ contributes to an answer probability through
\[
  \langle i|K^\dagger K|j\rangle=\sum_k\overline{K_{ki}}K_{kj}.
\]
For $i\ne j$ no output index $k$ equals both inputs. Every term therefore contains an amplitude for changing index. Cauchy--Schwarz bounds the gain by $O(a_t o_t)$, where $o_t$ is the sample average of the Hilbert--Schmidt norm of the off-diagonal part of the entering state.

The answers themselves reduce $o_t$. On a step with positive gain the diagonal strategy must score within $O(a_t)$ of $C$. Any two indices must then give appreciably different answer distributions on some question. Otherwise one index could serve for both, contradicting $C_{D-1}<C$. When no index changes, a coherence is multiplied by $\sum_K K_{ii}\overline{K_{jj}}$. Cauchy--Schwarz within each answer bounds its modulus by the mean overlap of the two answer distributions, the sum of the square roots of corresponding probability products averaged over questions. This is at most a fixed $\lambda<1$ on steps with positive gain and at most one otherwise.

Restoring the off-diagonal amplitudes adds at most $O(a_t)$ to $o_{t+1}$. These additions sum to $O(\sqrt{N\eta})=O(1)$ because $P\le1/p$. Summing the changes in $o_t$ therefore bounds $(1-\lambda)\sum_{A_t>C}o_t$ in the first half by a constant. Since $o_t\le1$, the same holds with $o_t^2$.

The early gains now sum to $O(\sqrt\eta)$ by Cauchy--Schwarz applied to $a_t o_t$, while the later ones sum to $O(\eta)$. Substituting for $\eta$ gives
\begin{equation}
 P^2=O\!\left(\frac{P+e^{-pN/4}}N\right).
 \label{quadratic}
\end{equation}
Solving Eq.~\eqref{quadratic} gives $P=O(1/N)$. Sections~\ref{sec:rate} and \ref{sec:prefix} of the Supplemental Material give $J_N\le K(k,r,p)(C-C_{D-1})/N$ for $D\ge2$ uniformly in the training law. Section~\ref{general} allows continuous data when $C-C_{D-1}$ stays bounded away from zero.

Suppose now that all tables tied for best within any optimal collection give the same score on each question for the tied sample. We draw a table independently for each index from the diagonal decoder. Two indices can give different scores only if the collection is suboptimal or one index is a worse choice for the sample. The deficit $L_t$ of the diagonal strategy below $C$ accounts for both losses. Positivity bounds the coherence with a worse index by the square root of its probability. Combining this with the bound on changes of index gives, for $\Delta_t=W_{t+1}-W_t$,
\[
 A_t-C\le -L_t+O\big(\sqrt{L_t\Delta_t}\big)\le O(\Delta_t).
\]
The details, including ties with different answers of equal score, are in Sec.~\ref{sec:ties} of the Supplemental Material. Since the $\Delta_t$ telescope, the early gains sum to $O(\eta)$, which yields the exponential bound of Theorem~\ref{fixed}.

When both the collection and the assignments are unique, the same classical strategy stays optimal under small changes of the question frequencies. On typical tests, any error in identifying the assigned table then incurs a strict loss proportional to that error. On atypical tests the possible gain is bounded by a constant times the same error. As atypical tests become rare the loss dominates, giving exact equality for all sufficiently large $N$ (Supplemental Material, Sec.~\ref{sec:ties}).

\emph{The coefficient.} Suppose the learner makes a final measurement after $T$ questions and keeps one of $D$ indices. Let $f_T(h)$ be the largest lead so far if the resulting table loses at most $h$ per later question relative to $C$. Then $f_T(h)\le J_N+(N-T)h$. Taking $N$ of order $1/\sqrt h$ shows that $f_T(h)=O(\sqrt h)$. For fixed $T$ the optimization is semialgebraic, so the bounded ratio $f_T(h)/\sqrt h$ has a limit $\alpha_T$ at zero. Maximizing the leading terms gives
\[
  \max_{h\ge0}\{\alpha_T\sqrt h-(N-T)h\}
 =\frac{\alpha_T^2}{4(N-T)}.
\]
An index measurement at any later time can be made at $T$ by composing it with the intervening averaged updates. The contraction of coherence bounds what this replacement loses. Keeping the quantum state longer can improve the coefficient of $1/N$ by at most $c a^T$ for some $a<1$, so $\kappa=\lim_{T\to\infty}\alpha_T^2/4$ (Supplemental Material, Sec.~\ref{sec:prefix}).

\section{How much one measurement reveals}\label{root}

The proof so far relied on seeing the same question twice. In Theorem~\ref{many} the number of possible questions is unrestricted and a repeat may be very unlikely. Even then the learner can use its rehearsal to estimate the distribution of the next answer.

Given $H_{t-1}$ and $X_t$, the classical learner draws from the quantum answer distribution. Its draw has the right probabilities but is conditionally independent of $R$. Pinsker's inequality bounds the cost of losing this correlation by $(A_t-V_{t-1})_+^2\le I(R;Y_t\mid H_{t-1},X_t)/2$ in nats.

The information terms sum to $I(R;Y^N\mid X^N)$ by independence and the chain rule~\cite{BH,LS}. For fixed questions the entire output string comes from one measurement. Hence the Holevo bound~\cite{Holevo} gives, for the mean initial state $\rho_0$ and von Neumann entropy $S$,
\begin{equation}
 \sum_t(A_t-C)_+^2\le\tfrac12 S(\rho_0)\le\tfrac12\ln D .
 \label{square}
\end{equation}
Gilboa, Jain and McClean~\cite{GJMjour} asked how messages must grow with repeated use. By Eq.~\eqref{square} and Cauchy--Schwarz, a mean gain $\epsilon$ over $q$ classical bits requires $q\ge2N\epsilon^2/\ln2$. The same inequality explains why the tests in Theorem~\ref{many} are long. Attaining a fixed fraction of $G(q)$ requires $N=\Omega(2^q/(q^2\ln q))$ by Eq.~\eqref{exponent}.

Gains proportional to $1/t$ satisfy a square-sum bound like Eq.~\eqref{square}, yet their sum diverges. The classical learner can do better by measuring the state left after the rehearsal to guess the sample. The history and guess together are one measurement outcome, so Lemma~\ref{lem:advance} still applies. We need to bound only the part of the quantum gain this guess fails to recover.

\begin{theorem}\label{bound}\pdfbookmark[2]{Theorem 3. Total gain in any dimension}{jump-bound}
Under the assumptions of Sec.~\ref{intro}, every $D$-dimensional strategy satisfies
\begin{equation}
 \sum_t(A_t-C)_+
 \le \tr\sqrt{\rho_0}-1+\tfrac32 S(\rho_0)
 \le \sqrt D-1+\tfrac32\ln D .\label{rootbound}
\end{equation}
For $D=2$ the first bound can be replaced by $\sqrt{2\det\rho_0}\le1/\sqrt2$.
\end{theorem}

This bounds the total gain independently of the test length. At $m=q$ it still exceeds the order in Eq.~\eqref{exponent} by a factor of order $\sqrt{q\ln q}$.

To prove Theorem~\ref{bound}, we include preparation randomness in $s$ and record which Kraus operator occurred at each step of the rehearsal. Given $s$ and the resulting history $h$, the remaining state $\ket{\psi_s}$ is pure. We collect the columns $\sqrt{\Pr(s\mid h)}\ket{\psi_s}$ in a matrix $\Psi$.

The diagonal entries of the Gram matrix $\rho=\Psi^\dagger\Psi$ are the posterior probabilities with which we score a proposed answer. Its nonzero eigenvalues are those of the mean memory state $\Psi\Psi^\dagger$, so the two matrices have the same entropy.

Guessing the sample~\cite{KT,BJL} with the square-root measurement~\cite{PGM} gives the joint law of $s$ and the guess $j$,
\begin{equation}
 \Pr(s,j\mid h)=|(\sqrt\rho)_{js}|^2 .\label{joint}
\end{equation}
Given $h$ and $x$, let $w_y$ be the probability that the quantum learner answers $y$, and let $f_j(y)$ be the score of $y$ when the sample is $j$, minus its mean under $w$. The classical learner answers $y$ with probability $w_y[1+f_j(y)]$, where $j$ is its guess. Centring ensures normalization and $|f_j(y)|\le1$ ensures positivity. By Eq.~\eqref{joint} the gain over drawing from $w$ is a sum of squares,
\[
 \sum_y w_y\|\rho^{1/4}F_y\rho^{1/4}\|_2^2,\quad
 F_y=\operatorname{diag}_j f_j(y).
\]
An outcome $\nu$ of the quantum measurement, with Kraus operator $K_\nu$ and probability $p_\nu$, gives answer $y(\nu)$ and Gram matrix $\sigma_\nu=\Psi^\dagger K_\nu^\dagger K_\nu\Psi/p_\nu$. Its diagonal gives the updated sample probabilities. Since $\sum_\nu p_\nu\sigma_\nu=\rho$ and $f_j$ is centred, the quantum improvement over $w$ is the mean of $\tr F_{y(\nu)}(\sigma_\nu-\rho)$.

To subtract the classical gain we write $\sigma_\nu-\rho=\sqrt\rho\,U+U\sqrt\rho+U^2$ with $U=\sqrt{\sigma_\nu}-\sqrt\rho$. Completing the square for the linear terms and using $\|F_{y(\nu)}\|\le1$ for the quadratic term leaves on branch $\nu$ at most
\[
 \tfrac12\tr(U\rho^{-1/2}U)+\tfrac32\tr U^2 .
\]
Inverses act on the support of $\rho$. Averaged over the branches, the first term is exactly the decrease of $\tr\sqrt\rho$ and the second is at most $3/2$ times the decrease of the entropy (Supplemental Material, Sec.~\ref{qubit:bound}). With $\Phi(\rho)=\tr\sqrt\rho+\tfrac32S(\rho)$ and $\rho^{(t)}$ the Gram matrix after $t$ predictions, we obtain
\begin{equation}
 (A_t-C)_+\le \E[\Phi(\rho^{(t-1)})-\Phi(\rho^{(t)})].
 \label{potential}
\end{equation}
Summing Eq.~\eqref{potential} cancels the intermediate terms. If $\lambda_j$ are the eigenvalues of $\rho_0$, the initial contribution $\sum_j\sqrt{\lambda_j}$ can reach $\sqrt D$ although $\sum_j\lambda_j=1$. Since $\Phi\ge1$, this proves Eq.~\eqref{rootbound}.

For a qubit, a direct Bloch-ball estimate gives Eq.~\eqref{potential} with $\sqrt{1-\tr\rho^2}$ in place of $\Phi$ (Supplemental Material, Sec.~\ref{more:bit}). Equations~\eqref{square} and~\eqref{rootbound} also hold when the score and the distribution of the questions change from step to step, with $C$ replaced by the classical optimum of that step.

We used a Bell experiment to bound the gain on two bits. Conversely, the same rehearsal bounds what successive observers can gain in a Bell experiment. When they measure one half of a bipartite state, no signalling makes their rehearsal and guess independent of the setting on the other half. These outcomes can therefore serve as shared randomness in a local strategy. For independent settings and scores in $[0,1]$, the potential bounds the sum of the positive excesses over the local values (Supplemental Material, Sec.~\ref{more:bell}).

\section{The maximum advantage}\label{construct}

In the classifier of Sec.~\ref{intro}, a classical learner benefits from a positive prediction only when the correlation overcomes the bias towards a negative answer. A quantum learner can let the signal interfere with a reference amplitude even when the signal is much weaker than the bias.

\subsection*{Reading one direction at a time}

Of the $D=2^q$ levels one serves as the reference. The other $d=D-1$ encode estimates of the weights. The rule has independent uniform weights $v_j=\pm1$ and each question supplies $d$ independent fair signs $z_j$. For an even positive threshold $\theta<d$ the label is
\begin{equation}
\Lambda=\operatorname{sign}\left(\sum_{j=1}^dv_jz_j-\theta\right).
 \label{classifier}
\end{equation}
Since $d$ is odd and $\theta$ even, the difference is never zero. Predicting $-1$ scores $C_1=(1+\beta)/2$ with $\beta=-\E\Lambda$, the best score without any message.

Training supplies $200d$ labelled examples, which are independent for fixed weights. A sign decides the label when the other $d-1$ terms sum to $\theta$. If this has probability $\alpha$, then $\E[\Lambda z_j\mid v]=\alpha v_j$. We estimate $v_j$ by the sign $\widehat v_j$ of the sum of $\Lambda z_j$ over the examples, breaking ties arbitrarily. Hoeffding's inequality bounds the error probability by $e^{-100d\alpha^2}$. For the thresholds $\theta=o(\sqrt d)$ used in Eq.~\eqref{exponent}, the central binomial estimate gives $\sqrt d\,\alpha\to\sqrt{2/\pi}$, so the error is small. The learner prepares
\[
 \frac1{\sqrt2}\left(\ket0+\frac1{\sqrt d}\sum_j \widehat v_j\ket j\right).
\]
On a fresh question the amplitude along the unit vector $\ket{\zeta}=d^{-1/2}\sum_jz_j\ket j$ is proportional to the estimated sum in Eq.~\eqref{classifier}. The learner compares it with the reference by coupling an auxiliary qubit through the isometry
\[
\ket{\zeta}\mapsto c\ket{\zeta}\ket{{\uparrow}}+\bar c\,\ket0\ket{{\downarrow}},
 \qquad \ket\chi\mapsto\ket\chi\ket{{\uparrow}}\quad(\chi\perp\zeta),
\]
where $0\le c<1$ and $\bar c=\sqrt{1-c^2}$ is the transfer amplitude. The branch with the auxiliary qubit in $\ket{\uparrow}$ acts on the memory as $\Id-(1-c)\ket{\zeta}\!\langle\zeta|$. The same operator describes the absence of absorption in a partially transmitting mode in interaction-free localization~\cite{IFM}, Eq.~(G1).

Here the question specifies the mode $\ket\zeta$. Since the amplitude transferred out of it and the reference both occupy $\ket0$, the learner can make them interfere by measuring the auxiliary qubit in a rotated basis. It predicts $+1$ on projection onto $\sqrt{p_t}\ket{{\uparrow}}+\sqrt{1-p_t}\ket{{\downarrow}}$ and $-1$ otherwise. When the transferred amplitude vanishes, the probability of $+1$ is $p_t$.

Discarding the auxiliary qubit multiplies the coherence between $\ket0$ and $\ket\zeta$ by $c$. Averaged over questions, the projector onto $\ket\zeta$ is $\Id/d$ on the span of $\ket1,\ldots,\ket d$. A fraction $\delta_t=[1-(1-c)/d]^{t-1}$ of the initial coherence with $\ket0$ remains on average before prediction $t$.

Each switch to $+1$ changes the score by $\Lambda$. For mean alignment $r=d^{-1}\sum_j\E[v_j\widehat v_j]$ and $\lambda=\sqrt d\,\alpha$, both of order one,
\begin{align}
A_t-C_1&=-\beta p_t+r\lambda \bar c\,\delta_t
 \sqrt{\frac{p_t(1-p_t)}d}+e_t,\nonumber\\
|e_t|&\le \bar c^{\,2}/d .
 \label{tradeoff}
\end{align}
The interference term in Eq.~\eqref{tradeoff} is linear in $\sqrt{p_t}$ for small $p_t$, whereas the bias costs $\beta p_t$. The remainder $e_t$ comes from the transferred population. Thus the useful choice of $\sqrt{p_t}$ falls in proportion to $\delta_t$ as the coherence decays (Supplemental Material, Fig.~\ref{fig:rare}). To choose the threshold we need to know how much evidence a classical learner can extract from its $m$ bits.

\subsection*{When a classical learner should change its answer}

We give the classical learner the exact weights before it selects its $m$ bits. The best decoder switches from $-1$ to $+1$ precisely when the conditional mean of the label is positive, with either answer allowed at zero. We expand this mean in products of the signs $z_j$,
\[
 \E[\Lambda\mid\text{message},z]=-\beta+\sum_{j=1}^d Q_j(z),
\]
where $Q_j$ collects products of $j$ signs. The first term $Q_1$ is a weighted sum of the signs with coefficients proportional to the posterior means of the weights. A message could tell us very little about each weight and still reveal their product exactly. This is why the high degrees matter. Multiplying $Q_{d-j}$ by $\prod_i z_i$ replaces each product by its complement without changing its magnitude. We can therefore control both ends of the expansion with the same moment estimate.

The threshold treats all signs alike. Since the squared Fourier coefficients sum to one, each coefficient of degree $j$ is at most $\binom dj^{-1/2}$ in magnitude. Conditioning on a message of probability at least $2^{-3m}$ can enlarge the contribution from that degree, but the message still leaves most products of the weights uncertain. Applying the moment inequality for polynomials of independent signs~\cite{OD} first to the weights and then to the question gives
\[
 \max\{\|Q_j\|_\mu,\|Q_{d-j}\|_\mu\}
 \le (c_1\sqrt{\mu m/d})^j
\]
for $1\le j\le\lfloor3m\ln2\rfloor$ and even $\mu\ge2$. Here $\|Q\|_\mu=(\E_z|Q|^\mu)^{1/\mu}$. The full product contributes at most $\alpha$. In the middle degrees the binomial coefficient alone is large enough to offset the conditioning. Messages below the probability cutoff have total probability at most $2^{-2m}$ (Supplemental Material, Sec.~\ref{sec:more-bits-lower}).

At moment order $\mu$ near $4\ln m$, summing the geometric bounds from both ends gives a norm of order at most $\sqrt{m\ln m/d}$. We choose $\theta$ a sufficiently large multiple of $\sqrt{m\ln m}$ so that the bias $\beta$ is at least twice the $\mu$-norm of their sum $Q$. Then
\[
  \E_z(Q-\beta)_+\le \beta\,\E_z|Q/\beta|^\mu
     \le\beta\,2^{-\mu}.
\]
The logarithm in the threshold makes this tail small even compared with the interference gain. Including the middle degrees and the rare messages, the classical improvement over $C_1$ is $o(1/(\theta\sqrt d))$ in the range of Eq.~\eqref{exponent}.

With full transfer ($c=0$) at least $e^{-1}$ of the coherence remains before the last of the $d$ predictions. Since $\beta$ has order $\theta/\sqrt d$, choosing $\sqrt{p_t}$ a sufficiently small fixed multiple of $\delta_t/\theta$ in Eq.~\eqref{tradeoff} earns at least a constant times $1/(\theta\sqrt d)$ each time. The remainder is at most $1/d$, smaller by a factor of order $\theta/\sqrt d$. The accumulated lead is therefore of order
\[
 \frac{d}{\theta\sqrt d}\asymp\sqrt{\frac{2^q}{m\ln m}} .
\]
This proves the lower bound in Eq.~\eqref{exponent}. The proof in Sec.~\ref{sec:more-bits-lower} of the Supplemental Material extends it to $m\ln m\le a_0D$ for a sufficiently small absolute $a_0>0$.

Independent training label flips at a fixed rate below one half cost a constant factor in sample size. At fifty qubits we omit three random signs per question and weaken the coupling for a test of $16(2^{50}-1)$ questions (Supplemental Material, Sec.~\ref{more:fifty}). The $169\,000$ extra answers in Table~\ref{tab:lead} amount to just over nine per trillion in expectation. Whether a single test reveals this difference also depends on correlations between predictions.

For one qubit Eq.~\eqref{twoasym} and Theorem~\ref{bound} at $D=2$ give $(\sqrt2-1)/4\le G(1)\le1/\sqrt2$.

\subsection*{Encoding the state left after rehearsal}

In Theorem~\ref{bound} the classical learner guessed the sample. Here it need only convey how the sample changes the probabilities in the next measurement. The encoder can favour a message sensitive to this change and the decoder an answer sensitive to the message. Their choices contribute factors of order $\sqrt m$ and $\sqrt{\ln m}$, respectively.

For history $h$ the columns of $S=\sqrt\rho$ have the same inner products as those of $\Psi$. Thus the column for the true sample, divided by its length $\sqrt{\Pr(s\mid h)}$, represents the remaining state up to an isometry. We denote this unit vector by $\gamma$. For a branch $\nu$ of the next measurement we write $\sqrt{\sigma_\nu}=(\Id+\Gamma_\nu)S$ on the support of $S$. The ratio of the updated to the original sample probability is the ratio of the squared column lengths. By Bayes' rule the probability of $\nu$ given $s,h$ and the question is
\begin{equation}
 p_\nu\big(1+2\operatorname{Re}\langle\gamma,\Gamma_\nu\gamma\rangle
               +\|\Gamma_\nu\gamma\|^2\big).
 \label{form}
\end{equation}

Here $p_\nu$ is the branch probability before conditioning on $s$. Since $\E_s\gamma\gamma^\dagger=S^2$, the last term of Eq.~\eqref{form} costs at most $\ln D$ over the whole test by the entropy estimate of Sec.~\ref{root}. The linear term is the one the decoder must recover in score. As in the vector-in-subspace problem~\cite{Raz,KR} and its compression protocol~\cite{GS19}, the encoder knows the vector $\gamma$ in advance, whereas the decoder learns the family of matrices $\Gamma_\nu$ only when the question arrives.

\subsection*{How much of the score must we recover?}

When two answers score equally, we need not spend bits matching their relative frequencies. We therefore weight changes in probability by the centred score $f_s(y)$ of Sec.~\ref{root}. Some samples make a history so likely that the encoder has little choice of list entry. We treat these restrictions separately below. For now we set the corresponding entries of the diagonal score matrix $F_\nu$ to zero before compressing to the support of $S$. Writing $\gamma_s$ for the direction associated with sample $s$, we have, with the sum over retained samples,
\[
 H_\nu=SF_\nu S
 =\sum_s\Pr(s\mid h)f_s(y(\nu))\gamma_s\gamma_s^\dagger .
\]
Thus $\E_\nu H_\nu=0$. With $X_\nu=\Id+\Gamma_\nu=\sqrt{\sigma_\nu}S^{-1}$, the retained linear gain in Eq.~\eqref{form} is $2\operatorname{Re}\E_\nu\tr H_\nu X_\nu$. Also $\E_\nu X_\nu^\dagger X_\nu=\Id$ since $\E_\nu\sigma_\nu=S^2$.

With $n$ candidate answers the decoder can respond on a scale $\lambda=c_2\sqrt{m\ln n}$, but its error grows with $n$. We can allow for both effects using the two costs bounded in Sec.~\ref{root}. With $L=S/\lambda+c_3 n S^2$ we write, for any family $Z_\nu$ normalized as above,
\[
 \mathcal R(Z)=2\operatorname{Re}\E_\nu\tr H_\nu Z_\nu
              -\E_\nu\|(Z_\nu-\Id)\sqrt L\|_2^2 .
\]
Indeed, at $Z=X$ the subtracted term is the mean of
\[
 \lambda^{-1}\tr U_\nu S^{-1}U_\nu+c_3 n\tr U_\nu^2,
 \qquad U_\nu=\sqrt{\sigma_\nu}-S .
\]
Over the test these terms cost at most $2\sqrt D/\lambda$ and $c_3 n\ln D$, respectively (Supplemental Material, Eq.~\eqref{drop}).

Expanding the square leaves $2\operatorname{Re}\E_\nu\tr (L+H_\nu)Z_\nu-2\tr L$. As for a scalar product with a unit vector, we maximize it by aligning the two factors. Here this means normalizing $L+H_\nu$ on the right,
\[
 W=(L^2+\E_\nu H_\nu^2)^{1/2},\qquad
 Y_\nu=(L+H_\nu)W^{-1}.
\]
Then $\E_\nu Y_\nu^\dagger Y_\nu=\Id$ and $WY_\nu^\dagger=L+H_\nu$. These two identities give
\[
 \boxed{\mathcal R(Y)-\mathcal R(X)
       =\E_\nu\|(X_\nu-Y_\nu)\sqrt W\|_2^2 .}
\]
No commutation is needed. Since $\E_\nu H_\nu=0$, only the centred part $P_\nu=Y_\nu-\E_\nu Y_\nu=H_\nu W^{-1}$ contributes to the gain. If
\[
 M=\E_\nu P_\nu^\dagger P_\nu,\qquad
 T=\E_\nu\tr H_\nu P_\nu=\tr WM,
\]
then $\mathcal R(X)\le\mathcal R(Y)\le2T$. It remains to recover $2T$ with a classical message sent before the question determines $P_\nu$.

\subsection*{Two estimates of one direction}

Each entry of the shared list in Fig.~\ref{fig:sim} carries a history and two independent standard Gaussian vectors $g,z$ in real coordinates. One index identifies all three. The encoder favours pairs pointing along $\gamma_s$. In the shifted law each vector independently has mean $a\gamma_s$, with $a=\sqrt m/40$, and half its usual variance along $\gamma_s$. Conditioning $z$ on $\|S(z-a\gamma_s)\|\le2$ preserves its mean. Thus $w=z/a$ estimates $\gamma_s$ and, by independence,
\[
 \E\langle w,P_\nu g\rangle=a\langle\gamma_s,P_\nu\gamma_s\rangle .
\]
The right side gives precisely the matrix element in $T$, amplified by $a$.

The decoder draws $n$ candidates from $p_\nu$ and projects $g$ along their vectors $r_\nu=12P_\nu^\dagger w$. It adds Gaussian noise to the rescaled projections to make the scores $G_i$ independent standard normals under the original law. Noise can only add to the covariance. If the projections are too strongly correlated the decoder uses pure noise, and on acceptance divides each coefficient by the probability of acceptance given that candidate. This compensates for some candidates passing the test more often than others.

Adapting Regev's rule~\cite{Reg}, the decoder takes the largest $|G_i|$. A positive winner supplies the answer and a negative one prompts a fresh draw from $p_\nu$. Differentiating a normal density with respect to its mean at zero inserts the coordinate into the integral. Conditional on winning positively, that coordinate has mean $\E\max_i|G_i|$, of order $\sqrt{\ln n}$. Together with the shift $a$ this gives the scale $\lambda$. The terms beyond first order cost us only the squared shifts summed over the $n$ candidates. For small enough $c_2$, the decoder approximates the signed weights $p_\nu[1+\operatorname{Re}\langle\gamma_s,r_\nu\rangle]$ with total absolute error at most $O(n)\E_\nu(\operatorname{Re}\langle\gamma_s,r_\nu\rangle)^2$ (Supplemental Material, Lemma~\ref{lem:gaussian-decoder}).

\subsection*{When the history uses every bit}

If $m=q$, how can the encoder favour certain vectors when the history alone can use all $q$ bits? Only the distribution of the chosen history \emph{averaged over lists} is prescribed. The encoder can favour a history on lists where the vectors suit it and choose it less often on others.

For $m\ge q$ we take $R=2^{m-q}$ identical blocks of each history effect. This gives $2^m$ entries and multiplies each trace by $R$ without changing any history probability, since the state occupies only the first block.

A history cannot be chosen more often than it appears. Where this leaves too little choice we set the sample aside. For retained samples the encoder can mix the original and shifted laws equally (Supplemental Material, Sec.~\ref{flags:sec}).

A shared fair coin selects this procedure or a weighted square-root measurement for the samples set aside. In the latter case the decoder adds, subtracts or omits a correction with probabilities $1/3,1/6,1/2$. For retained samples the encoder transfers half the positive mass to the third outcome. The corrections then cancel without the decoder having to know which samples were retained.

In the shifted law the factor $12$ gives a linear gain of $12T$. We use the Gaussian procedure half the time and shift half those pairs, leaving $3T$. Since $\|SW^{-1}\|\le\lambda$ and $M\preceq\Id$, the projections satisfy the decoder's bounds. The mean error is $O(n)\tr S^2 M$, at most $T$ for $c_3$ sufficiently large since $W\succeq L\succeq c_3 n S^2$ (Supplemental Material, Sec.~\ref{sec:sharpupper}). This leaves the required $2T$.

Each sample is set aside at most once along a path. Counting the weight change there bounds the remaining gain on these samples by $O(\sqrt D\,2^{-m/200})$ over the test (Supplemental Material, Eq.~\eqref{flags:budget}). The classical score at each step is at most $C_{2^m}$. Adding the two costs and the original quadratic term gives $2\sqrt D/\lambda+O(n\ln D+\sqrt D\,2^{-m/200})$. With $n=\lfloor m^{\varepsilon/20}\rfloor$, $\ln n$ is comparable with $\ln m$ and $n\ln D$ is negligible relative to $\sqrt D/\lambda$ in Eq.~\eqref{exponent}. Hence
\begin{equation}
 \sum_t(A_t-C_{2^m})_+
 =O_\varepsilon\!\left(\sqrt{\frac{D}{m\ln m}}\right).
 \label{sharp}
\end{equation}
Together with the classifier, Eq.~\eqref{sharp} proves Eq.~\eqref{exponent} even if we count only positive gains (Supplemental Material, Sec.~\ref{sec:more-bits-upper}).

For Eq.~\eqref{allrates} we need less precision. Taking just two candidates gives $G=O(\sqrt{D/m}+q)$ when $m\ge2q$. For $m\ln m\le a_0D$ the classifier loses at most a factor of order $\sqrt q$ relative to $\sqrt{D/m}$. Beyond that range even $\sqrt{D/m}=O(\sqrt q)$, which accounts for the logarithmic error in Eq.~\eqref{allrates}.

\subsection*{When the classical learner can describe the state}

With sufficiently many bits the encoder can send two independently rounded versions of $\gamma$. If $Q_\nu=(\Id+\Gamma_\nu)^\dagger(\Id+\Gamma_\nu)$ and the rounded vectors are $w,z$, then
\[
  p_\nu[1+\operatorname{Re} z^\dagger(Q_\nu-\Id)w]
\]
has the correct mean in Eq.~\eqref{form}, including the quadratic term. These weights sum to one since $\E_\nu Q_\nu=\Id$. Some may be negative. Removing them and normalizing the rest costs at most their negative mass in score. Rounding pairs of coordinates together preserves the real component along $\gamma$ until the last coordinate is rounded. Section~\ref{sec:lattice} of the Supplemental Material bounds the total cost by $O(2^{-m/D})$ for $m\ge c_0D$.

A second binary classifier shows that the lead can be as large as $2^{-O(m/D)}$. Its rule is a unit vector $v$ and a question is a Gaussian vector $g$. A weak projection along $g$ succeeds more often when $|v\cdot g|$ is large. We choose an interval of values of $|v\cdot g|$ so that positive labels predominate among the successes, while a classical message too rarely makes a positive answer worthwhile. The learner answers positively at the first success and reserves one of its $D$ levels to remember that it has stopped. The accumulated lead exceeds one third for $m\le10^{-5}D$ and sufficiently large $q$.

For larger $m$ the useful intervals narrow. A complex version gives a lead of at least $c\,2^{-2m/D}$ up to $m=qD/14$. Beyond this range one binary prediction suffices for a lower bound of exponential order. Here training reveals $v$. Given a classical message, let $P(g)$ be the posterior mean of a centred normal density of variance $\delta^2$ evaluated at $v\cdot g$. Since $v$ has unit length, the Laplacian in $g$ differentiates this density twice along $v$. We choose the reward so that the mean benefit of switching is proportional to $\delta^2\Delta P(g)-P(g)$. Integrating the positive part bounds the gain for every encoding. For fixed dimension and test length, rounding to sufficiently fine finite sets preserves the separations (Supplemental Material, Sec.~\ref{sec:linearbits}). Together they prove Eq.~\eqref{tail} and the convergence criterion of Theorem~\ref{many}.

Let $m_b(q)$ be the least number of classical bits for which $G(q,m)\le b$. Inverting the bounds gives, uniformly for large $q$,
\begin{equation}
 m_b(q)=\Theta\big(2^q\ln(1/b)\big),\quad 0<b\le1/3 .
 \label{tol}
\end{equation}
For growing tolerances $b=2^{\tau q}$ with fixed $0<\tau<1/2$, Eq.~\eqref{exponent} instead gives order $2^{(1-2\tau)q}/q$ bits, since $\ln m$ is then of order $q$.

\section{One prediction and the whole test}\label{binarytest}

We can now compare the cost in Eq.~\eqref{tol} with the cost of keeping up on any one question, even one asked late in the test. For a binary prediction, $O(q)$ bits suffice at fixed accuracy~\cite{Aar07}. If the encoder knows the Boolean rule, a constant times the Vapnik--Chervonenkis dimension also suffices at fixed error~\cite{KNR,JZ}.

Even if the sample leaves the rule uncertain, at any specified step $t$ the binary advantage satisfies
\begin{equation}
 (A_t-C_{2^m})_+^2\le\frac{S(\rho_0)}{2(m+1)}
 \le\frac{q\ln2}{2(m+1)} .
 \label{onebinary}
\end{equation}

The denominator $m+1$ comes from $m+1$ ways of using the same $m$ bits. At a fixed step $t$, averaging over earlier questions and answers leaves one binary measurement of the initial state for each possible question.

We draw $m+1$ independent questions. In comparison $i$, the first $i-1$ are shared in advance, so the encoder stores only their labels, drawn independently from their conditional laws given the sample. The $i$th question is fresh. Each comparison tests the same quantum strategy at step $t$.

The decoder draws an answer from the measurement's predicted distribution given the shared questions, stored labels and fresh question. It loses only the correlation with the fresh label. As in Eq.~\eqref{square}, Pinsker's inequality bounds the squared gain by half the information the measurement gives about that label. By the Holevo bound this information is at most the fall in entropy of the mean state when the label is revealed, averaged over the labels. The question alone leaves the mean state unchanged. The $m+1$ entropy decreases thus telescope to at most $S(\rho_0)$, proving Eq.~\eqref{onebinary} after division by $m+1$. For general scores a synthetic label preserves the score difference (Supplemental Material, Sec.~\ref{sec:binone}).

With four bits per qubit, Eq.~\eqref{onebinary} bounds the gain in accuracy by $\sqrt{\ln2/8}<1/3$. Even retrieving a random bit of a $q$-bit word at fixed error below one half requires order $q$ bits~\cite{QRAC}. For the same tolerance of one third over the whole test, Eq.~\eqref{tol} requires order $2^q$ bits.

Raising the tolerance to one answer leaves a gap. The bounds on $m_1(q)$ range from order $2^q/q$ to order $2^q$ (Supplemental Material, Eq.~\eqref{eq:fixedtolerance}). The smallest $q$ for which $G(q)>1$ and the exact decay rate in Eq.~\eqref{tail} also remain open.

At $m=\lfloor 2^{q/2}\rfloor$ the distinction is particularly sharp. No strategy can gain more than $O(\sqrt q\,2^{-q/4})$ in accuracy at a specified step by Eq.~\eqref{onebinary}. Yet as we saw in Sec.~\ref{intro}, an even smaller mean gain sustained over $2^q-1$ questions produces an exponentially large lead.

\section{When a lead can persist}\label{input}

Two facts made the lead vanish on a fixed problem in Theorem~\ref{fixed}. The learner could rehearse the questions without knowing the rule. Also, a measurement that perfectly distinguishes an orthonormal basis has no freedom left on superpositions. What happens if we relax either assumption?

\subsection*{When the question gives a clue}

Suppose training identifies the rule and subsequent questions are independent given that rule, but their law may depend on it. If two rules require different answers to a question possible under both, a learner that never errs must distinguish them. We join these rules by an edge.

In a classical memory adjacent rules require different messages, so the fewest messages that suffice are counted by the chromatic number~\cite{Witsenhausen,OR}.

In a quantum memory adjacent rules require orthogonal supports. Choosing one ray from each support shows that the least dimension is the orthogonal rank of the graph~\cite{Stahlke}. Conversely, for a given question, rays belonging to different answers span orthogonal subspaces. Measuring which subspace contains the state gives the answer and preserves the ray. A qubit cannot save a level in this way, since each ray has a unique orthogonal partner and the graph is then two-colourable~\cite{Cruzeiro}.

Knowing a pair of candidates can help identify a preparation~\cite{CS,MCS}. A qutrit can resolve a succession of such pairs even when the graph needs four colours.

In a variant of Cruzeiro's endpoint game~\cite{Cruzeiro}, one of the thirteen Yu--Oh rays~\cite{YO} is chosen uniformly. Each question presents a pair chosen uniformly among orthogonal pairs containing that ray and asks which member it is. One labelled pair identifies the ray, so a qutrit in that state answers perfectly forever.

The graph needs four colours. With three, errors can be confined to one of the four pairs at a single ray. Even with updates, the best classical accuracy and perfect-test probability are
\begin{equation}
 A^{\rm cl}=\frac{51}{52},\qquad
 W_N^{\rm cl}(3)=\frac{12+(3/4)^N}{13}.
 \label{qutrit}
\end{equation}
The qutrit gains $N/52$ by Eq.~\eqref{qutrit}, but each question rules out eleven of the thirteen rays. We can remove this clue while preserving the joint law of one question and its correct answer.

We keep the training pair and draw test pairs independently of the ray with their original marginal law. For each pair missing the ray we fix a label before training. If $p_e$ was the probability of the first label given the pair, we choose it with probability $(13p_e-1)/11$. One ray forces each label and eleven use the assigned label, restoring $p_e$ (Supplemental Material, Sec.~\ref{conflict}). Theorem~\ref{fixed} now forces the total lead to vanish.

\subsection*{Changing the state space}\label{sec:final}
We return to the two fair bits of Fig.~\ref{fig:one} and change the memory instead. Suppose the learner can store the word at a vertex of a square and read either coordinate. One classical bit with shared randomness simulates any single measurement on the square. Yet the learner can read the requested coordinate and repeat that answer, scoring one initially and $3/4$ thereafter. The lead of $1/4$ persists because two measurements distinguish $00,11$ perfectly while disagreeing on $01,10$.

This ambiguity gives an exact criterion. On a compact convex state space in finite dimension we allow positive linear instruments, including all affine measurements followed by preparation. Suppose $D$ states are perfectly distinguishable and $D$ classical messages with shared randomness simulate each finite-outcome measurement. Under the input assumptions of Sec.~\ref{intro}, the lead vanishes on every fixed finite problem if and only if each such ordered tuple has a unique distinguishing measurement with $D$ outcomes. For $D=2$ this means a unique supporting plane at each boundary point (Supplemental Material, Sec.~\ref{sec:beyond}).

For $D=2$ the simulation assumption implies central symmetry, so the state space is a norm ball about its centre. With only this symmetry, all binary affine measurements and storage of one bit, we can ask which shape minimizes the lead on the two fair bits of Fig.~\ref{fig:one}. We denote by $J_N^{\rm once}$ the optimal lead from measuring on the first question and repeating the answer.

\begin{theorem}\label{geometry}\pdfbookmark[3]{Theorem 4. When a single measurement gives the qubit minimum}{jump-geometry}
Among compact, centrally symmetric convex state spaces of finite affine dimension at least two allowing all binary affine measurements, the minimum of $J_N^{\rm once}$ is the qubit value $(\sqrt{N^2+1}-N)/4$. Equality for any one integer $N\ge2$ forces the state space to be an ellipsoid.
\end{theorem}

The factor $N$ enters differently for the two pairs of words. We can encode $00,11$ by opposite states $x,-x$ and $01,10$ by $y,-y$, since only the difference of the preparations in each pair affects the mean score. On the first pair the answer counts $N$ times. On the second it helps only on the first question. Optimizing the two possible first measurements therefore gives, for $x,y$ in the unit ball,
\[
  2N+8J_N^{\rm once}
   =\max_{x,y}\{\|Nx+y\|+\|Nx-y\|\}.
\]
In any plane we choose a pair $x,y$ spanning a parallelogram of maximum area. The area spanned by $Nx+y,Ny-x$ is $N^2+1$ times as large, so the product of their norms is at least $N^2+1$. The same holds for $Nx-y,Ny+x$. The arithmetic--geometric mean inequality applied to the two pairs gives the lower bound in Theorem~\ref{geometry}.

Equality forces all four norms to be $\sqrt{N^2+1}$. The normalized pair again maximizes area and in the coordinates $x,y$ differs by a rotation through $\arctan(1/N)$. For integer $N\ge2$ this is an irrational fraction of a turn. Iteration puts a dense set of points of the coordinate circle on the unit sphere, so the entire section is a disk in these coordinates. Applying this argument in every plane gives the ellipsoid.

The same maximum is the CHSH value with row weights $N,1$ optimized over pairs of ensembles with a common mean state. Thus even a ceiling on two predictions constrains a Bell experiment. The resulting ellipsoid admits a Clifford representation, and steering on a purification realizes every such pair of ensembles in quantum theory~\cite{HJW}, giving Tsirelson's bound~\cite{Tsir}. Section~\ref{sec:geometry} of the Supplemental Material treats the plane~\cite{AlonsoFull,Senechalle}, higher dimensions~\cite{Chelidze} and finite errors.

\section{Prediction and quantum theory}\label{outlook}

We began with a memory and asked how well it could predict. How much can we learn about the memory from its best predictions? Under central symmetry, equality in Theorem~\ref{geometry} for $N\ge2$ gives a Euclidean ball up to affine transformations, but leaves its dimension open.

We can count perpendicular directions by letting training reveal $k$ independent fair bits and asking once for a uniformly chosen bit. On a Euclidean ball the optimal accuracy $P_k$ satisfies
\[
 P_k\le \frac12+\frac1{2\sqrt k}.
\]
Each measurement has a direction $v_i$ of length at most one. For signs $\sigma_i$, the best state points along $\sum_i\sigma_i v_i$, so $2k(P_k-1/2)$ is the largest possible mean length of this sum. Its mean square is $\sum_i\|v_i\|^2\le k$. Equality in the bound on $P_k$ requires unit vectors and constant length across words. All cross terms must then vanish, so the directions are perpendicular~\cite{ALMO,ManSt}. Conversely, $k$ perpendicular unit vectors suffice. A ball reaching the bound for three bits but falling short of $P_4=3/4$~\cite{Hance} therefore has dimension three.

Opposite words measure only widths, which can agree for bodies of different shapes. To test the symmetry itself we change what training reveals about two independent fair signs $U,V$.

Training gives the symbol $\star$ with probability $3/4$ if $U=+1$ and never if $U=-1$. Whenever no star is given, training reports $V$ with an independent probability $1/10$ of flipping its sign. The learner is asked once for $U$ or $V$ with equal probability. We denote its optimal accuracy by $P_\star$.

\begin{theorem}\label{blochtest}\pdfbookmark[2]{Theorem 5. Three prediction tests for a qubit}{jump-blochtest}
A finite-dimensional compact convex state space with all preparations and all binary affine measurements is affinely equivalent to the qubit state space if and only if
\begin{equation}
 P_\star=\frac34,\quad
 P_3=\frac12+\frac1{2\sqrt3},\quad
 P_4<\frac34 .
 \label{eq:threetests}
\end{equation}
\end{theorem}

The last inequality in Eq.~\eqref{eq:threetests} concerns the best four-bit code. Failure of a particular code tells us little.

The star leaves $V$ fair. A reported sign puts the odds on $U=+1$ at $1:4$ and gives $V$ correctly nine times in ten. Hence the conditional means of $(U,V)$ are $(1,0)$ and $(-3/5,\pm4/5)$. For a fixed pair of measurements we optimize the preparations and repeat with both outcome signs reversed. The sum of the scores fixes the widths by the area argument of Theorem~\ref{geometry}, now with a rotation of cosine $3/5$. Their difference fixes the centre. On each circle the odd part of the support function obeys the recurrence of a linear functional. Since the rotation angle is an irrational multiple of $\pi$, agreement in two directions extends by continuity to the circle (Supplemental Material, Sec.~\ref{sec:threegames}).

Information causality constrains correlations by how well one observer can predict another's data~\cite{IC,CCNC,ICNPA}. Reconstructions of quantum theory have used purification~\cite{CDP} and physical requirements on composite systems~\cite{MasM}. Even the dimension of the Bloch ball can be inferred from how two systems interact~\cite{MM}. Theorem~\ref{blochtest} concerns one system in isolation.

We can thus recognize the qubit state space from three prediction tasks without assuming either its dimension or its symmetry.

For a qutrit we might try the same tests on each pair of levels. Yet excluding a level can erase the very information we need. In Proposition~\ref{prop:extra} of the Supplemental Material every two-level face is a Bloch ball, while the full memory has extra coordinates invisible on every such face. Which predictions, with all three levels available, would single out the qutrit?

\hyphenation{OpenAI ChatGPT Codex Anthropic Claude}\smallskip
\noindent\textit{Use of AI tools.} I developed the ideas, derivations and proofs with the assistance of ChatGPT and Codex (OpenAI) and Claude (Anthropic), which I also used for literature searches and writing. I verified the entire manuscript, including every derivation, proof and reference. I take full responsibility for its contents.

\smallskip\noindent\textit{Declarations.} The author declares no competing interests or specific funding.

\makeatletter\def\toclevel@section{0}\let\auto@bib@innerbib\@empty\makeatother
\setlength{\emergencystretch}{1em}
\onecolumngrid
\clearpage
\centerline{\bfseries References}\smallskip
\twocolumngrid

\input{references}
\makeatletter\def\toclevel@section{1}\makeatother
\input{Supplement}
\end{document}

%% file: preamble.tex
\usepackage[T1]{fontenc}
\usepackage{lmodern}
\usepackage{microtype,graphicx,booktabs,bm,tikz}
\usetikzlibrary{arrows.meta,calc}
\usepackage[colorlinks=true,citecolor=blue!45!black,linkcolor=blue!45!black,urlcolor=blue!45!black]{hyperref}
\definecolor{blueQ}{HTML}{075D83}
\definecolor{orangeC}{HTML}{AD451F}
\newcommand{\tr}{\operatorname{tr}}
\newcommand{\E}{\mathbb E}
\newcommand{\Id}{\mathbb I}

\newcommand{\ket}[1]{|#1\rangle}

\newtheorem{theorem}{Theorem}
\newtheorem{lemma}{Lemma}
\newtheorem{proposition}{Proposition}
\newcommand{\authorblock}{\author{Anubhav Chaturvedi}
\email{anubhav.chaturvedi@ug.edu.pl}
\affiliation{Institute of Theoretical Physics and Astrophysics, Faculty of Mathematics, Physics and Informatics, University of Gda\'nsk, 80-308 Gda\'nsk, Poland}}

%% file: law.tex
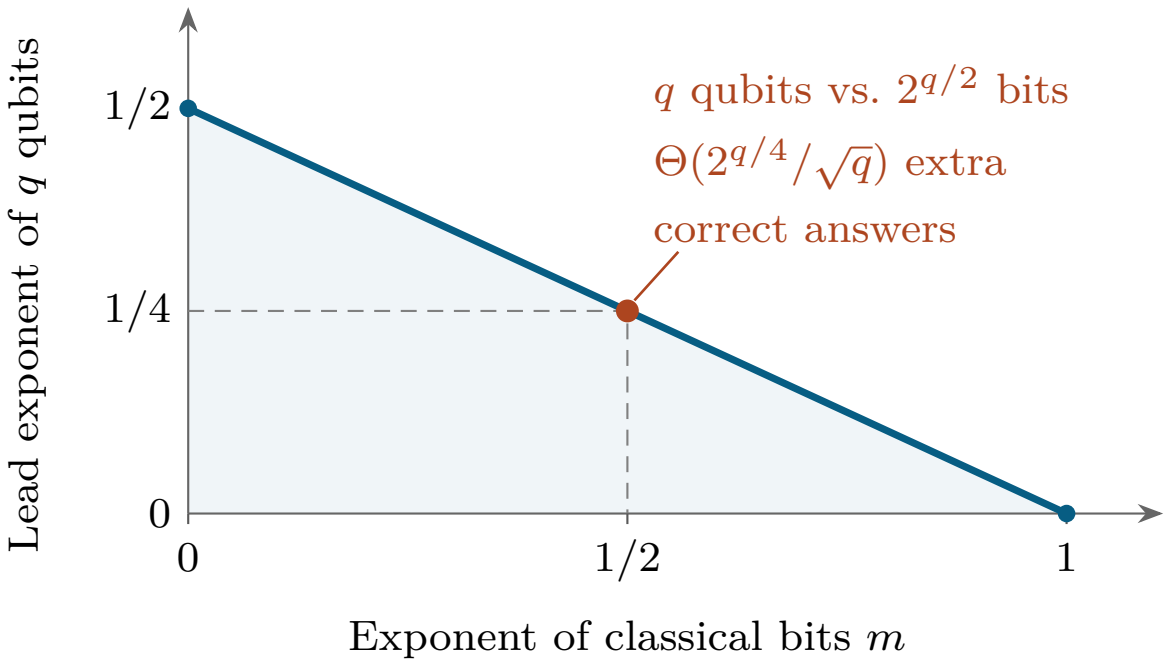
\begin{figure}[!t]
\centering
\begin{tikzpicture}[x=5.81cm,y=5.36cm,font=\footnotesize,>=Stealth]
\fill[blueQ!6] (0,0)--(0,.5)--(1,0)--cycle;
\draw[black!60,->] (0,0)--(0,.625);
\draw[black!60,->] (0,0)--(1.11,0);
\draw[black!50,densely dashed] (0,.25)--(.5,.25)--(.5,0);
\draw[blueQ,line width=1.35pt] (0,.5)--(1,0);
\foreach \x/\l in {0/0,0.5/{1/2},1/1}{
 \draw[black!65] (\x,0)--++(0,-.013);
 \node[anchor=base] at (\x,-.071) {$\l$};}
\foreach \y/\l in {0/0,0.25/{1/4},0.5/{1/2}}{
 \node[left,inner sep=3pt] at (0,\y) {$\l$};}
\fill[blueQ] (0,.50) circle(1.65pt);
\fill[orangeC] (.5,.25) circle(2.15pt);
\fill[blueQ] (1,0) circle(1.65pt);
\node[orangeC,anchor=west] at (.51,.525) {$q$ qubits vs.\ $2^{q/2}$ bits};
\node[orangeC,anchor=west] at (.51,.433) {$\Theta(2^{q/4}/\sqrt q)$ extra};
\node[orangeC,anchor=west] at (.51,.351) {correct answers};
\draw[orangeC,line width=.5pt] (.558,.323)--(.508,.263);
\node[rotate=90] at (-.183,.27) {Lead exponent of $q$ qubits};
\node at (.5,-.156) {Exponent of classical bits $m$};
\end{tikzpicture}
\caption{\label{fig:law}For $q\le m\le 2^q$ the axes give the limiting exponents $(\log_2 m)/q$ and $\log_2(1+G)/q$. Each increase of $a$ in the first reduces the second by $a/2$ [Eq.~\eqref{allrates}]. The annotation restores the polynomial factor at $m=2^{q/2}$.}
\end{figure}

%% file: square.tex
\begin{figure}[!tb]
\centering
\begin{tikzpicture}[font=\footnotesize,>=Stealth]
\begin{scope}[x=1.42cm,y=1.42cm]
\draw[black!28] (0,0) circle[radius=1.42cm];
\draw[black!35] (-1.1,0)--(1.1,0) (0,-1.1)--(0,1.1);
\draw[black!36,densely dashed] (-.7071,-.7071) rectangle (.7071,.7071);
\foreach \t/\w in {45/00,135/10,225/11,315/01}{
  \fill (\t:1) circle(1.65pt);
  \node at (\t:1.26) {$\w$};}
\draw[->,blueQ,very thick] (0,0)--(1,0);
\draw[->,orangeC,very thick] (0,0)--(26.565:1);
\draw[->,black!65,densely dashed] (0,0)--(.66,.66);
\draw[orangeC,thick] (26.565:.68) arc[start angle=26.565,end angle=45,radius=.9656cm];
\node[blueQ,below] at (.40,.005) {$N{=}1$};
\node[orangeC] at (1.13,.53) {$N{=}3$};
\node[below] at (0,-1.12) {First measurement};
\end{scope}
\begin{scope}[shift={(2.55cm,-1.40cm)},x=.402cm,y=23.5cm]
\foreach \y in {0.05,0.10}{
 \draw[black!16] (1,\y)--(10.3,\y);
 \node[left] at (1,\y) {$\y$};}
\draw[black!50] (1,.115)--(1,0)--(10.3,0);
\foreach \x in {1,3,5,7,9}{\node[below] at (\x,0) {$\x$};}
\draw[blueQ,thick] plot[mark=*,mark size=1.1pt] coordinates {(1,0.1035534) (2,0.0720614) (3,0.0514189) (4,0.0380869) (5,0.0293888) (6,0.0235779) (7,0.0195711) (8,0.0167087) (9,0.0145888) (10,0.0129645)};
\draw[orangeC,thick,densely dashed] plot[mark=o,mark size=1.3pt] coordinates {(1,0.1035534) (2,0.0590170) (3,0.0405694) (4,0.0307764) (5,0.0247549) (6,0.0206906) (7,0.0177670) (8,0.0155644) (9,0.0138463) (10,0.0124689)};
\node[rotate=90] at (-1.24,.055) {Total lead};
\node[blueQ,anchor=west] at (3.3,.094) {Upper bound};
\node[orangeC,anchor=west] at (3.3,.078) {One measurement};
\node at (5.6,-.024) {Questions $N$};
\end{scope}
\end{tikzpicture}
\caption{\label{fig:one}The longer the test, the closer the best single measurement comes to the $00,11$ axis. If the first question asks for the horizontal bit, the expected question counts for the two bits are $(N+1)/2$ and $(N-1)/2$. The optimal axis weights the two directions in this ratio. For $N=3$ the weights are $2:1$. The axis lies $26.6^\circ$ above the horizontal, at an angle $2\phi=18.4^\circ$ from $00$ (arc). The dashed curve gives its lead over $3N/4$. The solid curve bounds the lead even with unlimited memory after the first question.}
\end{figure}
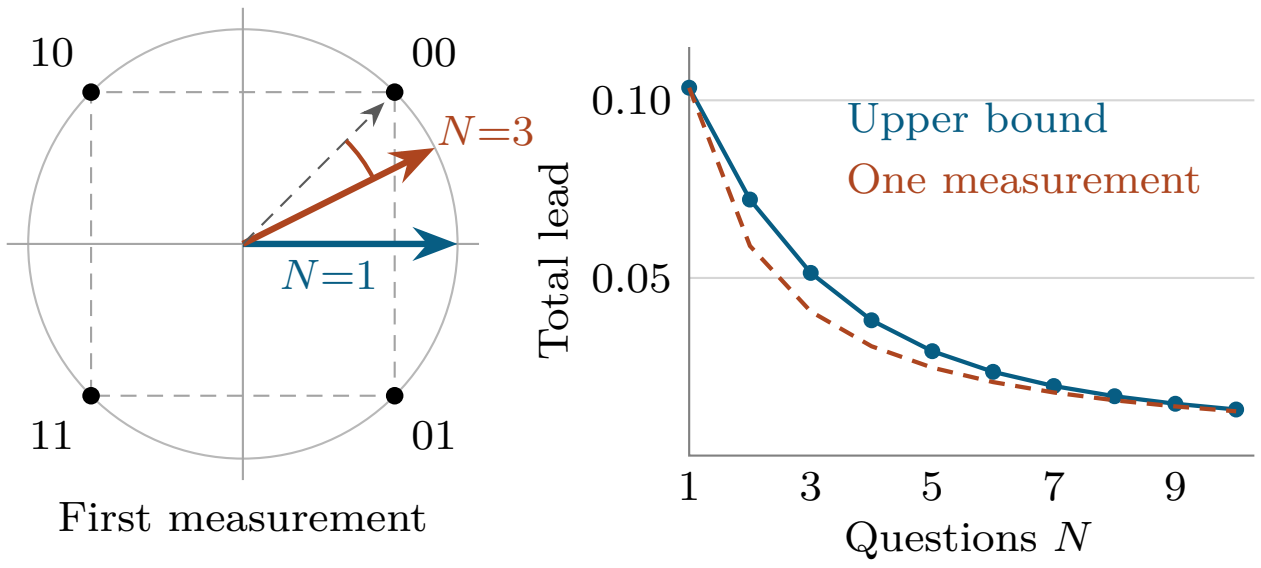

%% file: simulate.tex
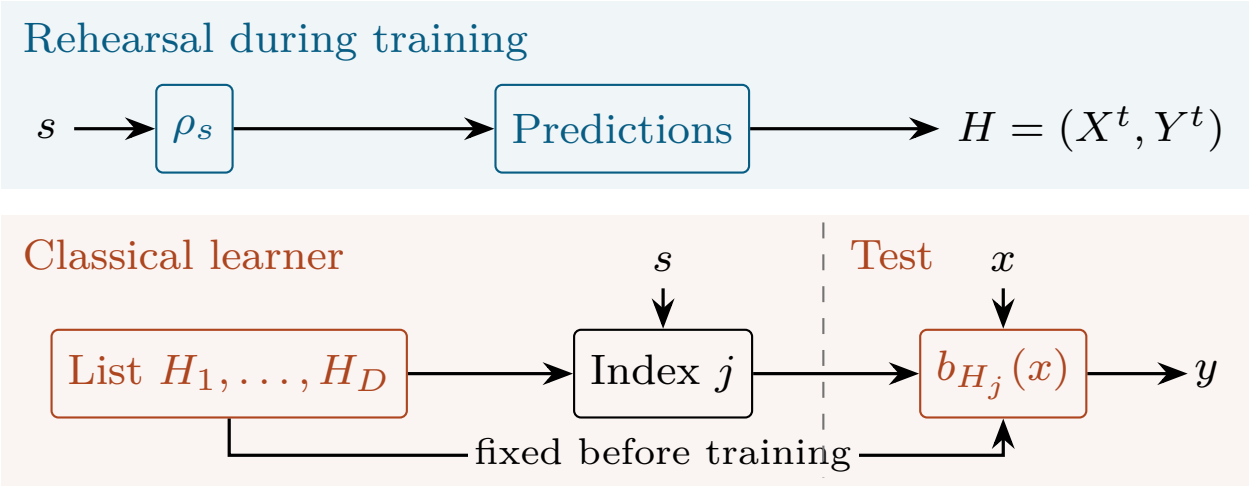
\begin{figure}[tb]
\centering
\begin{tikzpicture}[font=\footnotesize,>=Stealth,
 box/.style={draw,rounded corners=1.3pt,minimum height=5.8mm,inner sep=3pt},
 arr/.style={->,semithick}]
\fill[blueQ!6] (0,-.40) rectangle (8.25,.84);
\node[blueQ,anchor=west] at (.03,.58) {Rehearsal during training};
\node (s) at (.30,0) {$s$};
\node[box,blueQ] (state) at (1.28,0) {$\rho_s$};
\node[box,blueQ] (op) at (4.11,0) {Predictions};
\node (hist) at (7.21,0) {$H=(X^t,Y^t)$};
\draw[arr] (s)--(state); \draw[arr] (state)--(op); \draw[arr] (op)--(hist);
\fill[orangeC!6] (0,-2.36) rectangle (8.25,-.57);
\node[orangeC,anchor=west] at (.03,-.83) {Classical learner};
\node (s2) at (4.38,-.88) {$s$};
\node[box,orangeC] (list) at (1.51,-1.62) {List $H_1,\ldots,H_D$};
\node[box] (index) at (4.38,-1.62) {Index $j$};
\node[box,orangeC] (table) at (6.63,-1.62) {$b_{H_j}(x)$};
\node (x) at (6.63,-.88) {$x$};
\draw[arr] (s2)--(index); \draw[arr] (list)--(index); \draw[arr] (index)--(table);
\draw[arr] (list.south)--(1.51,-2.16)-|(table.south);
\draw[arr] (x)--(table); \draw[arr] (table)--(7.85,-1.62) node[right,inner sep=1pt] {$y$};
\node[fill=orangeC!6,inner sep=1.2pt] at (4.38,-2.16) {\scriptsize fixed before training};
\draw[dashed,black!55] (5.44,-.62)--(5.44,-2.31);
\node[orangeC,anchor=west] at (5.5,-.83) {Test};
\end{tikzpicture}
\caption{\label{fig:sim}The rehearsal produces a history $H$ from the trained state $\rho_s$. Below, the list is independent of $s$, but the encoder uses $s$ to select $j$. Averaged over lists, $H_j$ has exactly the law of $H$ for each $s$. Only $j$ is stored. For a fixed list this identifies $b_{H_j}$, the table of best answers given $H_j$.}
\end{figure}

%% file: Supplement.tex
\clearpage
\onecolumngrid
\pdfbookmark[0]{Supplemental Material}{suppl}
\begin{center}
  \large\bfseries Supplemental Material
\end{center}
\twocolumngrid
\setcounter{section}{0}
\setcounter{subsection}{0}
\setcounter{equation}{0}
\setcounter{figure}{0}
\setcounter{lemma}{0}
\setcounter{theorem}{0}
\setcounter{proposition}{0}
\providecommand{\theHsection}{}
\renewcommand{\theHsection}{supp.\arabic{section}}
\providecommand{\theHsubsection}{}
\renewcommand{\theHsubsection}{supp.\arabic{section}.\arabic{subsection}}
\providecommand{\theHequation}{}
\renewcommand{\theHequation}{supp.\arabic{equation}}
\providecommand{\theHfigure}{}
\renewcommand{\theHfigure}{supp.\arabic{figure}}
\providecommand{\theHlemma}{}
\renewcommand{\theHlemma}{supp.\arabic{lemma}}
\providecommand{\theHtheorem}{}
\renewcommand{\theHtheorem}{supp.\arabic{theorem}}
\providecommand{\theHproposition}{}
\renewcommand{\theHproposition}{supp.\arabic{proposition}}
\renewcommand{\theequation}{S\arabic{equation}}
\renewcommand{\thetheorem}{S\arabic{theorem}}
\renewcommand{\theproposition}{S\arabic{proposition}}
\renewcommand{\thefigure}{S\arabic{figure}}
\renewcommand{\thelemma}{S\arabic{lemma}}

A simulated history, however long, is the outcome of one measurement on the trained state. The proof of Theorem~\ref{many} uses this observation twice. First it bounds what the quantum learner can still gain after a rehearsal. Then it shows how one classical index can specify a history and also convey information about the remaining state.

\begin{center}
\begin{tabular}{@{}p{.69\columnwidth}@{\quad}r@{}}
\toprule
Main results and their proofs & Section\\
\midrule
Theorem~\ref{many}, upper bound in Eq.~\eqref{exponent} & \ref{flags:sec}--\ref{sec:more-bits-upper}\\
Classifier attaining Eq.~\eqref{exponent} & \ref{sec:threshold}\\
Large memories, Eqs.~\eqref{tail} and~\eqref{tol} & \ref{sec:lattice}, \ref{sec:linearbits}\\
Theorem~\ref{fixed}, decay on a fixed problem & \ref{rigid}\\
Two bits in one qubit & \ref{sm:two-bits}\\
Theorem~\ref{bound} and successive Bell tests & \ref{qubit:bound}\\
One binary prediction, Eq.~\eqref{onebinary} & \ref{sec:binone}\\
Fifty qubits and fifty bits, Table~\ref{tab:lead} & \ref{sec:finiteD}, \ref{more:fifty}\\
Questions that give a clue & \ref{conflict}\\
Unique measurements and persistent gains & \ref{sec:beyond}\\
Theorem~\ref{geometry}, the extremal state space & \ref{sec:geometry}\\
Theorem~\ref{blochtest} and the three-level example & \ref{sec:threegames}, \ref{sec:sectors}\\
\bottomrule
\end{tabular}

\end{center}

We use $m$ for the number of classical bits except in Sec.~\ref{rigid}, where it counts possible answers. All logarithms denoted by $\ln$ are natural.

\section{Finite memory and successive Bell tests}\label{qubit:bound}

For Theorem~\ref{bound} of the article we quantify the gain from guessing the training sample. We include in $s$ any randomness used to prepare a pure state, since the classical encoder can draw it too. We also include each Kraus outcome in the simulated history $h$, so the state stays pure given $s$ and $h$. The matrix $\Psi$ has columns $\sqrt{\Pr(s\mid h)}\ket{\psi_s}$. Its Gram matrix $\rho=\Psi^\dagger\Psi$ has the sample probabilities on the diagonal and the same nonzero spectrum as the mean memory $\Psi\Psi^\dagger$.

As in Refs.~\cite{KT,BJL}, we guess $j$ by the square-root measurement~\cite{PGM}, using the columns of $(\Psi\Psi^\dagger)^{-1/2}\Psi$ as measurement vectors on the support. Their overlaps with the columns of $\Psi$ form $\sqrt\rho$, so
\begin{equation}
 \Pr(s,j\mid h)=|(\sqrt\rho)_{js}|^2 .\label{sm:joint}
\end{equation}
For input $x$ we compare each answer's mean score $g_s(y)$ given $s,x$ with the average over the quantum answer law $w_y=\Pr[Y_t=y\mid h,X_t=x]$. The decoder favours answers that score above average on its guess. With the centred score $f_s(y)=g_s(y)-\sum_z w_zg_s(z)$, it draws $y$ with probability
\begin{equation}
 w_y[1+f_j(y)] .\label{tilt}
\end{equation}
The probabilities in Eq.~\eqref{tilt} sum to one because $\sum_y w_y f_j(y)=0$. Each is nonnegative since $|f_j(y)|\le1$. The improvement over drawing from $w$ is the mean product of the guessed and actual centred scores. By Eq.~\eqref{sm:joint}, with $F_y=\operatorname{diag}_s f_s(y)$, it equals
\begin{equation}
 \sum_y w_y\tr(F_y\sqrt\rho F_y\sqrt\rho).
 \label{recovered}
\end{equation}
Each trace in Eq.~\eqref{recovered} is a squared Hilbert--Schmidt norm, $\|\rho^{1/4}F_y\rho^{1/4}\|_2^2$.

The quantum learner can wait for the input to choose its measurement. Each Kraus operator $K_\nu$ specifies a branch $\nu$ with probability $p_\nu$, prediction $y(\nu)$ and new Gram matrix $\sigma_\nu$ satisfying
\[
 p_\nu\sigma_\nu=\Psi^\dagger K_\nu^\dagger K_\nu\Psi,
 \qquad \sum_\nu p_\nu\sigma_\nu=\rho .
\]
The diagonal of $\sigma_\nu$ gives the updated sample probabilities, so the quantum gain over $w$ is $\sum_\nu p_\nu\tr F_{y(\nu)}(\sigma_\nu-\rho)$. Since $w_y=\sum_{\nu:y(\nu)=y}p_\nu$, we can write Eq.~\eqref{recovered} as an average over the same branches and subtract the classical gain on each branch.

On each branch we work on the support of $\rho$, compressing $F_{y(\nu)}$ to that support. With $F=F_{y(\nu)}$, $\sigma=\sigma_\nu$ and $U=\sqrt\sigma-\sqrt\rho$ we have $\sigma-\rho=\sqrt\rho U+U\sqrt\rho+U^2$. Completing the square gives
\begin{align}
 &\tr F(\sigma-\rho)-\tr(F\sqrt\rho F\sqrt\rho)\nonumber\\
 &\hspace{9mm}\le\tfrac12\tr(U\rho^{-1/2}U)+\tfrac32\tr U^2 .\label{complete}
\end{align}
In an eigenbasis of $\sqrt\rho$ on its support, with eigenvalues $a_j$, the penalty $a_ja_l|F_{jl}|^2$ leaves at most $(a_j+a_l)^2|U_{jl}|^2/(4a_ja_l)$ from the linear term for that pair of indices. Summing and using $a_j\le1$ gives the first term on the right plus $\tfrac12\tr U^2$. The remaining $\tr FU^2$ is at most $\tr U^2$.

The right side of Eq.~\eqref{complete} depends only on the change in the Gram matrix. With $U_\nu=\sqrt{\sigma_\nu}-\sqrt\rho$,
\begin{align}
 \tfrac12\sum_\nu p_\nu\tr(U_\nu\rho^{-1/2}U_\nu)
  &=\tr\sqrt\rho-\sum_\nu p_\nu\tr\sqrt{\sigma_\nu},\nonumber\\
 \sum_\nu p_\nu\tr U_\nu^2&\le S(\rho)-\sum_\nu p_\nu S(\sigma_\nu).
 \label{drop}
\end{align}
The identity in Eq.~\eqref{drop} follows by expansion. Applying $-\ln u\ge2(1-\sqrt u)$ to eigenvalue ratios weighted by the eigenvalues of $\sigma_\nu$ and squared eigenbasis overlaps gives $\tr U_\nu^2\le D_{\rm rel}(\sigma_\nu\Vert\rho)$, where the right side is the quantum relative entropy in nats. Its branch average is the entropy difference.

History and guess together are one measurement outcome before the input arrives. Lemma~\ref{lem:advance} of the article therefore bounds the mean classical score by $C$. The mean decrease in $\Phi(\rho)=\tr\sqrt\rho+\tfrac32 S(\rho)$ is nonnegative by Eq.~\eqref{drop}, so it bounds even the positive part of the gain. Writing $\rho^{(t)}$ for the Gram matrix after $t$ predictions gives
\begin{equation}
 (A_t-C)_+\le \E\big[\Phi(\rho^{(t-1)})-\Phi(\rho^{(t)})\big].
 \label{sm:potential}
\end{equation}
Summing Eq.~\eqref{sm:potential} cancels all intermediate terms since each prediction leaves the Gram matrix for the next. The first inequality of Theorem~\ref{bound} follows from $\Phi\ge1$.

\subsection{A finite bound in every dimension}\label{sec:finiteD}

In Eq.~\eqref{complete}, the coefficient of $\tfrac12\tr(U\rho^{-1/2}U)$ can be reduced from one to the largest eigenvalue $a_*$ of $\sqrt\rho$. For positive eigenvalues $a_j,a_l$,
\[
 \frac{(a_j+a_l)^2}{4a_ja_l}
 \le \frac{a_*}{4}\left(\frac1{a_j}+\frac1{a_l}\right)+\frac12 .
\]
This matters when $T=\tr\sqrt\rho$ is large. Since $\sum_j a_j^2=1$, Cauchy--Schwarz gives $(T-a_*)^2\le(D-1)(1-a_*^2)$. Solving for the largest eigenvalue suggests the potential with $f(1)=0$ and
\[
 f'(T)=\frac{T+\sqrt{(D-1)(D-T^2)}}{D}\ge a_* ,
 \quad 1\le T\le\sqrt D .
\]
This derivative decreases from one, so $f$ is increasing and concave. For the next trace $T'$, Eq.~\eqref{drop} gives $T\ge\E T'$ conditionally on the history and input. Concavity gives
\[
 a_*(T-\E T')\le f'(T)(T-\E T')\le f(T)-\E f(T').
\]
We can therefore replace $\tr\sqrt\rho-1$ by $f(T)$ in the telescoping bound, keeping the entropy term unchanged. With independent input laws and scores allowed to vary by round, the classical optimum becomes $C_t$. Integration gives
\[
 \sum_t(A_t-C_t)_+
 \le \tfrac12\sqrt{D-1}\arctan\sqrt{D-1}+\tfrac32\ln D .
\]
For $D=1$ the gain vanishes. At $D=2^{50}$ the right side is below $26\,353\,642$.

\subsection{The gain over one classical bit}\label{more:bit}

For a qubit the conditional Gram matrices share an initial support of dimension at most two, padded with a zero eigenvalue if necessary. For classical training and independent test inputs as in the article,
\begin{equation}
 \sum_t(A_t-C_t)_+\le \sqrt{1-\tr\rho_0^2}\le\frac{1}{\sqrt2},
 \label{qubit:total}
\end{equation}
where $\rho_0$ is the mean initial memory state and $C_t$ is the best score with one classical bit chosen for round $t$. The input law and the score in $[0,1]$ may vary with $t$. The learner receives no feedback about the rule or the correctness of its predictions.

For a given history and input the square-root measurement guesses the sample $s$ as in Sec.~\ref{root} of the article. Subtracting the recovered score in Eq.~\eqref{recovered} leaves the branch average of
\[
 \tr F(\sigma-\rho)-\tr(F\sqrt\rho F\sqrt\rho),
\]
where $\rho$ and $\sigma$ are the Gram matrices before and after the branch. Here $F$, compressed to the initial support, is the score operator for the prediction on that branch minus its average over predictions. The score operator and its average are effects, so $\|F\|_\infty\le1$. We replace Eq.~\eqref{complete} by a direct bound on the Bloch ball.

For the Bloch vectors $\bm r,\bm z$ of $\rho,\sigma$ we use $a=|\bm r|$, $g=\sqrt{1-a^2}$ and $g'=\sqrt{1-|\bm z|^2}$. In the Pauli expansion $F=f_0\Id+\bm f\cdot\bm\sigma$ we have $|\bm f|\le1$. Here $s$ denotes the signed component of $\bm f$ along $\bm r$ and $h$ the length of its perpendicular part, with any axis at $a=0$. In the eigenbasis of $\rho$,
\[
 \tr(F\sqrt\rho F\sqrt\rho)=(f_0+as)^2+Q,\qquad
 Q=g^2s^2+gh^2.
\]
Since the mean of $\sigma$ is $\rho$, a pure $\rho$ leaves every branch unchanged. For $g>0$ the nonnegative quantity
\[
 B=\frac{|\bm z-\bm r|^2+(g'-g)^2}{2g}
   =g-g'-\frac{\bm r\cdot(\bm z-\bm r)}g
\]
has mean $g-\E g'$ because the last term averages to zero. It therefore suffices to prove $\bm f\cdot(\bm z-\bm r)-Q\le\lambda B$ with $\lambda=1/\sqrt2$.

The vector $(\bm z,g')$ lies on the upper unit hemisphere. Maximizing its scalar product with $(\bm f+\lambda\bm r/g,\lambda)$ gives, for $u=\lambda/g+as$,
\begin{align*}
 &\max_{|\bm z|\le1}\{\bm f\cdot(\bm z-\bm r)-\lambda B\}\\
 &\hspace{12mm}=\sqrt{u^2+g^2s^2+h^2}-u .
\end{align*}
If $Q=0$ then $\bm f=0$. Otherwise $u>0$ since $ga\le1/2$. For $Q>0$ the maximum is at most $Q$ precisely when
\begin{align*}
 \lambda &\ge \frac{g(g^2s^2+h^2)}{2Q}-gas-\frac{gQ}{2}\\
 &=\frac12-gas-\frac12\left(gQ+\frac{g^2(1-g)s^2}{Q}\right).
\end{align*}
By the arithmetic-geometric mean inequality the last line is at most
\begin{align*}
 \frac12+g|s|\big(a-\sqrt{g(1-g)}\big)
 &\le\frac12+\frac{g\sqrt{1-g}}{\sqrt{1+g}+\sqrt g}\\
 &\le\frac12+\frac{\sqrt{g(1-g)}}{\sqrt2+1}
 \le\frac1{\sqrt2}.
\end{align*}
Here we used $1+g\ge2g$ to bound the denominator from below. The simulated score is at most $C_t$ and the mean of $B$ is nonnegative. Averaging over histories and summing the decreases leaves at most the initial $g/\sqrt2=\sqrt{1-\tr\rho_0^2}$, proving Eq.~\eqref{qubit:total}.

The entropy estimate for squared gains in Sec.~\ref{root} of the article also bounds how long a fixed mean advantage can last. If a $q$-qubit strategy gains at least $\epsilon$ per prediction on average over the best $q$-bit strategy, Cauchy--Schwarz gives $N\epsilon^2\le q\ln2/2$. This addresses the question of how communication grows with repeated requests~\cite{GJMjour} under a mean-score comparison with equal memory. Voronova~\cite{Voronova} proves a linear lower bound for Multiple Hidden Matching in a range of request counts with a joint success requirement. Mo and Chiribella~\cite{Mo} count how often a learned rotation beats the fidelity of measuring its program once.

The dependence on accuracy also occurs in bounds on the number of large errors in online state learning~\cite{ACHKN} and on the number of exceptional outputs of a quantum channel~\cite{QR}. The former allows observations of successive measurements, while the latter concerns correlations between parts of an output. Other comparisons concern repeated generation of states from finite memory~\cite{Kawasaki} and sharing a quantum weight across uses of a model~\cite{Nguyen}. The distinction here is that we count the total signed difference from optimal classical prediction over the same test.

\subsection{Bell tests with scores between zero and one}\label{more:bell}

The same comparison applies when successive observers share a Bell experiment with Alice. Alice measures once, with input $x$ and outcome $a$. Bob $t$ receives $y_t$, returns $b_t$ and may pass all his records and quantum systems forward. All alphabets are finite. The finite-dimensional state $\omega_{AB}$ includes all initially shared systems and correlated classical registers, with $B$ denoting the entire side of the Bobs. The inputs $x,y_1,\ldots,y_N$ are mutually independent and independent of the preparation and device randomness. The local instruments are fixed independently of any decomposition of $\omega_{AB}$. They may use the current local input and available local systems, including earlier records on the Bobs' side. There is no communication across the partition, no score feedback and no postselection. For bounded classical communication with no input at the receiver, Rout \emph{et al.}~\cite{Wires} construct a Bell inequality whose violation detects an advantage from shared correlations.

The mean $P_t$ of the score $V_t(x,y_t,a,b_t)\in[0,1]$ is compared with its local value $\beta_t$ for the given input law. To bound the positive excess $\Delta_t=(P_t-\beta_t)_+$ we combine the two estimates above. For a density operator $\tau$ we define
\[
 L(\tau)=
 \begin{cases}
 \sqrt{1-\tr\tau^2},&\operatorname{rank}\tau\le2,\\
 \tr\sqrt\tau-1+\tfrac32 S(\tau),&\operatorname{rank}\tau>2 .
 \end{cases}
\]
In each pure-state decomposition $\omega_{AB}=\sum_j p_j\ket{\psi_j}\langle\psi_j|$ the reduced states on the Bobs' side are $\tau_j=\tr_A\ket{\psi_j}\langle\psi_j|$. We obtain
\begin{align}
 \sum_t\Delta_t &\le \inf\sum_j p_j L(\tau_j),\nonumber\\
 \sum_t\Delta_t^2 &\le \tfrac12 E_F(\omega_{AB}),
 \label{qubit:bell}
\end{align}
where both infima run over all such decompositions and $E_F(\omega_{AB})=\inf\sum_jp_j S(\tau_j)$ is the entanglement of formation in nats~\cite{EOF}.

For Eq.~\eqref{qubit:bell} we first consider one pure component. Refining Alice's measurement to rank-one effects preserves her report $a$. Her setting and refined outcome form a sample $s$ preparing a pure state on the Bobs' side. The mean state is $\tau$ for every setting $x$. The classical comparison uses only the result $\ell$ of one measurement before receiving $y_t$, including the simulated history and, for the linear bound, a guess of $s$. Independence of the mean state from Alice's setting gives $\Pr(\ell\mid x)=\Pr(\ell)$, so the result can serve as shared randomness in the local form
\[
 \sum_\ell\Pr(\ell)\Pr(a\mid x,\ell)\Pr(b_t\mid y_t,\ell).
\]
Its score is at most $\beta_t$ regardless of the size of the record. Summing the Gram matrix estimate in Eq.~\eqref{sm:potential} therefore gives the linear bound with $\tr\sqrt\tau-1+\tfrac32 S(\tau)$. At Schmidt rank at most two the initial support has dimension at most two, so Eq.~\eqref{qubit:total} applies.

For the squared excess the simulated history alone suffices. With $i=(x,a)$, Pinsker's inequality as in Sec.~\ref{root} of the article gives $2\Delta_t^2\le I(i;b_t\mid y^t,b^{t-1})$. Since future settings are independent of Alice's setting and outcome and of the preceding history, the chain rule gives
\[
 2\sum_t\Delta_t^2\le I(i;b^N\mid y^N)\le S(\tau).
\]
The last step is the Holevo bound~\cite{Holevo}, since for each input string the entire output string comes from one measurement of the initial system. The same instruments act on every pure component. Both $\Delta_t$ and $\Delta_t^2$ are convex in $P_t$, so we may average the two bounds and minimize each separately.

\subsection{The gain on any one binary prediction}\label{sec:binone}

Aaronson's learnability theorem~\cite{Aar07} already implies a linear bit cost at fixed one-question accuracy. The following entropy argument gives an explicit constant using only binary labels. With at most two answers per question, for any test length and any one specified step $t$,
\begin{equation}
 (A_t-C_{2^m})_+^2\le\frac{S(\rho_0)}{2(m+1)} .
 \label{eq:binone}
\end{equation}
Here $\rho_0$ is the mean trained state. Holding the question fixed at step $t$ and averaging over all preceding questions and answers gives a binary measurement on the initial memory. The averaging is legitimate because the question law is public and independent of the sample and there is no feedback.

To prove Eq.~\eqref{eq:binone}, we may assume that the score is accuracy. Indeed, given a sample $s$ and question $x$ with mean scores $g_s(x,0),g_s(x,1)$, a synthetic bit $B$ of mean $[1+g_s(x,1)-g_s(x,0)]/2$ gives the same difference in scores between the two answers. The additive change in score is common to both learners.

The classical learner samples $m+1$ independent questions and, given $s$, draws the corresponding bits independently. For the $i$th question, suppose it stores just the preceding $i-1$ bits. Only the earlier questions are shared in advance. Fixing them to a suitable realization gives at least the average score. Conditional on the earlier questions and bits and on the fresh question, the learner can draw an independent answer with the marginal law of the quantum answer $Y_i$ on the fresh question $X_i$ at step $t$. This costs at most $m$ bits and therefore scores at most $C_{2^m}$. In the actual joint law, $B_i$ and $Y_i$ are independent given $s$ and those questions and bits. Replacing their joint law by the product of their marginals changes the probability of equality by at most their total variation distance. Pinsker's inequality and Jensen's inequality give
\[
 2(A_t-C_{2^m})_+^2\le I(B_i;Y_i\mid X^i,B^{i-1}).
\]
Here $X^i$ denotes the synthetic questions. Let $\rho_{i-1}$ be the conditional mean of the initial state given the first $i-1$ pairs. The independent $i$th question leaves this mean unchanged, whereas its label updates the mean to $\rho_i$. The Holevo bound~\cite{Holevo} limits the information on the right to $\E[S(\rho_{i-1})-S(\rho_i)]$. Summing over $i=1,\ldots,m+1$ proves Eq.~\eqref{eq:binone}. Every comparison uses the same initial ensemble and requires no additional quantum copies.

For the whole test we may use the same optimal classical collection at every step. Thus $O(q/\epsilon^2)$ bits suffice to keep each individual gain below $\epsilon$, even if the quantum strategy changes with the step and the horizon. Linear growth is necessary at fixed $0<\epsilon<1/2$ by random access coding~\cite{QRAC}. Suppose training reveals a uniform word $U$ of $q$ bits and the question asks for a uniform coordinate. Orthogonal storage answers perfectly. If a message $M$ of $m$ bits permits mean error at most $\epsilon$, the binary entropy bound gives
\[
 q-m\le H_2(U\mid M)\le\sum_i H_2(U_i\mid M)
 \le q\,h_2(\epsilon),
\]
where the entropies here are in bits. The last inequality follows by encoding each bit as the decoder's guess plus the error bit and using concavity. Thus the least bit count for a fixed tolerance on one prediction is $\Theta_\epsilon(q)$. Summing the upper bound over predictions would cost a factor of the test length. Sections~\ref{sec:lattice} and~\ref{sec:linearbits} show why a different bit count is necessary for the total.

\section{Encoding the history and the remaining state together}
\label{flags:sec}

The encoder has to reproduce the probability of each history for each sample only after averaging over shared lists. That freedom sometimes lets it favour entries carrying extra information about the remaining state. We first determine when this is possible and bound the contribution of the samples for which it fails. Section~\ref{sec:gaussian-decoder} constructs a decoder for the extra information. Section~\ref{sec:sharpupper} determines the required changes in prediction probabilities by completing a square.

The initial matrix $\Psi_0$ has columns $\sqrt{\pi_s}\ket{\psi_s}$ for training samples $s$ of probability $\pi_s$, including any random choice of pure preparation. Its Gram matrix $\rho_0=\Psi_0^\dagger\Psi_0$ has the nonzero spectrum of the initial mean memory state. We denote the projection onto the Gram matrix support by $\Pi$ and the sample projections by $T_s=\ket s\langle s|$ on the full sample space. We keep this space fixed. Although there can be many samples, $\sum_s\tr(\Pi T_s)=\tr\Pi\le D$. Inverses are taken on the support. We omit branches of probability zero from conditional formulas and retain the original law on null histories needed to complete a measurement.

A history $h$ records past inputs and individual Kraus outcomes. The product $K_h$ of the corresponding Kraus operators includes the square roots of the input probabilities. Its effect $M_h=K_h^\dagger K_h$ is the sum of its children's effects. The conditional probability given the sample, the marginal probability and the trace are
\[
 p_h(s)=\langle\psi_s|M_h|\psi_s\rangle,\quad
 p_h=\sum_s\pi_s p_h(s),\quad \tau_h=\tr M_h .
\]
At each depth the effects sum to the identity. At histories of positive probability we use
\[
 \Psi_h=K_h\Psi_0/\sqrt{p_h},\quad
 \rho=\rho_h=\Psi_h^\dagger\Psi_h,\quad S=\sqrt\rho .
\]
In particular $p_h\tr(\rho T_s)=\pi_s p_h(s)$. Every $\rho_h$ is supported on $\Pi$, and the probability-weighted average of the children's Gram matrices is $\rho_h$. Since the columns of $S$ have the same inner products as those of $\Psi_h$, they represent the same conditional ensemble up to an isometry.

\subsection{Changing the law of an additional outcome}

The decoder can distinguish $2^m$ messages, while the history effects act on a space of dimension $D=2^q$. To use all the messages we set $R=2^{m-q}$ and take $R$ identical blocks of every effect. On a state confined to the first block, $M_h\otimes\Id_R$ has exactly the old probability but trace $R\tau_h$. Only the construction of the classical list uses these blocks. The actual register, its Gram matrices and the rank bound $\tr\Pi\le D$ are unchanged.

For $m\ge q$ we put $\delta=2^{-m/50}$ and take $q$ large enough that $\delta\le1/8$. A prefix $g$ with $\tau_g>0$ excludes a sample $s$ from the Gaussian construction if
\[
 p_g\ge \tau_g/(D\delta) \quad\text{or}\quad
 p_g(s)\ge\delta^3 R\tau_g .
\]
The first test removes histories where the ordinary measurement already suffices. The second keeps the sample-dependent probability small enough to vary the choice of a list entry. We denote by $L_s(t)$ the histories at depth $t$ for which neither exclusion occurs at any prefix, including the history itself. Their probability given the sample,
\[
 m_s(t)=\sum_{h\in L_s(t)}p_h(s)
\]
is nonincreasing in $t$. At depth $t$ a sample $s$ is good at $h$ if $h\in L_s(t)$ and $m_s(t)\ge\delta$. All other samples are bad at $h$. Once a sample becomes bad along a path it remains bad. For a fixed $s$ and depth, either there are no good histories or their total probability given $s$ is at least $\delta$.

Saha \emph{et al.}~\cite{Saha} use the theorem of Frenkel and Weiner~\cite{FW} for predictions obtained by processing the outcome of one parent measurement. The determinant criterion in the proof of Ref.~\cite{FW} also allows us to vary the outcome law. For a finite positive operator-valued measure (POVM) $\{E_j\}$ on the enlarged space, prescribed outcome laws $P'_s$ admit a simulation by a mixture of protocols with $2^m$ messages if, for every $s$ and set $A$ of outcomes,
\begin{equation}
 P'_s(A)\le 1-\det\left(\Id-\sum_{j\in A} E_j\right).
 \label{flags:hall}
\end{equation}
We split the effects into rank-one terms $u_i u_i^\dagger$, retaining their outcome labels. The shared list consists of $2^m$ columns of the matrix $[u_i]_i$, drawn as a set with probability equal to the squared modulus of their determinant. By Cauchy--Binet these probabilities sum to one. Summing over sets avoiding $A$ gives the determinant in Eq.~\eqref{flags:hall}.

For each sample the encoder must distribute the probability of each list over its labels to obtain marginals $P'_s$. By the max-flow min-cut theorem this is possible whenever the demand of every subset of labels is at most the mass of lists meeting it, exactly Eq.~\eqref{flags:hall}. The encoder specifies a column of the selected list. The decoder uses only the column index and the fresh input. Averaging over lists reproduces the prescribed laws. For each prediction we may fix a list scoring at least as well as this average.

For a fixed sample $s$ the original measurement law is $P(j)=\langle\psi_s,0|E_j|\psi_s,0\rangle$. To bound the determinant in Eq.~\eqref{flags:hall} we separate the contributions along the sample state and orthogonal to it,
\[
 t_A=P(A),\qquad z_A=\sum_{j\in A}(\tr E_j-P(j)).
\]
In a basis starting with $\psi_s\otimes\ket0$, Hadamard's inequality and $1-u\le e^{-u}$ give
\[
 \det\left(\Id-\sum_{j\in A} E_j\right)
 \le(1-t_A)e^{-z_A}.
\]
In particular the unmodified law $P$ satisfies Eq.~\eqref{flags:hall}. We allow a modification that retains at least half the probability of every outcome and increases probabilities only on a set $J$ satisfying
\begin{align}
 P(J)&\ge\delta/2,\qquad P(j)\le\delta^3\tr E_j
       &&(j\in J),\nonumber\\
 P'_s(j)&\le\delta^{-1}P(j) &&(j\in J).
 \label{flags:modify}
\end{align}
If $z_A\ge\ln 2$, the retained probability outside $A$ is at least $(1-t_A)/2$, which already bounds the determinant from above. Otherwise Eq.~\eqref{flags:modify} gives
\[
 P(A\cap J)\le\frac{\delta^3 z_A}{1-\delta^3},
 \qquad 1-t_A\ge P(J)-P(A\cap J)\ge\delta/3 .
\]
Consequently
\begin{align*}
 P'_s(A)-t_A
 &\le(\delta^{-1}-1)\frac{\delta^3 z_A}{1-\delta^3}
 \le\delta^2 z_A\\
 &\le (1-t_A)(1-e^{-z_A}),
\end{align*}
where $1-e^{-z_A}\ge z_A/2$ in this range. This proves Eq.~\eqref{flags:hall} for arbitrary subsets, including those containing outcomes from both good and bad histories.

We first attach a random mark $r$ of law $\mu_h$ to each history, using the effects $\mu_h(r)(M_h\otimes\Id_R)$. At good histories we can prescribe any mark law with density in $[1/2,\delta^{-1}]$ relative to $\mu_h$, depending on $s,h$ and independent of the fresh input. At bad histories the law remains $\mu_h$. For a sample with good histories, the set $J$ of all outcomes at these histories satisfies Eq.~\eqref{flags:modify} since $p_h(s)\le\delta^3 R\tau_h$ there. The history marginal $p_h(s)$ is unchanged.

For continuous marks we can first sample a full prediction table given the mark, using the prescribed decoder on each input. Passing to the finite set of tables preserves both density bounds and the expected score on each input.

\subsection{Separating the scores of the two sets of samples}

The decoder generally cannot tell whether the sample is good or bad. To separate the two contributions, we use a common baseline. At a fixed history $h$ and fresh input $x$ the quantum learner predicts with probabilities $w_y$. The score $g_s(y)=\sum_i\Pr(R=i\mid s)g(i,x,y)$ of reporting $y$ given $s,x$ is defined even if $w_y=0$. Drawing from $w$ regardless of $s$ gives the baseline. For a set $A$ of samples at $h$ we use
\begin{align*}
 f_s(y)&=g_s(y)-\sum_z w_zg_s(z),\\
 F_{A,y}&=\sum_{s\in A} f_s(y)T_s,\qquad
 X_A=\sum_{s\in A}T_s .
\end{align*}
For the full set we write $F_y$. Each Kraus outcome $b$ at $x$ has probability $p_b$, prediction $y(b)$ and resulting Gram matrix $\sigma_b$. Since $\sum_b p_b\sigma_b=\rho$ and $\sum_{b:y(b)=y}p_b=w_y$, the quantum excess over the baseline from $A$ is
\begin{equation}
 Q_A=\sum_b p_b\tr F_{A,y(b)}(\sigma_b-\rho).
 \label{flags:excess}
\end{equation}

The encoder can help on one group $A$ without telling the decoder whether the sample belongs to it. Given $h$, before the input arrives, the encoder performs a measurement $\{N_k\}$ with probability $1/2$ and attaches a sign to the outcome $k$. Otherwise it records $0$. For $0$ the decoder draws its prediction from $w$. For sign $\pm$ it draws from $w_y[1\pm d_k(y)]$, where $|d_k(y)|\le1$ and $\sum_y w_yd_k(y)=0$.

Initially the signs have unconditional probabilities $1/3,1/6$, respectively. On good histories for the actual sample the encoder transfers half the positive mass to $0$, so the signed adjustments cancel there. Only the mass of $0$ increases. We again repeat the joint effects in $R$ blocks. On good histories the outcomes $(h,0)$ have effects $(M_h\otimes\Id_R)/2$, hence satisfy Eq.~\eqref{flags:modify}. Their original total mass is at least $\delta/2$ whenever any transfer is required. The difference between the sign probabilities gives one sixth of the excess on the bad group and zero on the good group.

As the history grows, samples can enter the bad group. To account for these changes we weight the samples by $B=\operatorname{diag}(b_s)>0$ with $B\ge X_A$. The encoder uses the square-root measurement of the columns of $\Psi_h\sqrt B$, whose Gram matrix is $\Omega=\sqrt B\rho\sqrt B$. The matrix $N$ of measurement vectors satisfies $N^\dagger\Psi_h\sqrt B=\sqrt\Omega$. The completion off the posterior span is arbitrary. Under the actual sample law the joint probability of $s,k$ is therefore $|(\sqrt\Omega)_{ks}|^2/b_s$. For the adjustment $d_k(y)={\bf1}_{k\in A} f_k(y)/b_k$ the excess before the sign factor is
\begin{align}
 R_A(B)&=\sum_y w_y\tr(H_y\sqrt\Omega H_y\sqrt\Omega),\nonumber\\
 H_y&=B^{-1/2}F_{A,y}B^{-1/2} .
 \label{flags:pgm}
\end{align}
For the full ensemble with $B=\Id$ the decoder needs no signs and recovers Eq.~\eqref{recovered}.

\subsection{The cost of the bad samples}

At each history we can bound the quantum excess left after deducting a multiple of the gain in Eq.~\eqref{flags:pgm} by the decrease in a weighted potential,
\[
 \Phi_B(\rho)=\tr\sqrt{B^{1/2}\rho B^{1/2}}
             =\tr\sqrt{S B S}.
\]
For $X_A\le B\le 2\Id$ and any $\eta>0$ we have
\begin{align}
 Q_A-\eta R_A(B)
 &\le 2\sqrt2(1+\eta^{-1})\nonumber\\
 &\quad{}\times\left[\Phi_B(\rho)-\sum_b p_b\Phi_B(\sigma_b)\right].
 \label{flags:drop}
\end{align}
For a given branch we use $\Omega_b=B^{1/2}\sigma_b B^{1/2}$, $U=\sqrt{\Omega_b}-\sqrt\Omega$ and $H=H_{y(b)}$. By Eq.~\eqref{flags:excess} the branch contributes $\tr H(\Omega_b-\Omega)$ before the subtraction. We have $\|H\|_\infty\le1$ since $-X_A\le F_{A,y}\le X_A$. On the support of $\Omega$ the eigenvalues of $\sqrt\Omega$ are denoted by $a_j$. Completing the square as in Eq.~\eqref{complete}, with $\sqrt\eta H$ and $U/\sqrt\eta$, bounds the terms linear in $U$ after subtracting $\eta\tr(H\sqrt\Omega H\sqrt\Omega)$ by
\[
 \sum_{j,l}\frac{(a_j+a_l)^2}{4\eta a_ja_l}|U_{jl}|^2
 \le\frac{\sqrt2}{\eta}\tr(U\Omega^{-1/2}U).
\]
Here $a_j\le\sqrt2$ and $\tr H U^2\le\sqrt2\tr(U\Omega^{-1/2}U)$. Expanding the last trace and using $\sum_b p_b\Omega_b=\Omega$ gives twice the difference in Eq.~\eqref{flags:drop} upon averaging. This argument requires no commutation between $\rho$ and $B$. For $B=\Id$ the factor $\sqrt2$ can be omitted.

To sum Eq.~\eqref{flags:drop} we must allow for changes in the weights. Let $A_h$ be the set of bad samples at history $h$. Along a path this set can only grow, so its projection $X_h=X_{A_h}$ can only increase. With $\varepsilon=\sqrt\delta$ we choose $B_h=X_h+\varepsilon\Id$, so the increase is $Y_h=X_h-X_{\rm parent}$, with initial parent projection zero. The resulting change in potential satisfies
\begin{align}
 \Phi_{B_h}(\rho_h)-\Phi_{B_h-Y_h}(\rho_h)
 &\le\frac{\tr(Y_h S_h)}{2\sqrt\varepsilon},
 \qquad S_h=\sqrt{\rho_h}.
 \label{flags:increase}
\end{align}
By concavity the increment is at most the derivative of the trace of the square root at $S_h(B_h-Y_h)S_h$ in direction $S_hY_hS_h$. The starting matrix dominates $\varepsilon\rho_h$, and the inverse square root reverses order on its support, giving Eq.~\eqref{flags:increase}.

Each sample can join the bad group only once along a path. We sum $p_h\tr(Y_h S_h)$ according to the reason it joins, giving the first test precedence.

At the first crossing of $p_h\ge\tau_h/(D\delta)$ the trace norm inequality gives
\[
 \tr S_h=\frac{\|K_h\Psi_0\|_1}{\sqrt{p_h}}
 \le\sqrt{\tau_h/p_h}\le \sqrt{D\delta}.
\]
No such history extends another. Their probabilities therefore sum to at most one, so these prefix-free histories contribute at most $\sqrt{D\delta}$.

For fixed $s$ the first crossings of $p_h(s)\ge\delta^3 R\tau_h$ are also prefix-free. Since their probabilities given $s$ sum to at most one, their traces $\tau_h$ sum to at most $\delta^{-3}/R$. On paths that pass the first test, $p_h<\tau_h/(D\delta)$ and $S_h\le\Pi$. Thus the second contribution is at most $\delta^{-4}\sum_s\tr(T_s\Pi)/(RD)\le\delta^{-4}/R$.

The remaining entries arise when $m_s(t)$ first falls below $\delta$. We denote this part of $Y_h$ by $Y'_h$. For each $s$ this occurs at most at one depth, with conditional mass below $\delta$. It follows that
\[
 \sum_h p_h\tr(Y'_h\Pi)\le D,\qquad
 \sum_h p_h\tr(Y'_h\rho_h)\le\delta .
\]
Since $\Pi S_h=S_h$, Cauchy--Schwarz bounds the last contribution by $\sqrt{D\delta}$.

The mean decrease $\Delta_h(B_h)$ is the bracket in Eq.~\eqref{flags:drop} averaged over the input. Summing the decreases leaves the starting potential $\Phi_{\varepsilon\Id}(\rho_0)$ and the increments in Eq.~\eqref{flags:increase}. Dropping the nonnegative terminal potentials gives
\begin{align}
 \sum_h p_h\Delta_h(B_h)
 &\le \sqrt{D\varepsilon}
 +\frac{2\sqrt{D\delta}+\delta^{-4}/R}
 {2\sqrt\varepsilon}\nonumber\\
 &=O(\sqrt D\,\delta^{1/4}).\label{flags:budget}
\end{align}
The last step uses $\delta^{-9/2}=2^{9m/100}\le R\sqrt D$ since $m\ge q$. This bounds the total excess on bad samples after subtracting any fixed positive multiple of $R_{A_h}(B_h)$, up to a constant depending on that multiple. All comparisons retain the same history law and baseline. We next construct the decoder for the good samples.

\section{How to send a small change in many probabilities}
\label{sec:gaussian-decoder}

The encoder knows a direction $v$ and can favour a Gaussian vector with projection of order $\sqrt m$ along it. Only the decoder knows which projections the question will call for. Selecting the largest of a short list gives a further factor of order $\sqrt{\ln n}$. A fixed error per prediction would accumulate even as the requested changes become arbitrarily small. We will need an error quadratic in those changes.

For $m$ bits and $2\le n\le m^{1/20}$ candidates we set $a=\sqrt m/40$ and $K=\sqrt{m\ln n}$. For a real vector $\|v\|\le1$ let $\ell_v$ denote the density of $\mathcal N(av,\Id-vv^{\mathsf T}/2)$ relative to standard Gaussian measure. With $u=v\cdot x$ and $d=\|v\|^2$ we have
\[
 \ell_v(x)=\frac{\exp[a^2-(u-2a)^2/(4-2d)]}{\sqrt{1-d/2}} .
\]
This gives $\ell_v\le\sqrt2\,e^{a^2}$. To bound the error in the linear approximation, we write the exponent as $au-(u^2-2adu+2a^2d)/(4-2d)$. Since $e^t\ge1+t$, the subtracted fraction bounds the shortfall of the density below its linear approximation. Both $\ell_v$ and $1+au$ integrate to one, so twice the mean of this fraction bounds the mean absolute error,
\begin{equation}
 \E|\ell_v-1-au|\le (1+2a^2)d .\label{eq:gaussian-curvature}
\end{equation}

\begin{lemma}\label{lem:gaussian-decoder}\pdfbookmark[2]{Lemma S1. Selecting an answer from Gaussian projections}{jump-lem-gaussian-decoder}
The labels $b$ have a finite law $p$. Suppose the real vectors $r_b$ satisfy
\[
 \E_p r_b=0,\quad
 \E_p r_b r_b^{\mathsf T}\preceq m^{4/5}\Id,\quad
 \max_b\|r_b\|\le cK
\]
for a sufficiently small absolute $c>0$ and all large $m$. There is a randomized decoder independent of $v$ whose output law is $p$ on a standard Gaussian $g$. If $g$ instead has density $\ell_v$, its output law $p'$ satisfies
\begin{equation}
 \sum_b |p'_b-p_b(1+v\cdot r_b)|
 \le O(n)\,\E_p(v\cdot r_b)^2 .
 \label{eq:gaussian-error}
\end{equation}
\end{lemma}

\emph{Proof.}
For $n$ independent standard normal coordinates, the mean $\mu=\E\max_i|X_i|$ is at least $c_*\sqrt{\ln n}$ for an absolute $c_*>0$. Indeed the interval $[\sqrt{\ln n},1+\sqrt{\ln n}]$ has probability $n^{-1/2+o(1)}$ per draw, so at least one draw falls there with probability tending to one. Reducing $c_*$ covers the remaining $n\ge2$.

The decoder draws $n$ independent candidates $b_i$ from $p$. For the matrix $T$ with columns $r_{b_i}/a$, the acceptance test is $A=\{\|T\|_{\rm op}\le\mu/8\}$. Even given $b_i=b$, its probability $h_b$ is at least $1/2$. The diagonal of $T^{\mathsf T}T$ is bounded by $\mu^2/128$ for small $c$, and each off-diagonal entry still has second moment $O(m^{-1/5}\ln n)$ by conditioning on one label and using the covariance bound for the other. The expected sum of their squares is $O(n^2 m^{-1/5}\ln n)=o(1)$.

The scoring matrix $B$ has columns $2{\bf1}_A r_{b_i}/(a\mu h_{b_i})$, so $\|B\|_{\rm op}\le1/2$. Dividing by $h_{b_i}$ corrects for the dependence of acceptance on the candidate. Even if $A$ fails, the decoder keeps the list, setting $B=0$. In either case it scores the candidates using
\[
 X=B^{\mathsf T}g+(\Id-B^{\mathsf T}B)^{1/2}\xi
\]
with $\xi$ an independent standard Gaussian. Regev's strategy~\cite{Reg} chooses the largest signed coordinate. Here the decoder chooses the largest $|X_i|$ and reports its candidate if $X_i>0$, drawing afresh from $p$ otherwise.

Given the list, $X$ is standard under the original law, so averaging over lists gives output law $p$. Changing the density of $g$ to $\ell_v$ changes that of $X$ to $\ell_{B^{\mathsf T}v}$. Under the standard law, conditional on the winning index and sign, the winner has mean $\pm\mu$ and all others have mean zero. The two signs are equally likely, so the linear term in the density changes the output probability of $b$ by
\[
 \frac1n\sum_i\E\left[
 \frac{{\bf1}_A}{h_{b_i}}(v\cdot r_{b_i})
 ({\bf1}_{b_i=b}-p_b)\right]=p_b\,v\cdot r_b .
\]
Here the acceptance correction cancels the conditional acceptance probability, and the mean of $r_b$ vanishes. The remaining error is $O(m)\E\|B^{\mathsf T}v\|^2$ by Eq.~\eqref{eq:gaussian-curvature}. Substituting the columns of $B$ gives Eq.~\eqref{eq:gaussian-error}. \hfill$\square$

\section{The upper bound for the total gain}\label{sec:sharpupper}

To choose the changes in prediction probabilities for Lemma~\ref{lem:gaussian-decoder}, we work at a fixed history and input with $S=\sqrt\rho$ and $U_b=\sqrt{\sigma_b}-S$. We write $\E_b$ for the branch average and use the good samples of Sec.~\ref{flags:sec}. With $f_{sb}=g_s(y(b))-\sum_c p_c g_s(y(c))$ and $F_b=\sum_{s\ {\rm good}}f_{sb}T_s$, we form the diagonal score operator on the full sample space before compressing it to the support of $S$. On this support $\E_b F_b=0$ and $\|F_b\|_{\rm op}\le1$.

For the good samples, Eq.~\eqref{flags:excess} expresses the gain as $\E_b\tr F_b(SU_b+U_bS+U_b^2)$. The quadratic term costs at most $\E_b\tr U_b^2$. We choose the classical response by asking how large the linear term can be after subtracting two quantities whose sums are bounded in Eq.~\eqref{drop}.

\subsection{The best response from a single square}

On the support of $S$ let $H_b=SF_bS$ and $X_b=\sqrt{\sigma_b}\,S^{-1}$. Then $\E_b H_b=0$ and $\E_b X_b^\dagger X_b=\Id$, since $\E_b\sigma_b=S^2$. We take $\lambda=c_2 K$ with $c_2>0$ small and $L=S/\lambda+c_3 n S^2$ with $c_3$ a sufficiently large absolute constant. For any family $Z$ with $\E_b Z_b^\dagger Z_b=\Id$ put
\[
 \mathcal R(Z)=2\operatorname{Re}\E_b\tr H_b Z_b
              -\E_b\|(Z_b-\Id)\sqrt L\|_2^2 .
\]
At $Z=X$ the first term is the required linear gain because $X_b-\Id=U_b S^{-1}$. The second is the mean of $\tr(U_b S^{-1} U_b)/\lambda+c_3 n\tr U_b^2$.

Expanding the square leaves $2\operatorname{Re}\E_b\tr (L+H_b)Z_b-2\tr L$. Thus we need only normalize $L+H_b$ on the right. With
\[
 W=(L^2+\E_b H_b^2)^{1/2},\qquad Y_b=(L+H_b)W^{-1},
\]
we have $\E_b Y_b^\dagger Y_b=\Id$. Since $WY_b^\dagger=L+H_b$, expansion gives
\[
 \mathcal R(Y)-\mathcal R(Z)=\E_b\|(Z_b-Y_b)\sqrt W\|_2^2 .
\]
The family $Y$ optimizes a comparison over matrices. We do not need to implement it as a quantum operation.

Only the centred part $P_b=Y_b-\E_cY_c=H_bW^{-1}$ contributes to the gain. Writing $M=\E_b P_b^\dagger P_b$ and $T=\E_b\tr H_bP_b=\tr WM$, we have $\mathcal R(X)\le\mathcal R(Y)\le2T$, or
\begin{align}
 2\operatorname{Re}\E_b\tr H_b X_b
 &\le 2T+\E_b\left[\frac{\tr U_b S^{-1} U_b}{\lambda}
                         +c_3 n\tr U_b^2\right].
 \label{eq:onesquare}
\end{align}
The decoder will recover $2T$. For its error estimate we use $M\preceq\Id$ by centring and $T\ge c_3 n\tr S^2 M$ because $W\succeq L$ by operator monotonicity of the square root. Also $\|SW^{-1}\|_{\rm op}\le\lambda$ since $W^2\succeq L^2\succeq S^2/\lambda^2$.

\subsection{Why two Gaussian vectors suffice}

Each sample of posterior probability $\pi_{s|h}=\Pr(s\mid h)>0$ is represented by the unit vector $v_s=S\ket{s}/\sqrt{\pi_{s|h}}$. The identities
\begin{align*}
 \sum_s\pi_{s|h}v_sv_s^\dagger&=S^2,\\
 \sum_{s\ {\rm good}}\pi_{s|h}\E_b f_{sb}
             \operatorname{Re}\langle v_s,P_bv_s\rangle&=T
\end{align*}
follow from the column representation and the expansion of $F_b$. The encoder must therefore convey the same vector on both sides of $P_b$ before knowing the input that determines this matrix.

We use real coordinates for complex vectors, so the dot product is the real part of the Hermitian product. Each history carries two independent standard Gaussian marks $g,z$ in these coordinates. For a bad sample the encoder leaves their law unchanged. For a good sample it keeps the original law with probability $1/2$. Otherwise, with $v=v_s$, it draws $g,z$ independently with density $\ell_v$ each, conditioning $z$ alone on
\[
 \|S(z-av)\|\le2 .
\]
The event has probability at least $1/2$ because the expected squared norm is at most $2\tr S^2=2$. By symmetry $w=z/a$ still has mean $v$ in this component. The mixture density lies between $1/2$ and $1/2+2e^{2a^2}\le\delta^{-1}$ for large $m$. The mark construction in Sec.~\ref{flags:sec} therefore preserves the distribution of every history.

Given $h,w$ and the input, the decoder forms
\[
 r_b=12P_b^\dagger w .
\]
The decoder applies Lemma~\ref{lem:gaussian-decoder} to $g$ if its hypotheses hold, and draws $b$ directly from $p$ otherwise. In either case it reports $y(b)$. The test uses neither $v$ nor $g$, so the original law gives the baseline even conditional on $w$.

In the shifted component the test always passes for large $m$. Centring gives $\E_b P_b=0$. With $e=w-v$, the conditioning gives $\|Se\|\le2/a$, hence $\|r_b\|\le12\lambda(1+2/a)$, small enough for our choice of $c_2$. For any real unit vector $u$ the covariance condition follows from
\begin{align*}
 \tfrac1{12}\big(\E_b(u\cdot r_b)^2\big)^{1/2}
 &\le\big(\E_b|\langle v,P_bu\rangle|^2\big)^{1/2}
      +\|Se\|\|SW^{-1}u\|\\
 &\le 1+2\lambda/a=O(\sqrt{\ln n}),
\end{align*}
where we used $M\preceq\Id$. Conditioning on $w$ leaves $g$ independent with density $\ell_v$. For any fixed real vector $u$, symmetry and the probability of the conditioning event give
\[
 \E(w\cdot u)^2\le(v\cdot u)^2+2\|u\|^2/a^2
\]
in this component. Taking $u=P_bv$ bounds the mean square in Eq.~\eqref{eq:gaussian-error} along the signal alone. The total score error at this history and input is at most
\[
 O(n)\sum_s\pi_{s|h}\E_b\|P_bv_s\|^2
 =O(n)\tr S^2M\le O(1/c_3)T .
\]

\subsection{Summing the gains for any number of bits}\label{sec:more-bits-upper}

The encoder and decoder choose the Gaussian or the weighted measurement comparison with equal probability before training. Only half the Gaussian trials use the shifted law, so the coefficient $12$ gives $12/4=3$ after averaging. The signed measurement contributes half of $R_{A_h}(B_h)/6$. Their combined gain over the baseline is at least
\[
 (3-O(1/c_3))T+R_{A_h}(B_h)/12 .
\]
Taking $c_3$ large enough covers the $2T$ in Eq.~\eqref{eq:onesquare}, even when $T=0$. The coefficient $1/12$ is the choice of $\eta$ in Eq.~\eqref{flags:drop}. Both comparisons use just $2^m$ messages, so the classical score averaged over histories and inputs is at most $C_{2^m}$.

The remaining bounds are nonnegative after the branch average, hence apply to the positive part of each gain. By Eq.~\eqref{drop} the two terms in brackets in Eq.~\eqref{eq:onesquare}, together with the original quadratic term, sum to at most $2\sqrt D/\lambda+(c_3 n+1)\ln D$. The cost of the excluded samples in Eq.~\eqref{flags:budget} is $O(\sqrt D\,\delta^{1/4})$, absorbed by $\sqrt D/\lambda$ since $\delta^{1/4}=2^{-m/200}$. Thus for $m\ge q$, $2\le n\le m^{1/20}$ and sufficiently large $q$,
\begin{equation}
 \sum_t(A_t-C_{2^m})_+
 =O\!\left(\sqrt{\frac{D}{m\ln n}}+n\ln D\right).
 \label{eq:more-bits-upper}
\end{equation}
The constant is absolute. For fixed $0<\varepsilon<1$ and $q\le m\le D^{1-\varepsilon}$, the choice $n=\lfloor m^{\varepsilon/20}\rfloor$ gives $\ln n\asymp_\varepsilon\ln m$ and
\[
 n\ln D\sqrt{m\ln m/D}
 =O((\ln D)^{3/2}D^{-9\varepsilon/20})=o(1).
\]
This proves the upper half of Eq.~\eqref{exponent}. Theorem~\ref{bound} covers the remaining finite values of $q\ge2$ by increasing the constant.

Equation~\eqref{eq:more-bits-upper} also gives an absolute bound nearer the upper end of the range. For $2q\le m\le D/(\ln D)^4$ put $H=\min(m,D/m)$ and $n=\lfloor H^{1/20}\rfloor$. The ratio of $n\ln D$ to $\sqrt{D/(m\ln H)}$ is at most $(\ln D)^{3/2}(D/m)^{-9/20}=o(1)$. The bound is therefore $O(\sqrt{D/(m\ln H)})$, with a smaller logarithm when $m>\sqrt D$.

\subsection{How many bits per dimension suffice}\label{sec:lattice}

To bound the lead when $m$ is comparable with $D$, the classical learner can round the conditional state twice. A transition probability is quadratic in the state vector. Using independent estimates for its two factors preserves its mean. Some estimates of probabilities may be negative, but their total negative mass can be charged to the decrease in $\tr\sqrt\rho$. We prove
\[
 \sum_t(A_t-C_{2^m})_+
 \le
 \begin{cases}
  O_a(1)& m\ge aD,\ a>0,\\
  c_1\,2^{-m/D}&m\ge c_0D ,
 \end{cases}
\]
for fixed $a>0$, large $q$ and absolute $c_0,c_1$. The comparison concerns the expected score over the test. Simulating arbitrary quantum measurement statistics is a different communication problem~\cite{Mont}.

\emph{The state to round.}
Here we use the first $q$ bits to select the simulated history $h$ by Lemma~\ref{lem:advance}. On the support of $S=\sqrt\rho$ the sample $s$ specifies the unit vector $v=S\ket{s}/\sqrt{\pi_{s|h}}$, where $\pi_{s|h}=\Pr(s\mid h)>0$. Thus $\E_s vv^\dagger=S^2$. For a fresh question let $p_b$ be the probability of branch $b$ and $\sigma_b$ the Gram matrix after this branch. With
\[
 \Gamma_b=(\sqrt{\sigma_b}-S)S^{-1},\qquad
 Q_b=(\Id+\Gamma_b)^\dagger(\Id+\Gamma_b),
\]
the branch probability given $s$ is $p_b v^\dagger Q_bv$, since $(\Id+\Gamma_b)v=\sqrt{\sigma_b}\ket{s}/\sqrt{\pi_{s|h}}$. We have $\E_b Q_b=\Id$ for $b$ drawn from $p$, by $\E_b\sigma_b=S^2$.

\emph{Encoding before the question.}
Given $s,h$, the learner rounds $v$ twice independently to obtain the unbiased estimates $w=v+e$ and $z=v+f$. For step size $0<\delta\le1$ we require
\[
 \E[ee^\dagger\mid s,h]\preceq4\delta^2\Id,\qquad
 \E[ee^\dagger\mid h]\preceq\sqrt2\,\delta S
\]
and the same bounds for $f$.

In an eigenbasis of $S$ write the real and imaginary parts as $2D$ real coordinates $u_i$, padding with zeros. Place consecutive intervals of lengths $|u_i|/\delta$ in $[0,L)$ with $L=\lceil\sqrt{2D}/\delta\rceil$. They fit by Cauchy--Schwarz. We use stratified resampling~\cite{Kit}, drawing one independent uniform point in each unit interval with integer endpoints. The rounded coordinate is $\delta\,\operatorname{sgn}(u_i)$ times the number of points in its interval. Its mean is $u_i$.

Each point contributes a categorical draw, with the unused length assigned to a dummy outcome. For probabilities $r$ its covariance is $\operatorname{diag}r-rr^{\mathsf T}\preceq\operatorname{diag}r$. Entirely occupied unit intervals contribute zero covariance. Since only the two ends of each coordinate interval can be partial, restoring signs and scale bounds the real error covariance by the diagonal matrix with entries $\min(2\delta^2,\delta|u_i|)$. Returning to complex coordinates adds the two bounds for each component. The second estimate follows from $\E_s|v_j|\le S_{jj}$ in this basis.

\emph{Decoding after the question.}
The learner forms
\[
 X_b=1+\operatorname{Re}z^\dagger(Q_b-\Id)w .
\]
The signed weights $p_bX_b$ sum to one for every $w,z$ and have exactly the desired conditional means. The decoder draws a branch with probability proportional to $p_b(X_b)_+$ and gives its answer. For scores in $[0,1]$ this costs at most the removed negative mass, since normalization removes the same mass from the positive weights.

In estimating this loss we average over the posterior sample, the rounding and the independent branch law $p$. We write $H=\Gamma_b$, $u=v+Hv$ and
\[
 R=\E_b\tr \Gamma_b S \Gamma_b^\dagger .
\]
By the covariance bounds, $\E\|He\|^2\le\sqrt2\,\delta R$. Since $S^2\preceq S$, we also have $\E\|Hv\|^2\le R$. Expanding $X_b$ gives
\begin{align*}
 X_b&=\operatorname{Re}(u+Hf)^\dagger(u+He)+\xi,\\
 \xi&=\operatorname{Re}\big[(e+f)^\dagger Hv+f^\dagger He+e^\dagger Hf\big].
\end{align*}
For example, conditioning on $s,b,e$ gives $\E|f^\dagger He|^2\le4\delta^2\E\|He\|^2$. Treating the other terms in the same way gives $\E\xi^2=O(\delta^2 R)$. Twice the real part in the first line is
$\|u\|^2+\|u+He+Hf\|^2-\|He\|^2-\|Hf\|^2$. The event $\|u\|<1/2$ requires $\|Hv\|>1/2$ and has probability at most $4R$. On that event the contribution of $|\xi|$ to its mean is $O(\delta R)$ by Cauchy--Schwarz. Elsewhere $(-1/8-\xi)_+\le2\xi^2$. Consequently $\E(-X_b)_+=O(\delta R)$.

Averaged over histories and fresh questions, the classical score is at most $C_{2^m}$ whenever the indices fit in $m$ bits. Each positive gain is therefore bounded by the corresponding mean of $O(\delta R)$. With $U_b=\sqrt{\sigma_b}-S$ we have $R=\E_b\tr U_b S^{-1}U_b$. By Eq.~\eqref{drop} its means sum to at most $2(\tr\sqrt{\rho_0}-1)$, giving a total bound of $O(\delta\sqrt D)$.

\emph{Counting bits.}
Each vector is a histogram of $L$ draws on $4D$ signed coordinates and a dummy outcome. With $\delta=B/\sqrt D$ the two histograms and the history require at most
\[
 q+2\left\lceil\log_2\binom{L+4D}{L}\right\rceil
\]
bits. Dividing by $D$ gives a limit superior at most
$2(\sqrt2/B)\log_2[\mathrm e(1+4B/\sqrt2)]$.
Choosing $B$ large enough for a given $a>0$ proves the first assertion.

For $\delta\sqrt D\le1$ it is cheaper to describe the first vector by its signs and unsigned counts. There are at most $2^{2D}\binom{L+2D}{2D}$ possibilities. Each rounded real coordinate lies within $2\delta$ of its true value, so the second vector can be specified by one of nine differences per coordinate. Using $\binom{n}{k}\le(\mathrm{e}n/k)^k$, the total cost including the history is at most
\[
 q+2D\log_2\frac{c}{\delta\sqrt D}
\]
for an absolute $c$. Taking $\delta\sqrt D=c'\,2^{-m/(2D)}$ with $c'$ large enough fits the budget, and $m\ge c_0D$ ensures $\delta\sqrt D\le1$ for sufficiently large $c_0$. This gives exponential decay. The next construction doubles the exponent to obtain the second assertion.

\emph{Rounding the component along the state more accurately.}
When $\|u\|$ is small, $Hv$ is close to $-v$. The term in $\xi$ linear in
the rounding errors then depends mainly on their components along $v$.
Controlling these components improves the bound to
\[
 \sum_t(A_t-C_{2^m})_+\le c_2\,2^{-m/D}
 \qquad(m\ge c_3 D)
\]
for absolute constants $c_2,c_3$.

For $0<r\le1$ we set $\tau=rD^{-1/4}$. In the eigenbasis of $S$, a global phase makes a largest
complex coordinate of $v$ real and positive without changing $vv^\dagger$.
For each real coordinate of magnitude $a_i$, the encoder uses the interval
\[
 [l_i,h_i]=\tau^2[k_i^2,(k_i+1)^2],
 \qquad k_i=\lfloor\sqrt{a_i}/\tau\rfloor .
\]
Starting at $x_i=a_i$, it varies two interior coordinates at a time,
keeping $\sum_i a_i x_i$ fixed. It chooses between the ends of the
allowed line segment with probabilities preserving the current mean.
Each step fixes at least one coordinate at an endpoint. The last interior
coordinate, if any, is rounded without bias to its two neighbours on
the mesh of spacing $\tau^2$ in its interval. Restoring signs gives
$w=v+e$ with $|\operatorname{Re}v^\dagger e|\le\tau^2$, since only
the last step can change the weighted sum.

The increments have zero conditional means, so their covariances add.
Each conditional covariance is bounded by twice its diagonal since
only two entries can change at a step. Each final variance is at most
$(a_i-l_i)(h_i-a_i)\le9\tau^2a_i$, using $h_i-l_i\le3\tau\sqrt{a_i}$
for $k_i\ge1$ and $l_i=0$ otherwise. Returning to complex coordinates
adds the two bounds for each component. Since $\E_s|v_j|\le S_{jj}$,
\[
 \E[ee^\dagger\mid s,h]\preceq36\tau^2\Id,\quad
 \E[ee^\dagger\mid h]\preceq36\tau^2 S .
\]
The encoder rounds again independently to obtain $z=v+f$.

With the same decoder, the two squared norms $\|He\|^2,\|Hf\|^2$
and $\xi^2$ above now have means $O(\tau^2 R)$. This suffices off
$\Omega=\{\|u\|<1/2\}$. On $\Omega$ we keep the positive term
$\|u\|^2/2$ in the bound on $X_b$ and write
\[
 \xi=Y-\operatorname{Re}(e+f)^\dagger v+Z,\qquad
 Y=\operatorname{Re}(e+f)^\dagger u ,
\]
where $Z=\operatorname{Re}(f^\dagger He+e^\dagger Hf)$.
The conditional second moment of $Y$ given $s,h,b$ is
$O(\tau^2\|u\|^2)$. For $u\ne0$ we have
$(-\|u\|^2/2-Y)_+\le Y^2/(2\|u\|^2)$, so the positive part has
conditional mean $O(\tau^2)$. It vanishes when $u=0$.
The middle term costs at most $2\tau^2$. Independence gives
$\E Z^2=O(\tau^4 R)$, so $\E[{\bf1}_\Omega|Z|]=O(\tau^2 R)$
since $\Pr(\Omega)\le4R$. Together these bounds give
$\E(-X_b)_+=O(\tau^2R)$ and a total cost $O(\tau^2\sqrt D)=O(r^2)$.

Both vectors use the same intervals. Outside the largest complex
coordinate the $2D-2$ indices sum to at most
$\sum_i\sqrt{a_i}/\tau\le(2D)^{3/4}/\tau$. The binomial count above
therefore costs at most $(2D-2)\log_2(1/r)+O(D)$ bits.
The omitted imaginary part is zero. Since
$\sum_i(h_i-l_i)^2\le8\tau^2\sum_i a_i+4D\tau^4=O(r^2)$,
compatible vectors differ by $O(r)$ in the norm of the remaining
magnitudes. The squared omitted magnitude therefore varies by $O(r)$.
It is at least $1/D$, so its fourth root varies by $O(D^{3/4}r)$,
leaving only $O(D)$ possibilities for its index $k_i$.
Each final mesh position has at most $2k_i+2=O(1/\tau)$ choices.
The two positions, signs, endpoint choices, coordinate locations and
history thus bring the total to at most $2D\log_2(1/r)+C_0D$ bits.
Taking $r=2^{C_0/2-m/(2D)}$ proves the bound for $m\ge C_0 D$.

\emph{How many bits keep the total lead bounded?}
For $b>0$ let $m_b(q)$ denote the least bit count for which $G(q,m)\le b$. The exponential growth rate in Eq.~\eqref{allrates} of the article holds uniformly even where the order of the lead is unknown. To see this, put $R=\max\{1,\sqrt{D/m}\}$. For $m\ge2q$, Eq.~\eqref{eq:more-bits-upper} with $n=2$ gives $1+G(q,m)=O(qR)$. For $q\le m<2q$, the equal-memory bound suffices. For $m\ln m\le a_0D$ the classifier of Sec.~\ref{sec:more-bits-lower} gives $1+G(q,m)\ge cR/\sqrt q$, since $\ln m\le\ln D$. Otherwise $R=O(\sqrt q)$ and $1+G\ge1$ suffices. Taking logarithms proves Eq.~\eqref{allrates}. Inverting the same estimates gives, uniformly over $b\ge1$,
\[
 \log_2 m_b(q)=(q-2\log_2 b)_++O(\log q).
\]
Indeed the upper estimate can be inverted for $b$ above a large multiple of $q$, and for smaller $b\ge1$ the rounding bound at a fixed large multiple of $D$ suffices. For the lower estimate $1+b\le2b$.

For a tolerance that grows exponentially, monotonicity and Theorem~\ref{many} give the more precise estimate
\[
  m_{2^{\tau q}}(q)=\Theta_\tau(2^{(1-2\tau)q}/q),
          \qquad 0<\tau<1/2 .
\]
Indeed, for $m$ any fixed positive multiple of the right-hand scale, $\ln m\sim(1-2\tau)q\ln2$ and we may use $\varepsilon=\tau$. Sufficiently small and large multiples bracket the threshold.

For each \emph{fixed} $b>0$ we obtain
\begin{equation}
  \Omega_b(2^q/q)\ \le\ m_b(q)\ \le\ O_b(2^q).
  \label{eq:fixedtolerance}
\end{equation}
The lower bound follows from Sec.~\ref{sec:more-bits-lower} by taking $m$ a sufficiently small multiple of $D/q$, where $D=2^q$. For the upper bound in Eq.~\eqref{eq:fixedtolerance}, the rounding estimate above gives a lead at most $b$ as soon as $m/D$ exceeds a sufficiently large constant depending on $b$. For $0<b\le0.345$ the lower bound improves to $\Omega(2^q)$, and Eq.~\eqref{eq:smalltolerance} below gives the dependence on $b$ even as $b\downarrow0$. At $b=1$ the estimates in Eq.~\eqref{eq:fixedtolerance} still differ by a factor of order $q$.

For $m<q$, even binary questions allow an unbounded total lead. In the word problem of Sec.~\ref{sec:binone}, at least one of the $2^q$ words has no exact match among the $2^m$ answer tables. The classical error per question is therefore at least $1/(q2^q)$, whereas the quantum learner is always right. With a single question asking instead for the whole word, the classical accuracy is at most $2^m/D$.

At the other extreme, a fixed finite problem with $m>q$ has optimal signed lead $J_N(\mathcal P,D)-N(C_{2^m}-C_D)$. Whenever the extra messages improve the classical score, the quantum learner eventually falls behind linearly.

\section{The total gain in retrieving two bits}\label{sm:two-bits}

The choice of which message to read goes back to conjugate coding~\cite{Wiesner}. The learner encodes two independent fair bits in one qubit, and each input independently requests either bit with equal probability. One classical bit gives $C=3/4$. Counting only gains above $C$, the learner can attain the optimum in a single prediction. When losses also count, measuring once and repeating the outcome gives the optimal leading term for long tests.

Any two mutually unbiased balanced Boolean functions of a uniform string~\cite{MUB} give this same problem. Their values are independent fair bits. The learner can compute both before encoding. Conversely, averaging the encodings over strings with the same two values preserves every score.

The net gain $J_N$ is the maximum of $\sum_{t=1}^N(A_t-C)$ over all encodings and strategies retaining only one qubit between predictions. For any increasing list $t_1,\ldots,t_m$ of rounds with $A_{t_i}>C$ we obtain
\begin{equation}
 \sum_{i=1}^m 2^{i-1}(A_{t_i}-C)
 \le \frac{\sqrt2-1}{4}.
 \label{rac:positive}
\end{equation}
The square code of Ref.~\cite{QRAC} attains the right side of Eq.~\eqref{rac:positive} on the first input. In terms of the Pauli operators $X,Z$ its states are
\begin{equation}
 \tau_{ab}=\frac12\left(\Id+
 \frac{(-1)^a X+(-1)^b Z}{\sqrt2}\right).
 \label{pair}
\end{equation} When we count every round, the net gain satisfies
\begin{equation}
 \frac{\sqrt{N^2+1}-N}{4}
 \le J_N\le \frac{K_N-2N}{8},
 \label{rac:net}
\end{equation}
where $K_1=2\sqrt2$ and $K_N=\sqrt{(N+1)^2+1}+K_{N-1}/2$ for $N\ge2$. The upper bound allows the learner to keep arbitrary records after the first input. It is exact with this extra memory.

\emph{A strict gain on every request.}
For each prescribed finite $N$ the learner can exceed $3/4$ in all $N$ rounds while keeping only the qubit. We adapt Brown and Colbeck's measurements~\cite{BC} to random access codes, as studied in Ref.~\cite{SKD}. To compensate for the gradual loss of the second bit, the measurement strength increases according to
\[
 L_t=2^{t-1}\Big(2+\sum_{j<t}L_j^2\Big),\quad
 0<s\le(2L_N)^{-1},\quad \gamma_t=sL_t .
\]
The qubit encoding the word $a,b$ has Bloch components $(-1)^a\sqrt{1-s^2}$ along $Z$ and $(-1)^bs$ along $X$. For the first bit it measures $Z$ projectively. For the second it uses the square roots of $(\Id\pm\gamma_t X)/2$ as Kraus operators. It reports the sign and retains the output qubit. Averaging over the request and outcome multiplies the $X$ component by $1/2$ and the $Z$ component by $(1+\sqrt{1-\gamma_t^2})/2$. The accuracy therefore satisfies
\begin{align*}
 4A_t-2
 &=\sqrt{1-s^2}\prod_{j<t}\frac{1+\sqrt{1-\gamma_j^2}}2
    +2^{1-t}\gamma_t s\\
 &\ge1-s^2-\sum_{j<t}\gamma_j^2+2^{1-t}\gamma_t s
 =1+s^2 .
\end{align*}
The preparation depends on $N$, and the guaranteed gain shrinks with $N$, as Eq.~\eqref{rac:positive} requires.

\emph{From retrieval to CHSH.}
To bound all strategies we first remove information about parity. For each round and requested bit, averaging over earlier inputs reduces the procedure to a binary measurement on the initial qubit. If $E$ is the effect for the correct answer on word $w$, its complement $\bar w$ requires the opposite answer. The sum of the two success probabilities is $1+\tr[E(\rho_w-\rho_{\bar w})]$. Since only the state difference matters, we can replace every state by
\[
 \widetilde\rho_w=\tfrac12(\Id+\rho_w-\rho_{\bar w}).
\]
These are states since $-\Id\le\rho_w-\rho_{\bar w}\le\Id$ and the dimension is two. The replacement preserves every $A_t$. A particular example is given in Ref.~\cite{SKD}, Appendix~X, Eq.~(X13). The encoding is now parity-oblivious~\cite{POM,CFW}. Related obliviousness constraints convert communication advantages into tests of preparation contextuality~\cite{SC}.

The two states of each parity average to $\Id/2$, so Alice can prepare either ensemble by measuring her half of a maximally entangled qubit pair. She receives a fair parity bit $x$ and uses the two effects $\widetilde\rho_{a,a\oplus x}^{\,T}$, $a=0,1$, in the Schmidt basis. Her outcome $a$ is fair and prepares $\widetilde\rho_{a,a\oplus x}$ on the other half. On input $y_t=0,1$ the learner must output $a\oplus xy_t$. This is the CHSH winning condition~\cite{CHSH,BC}, so the CHSH value is $S_t=8A_t-4$. Ref.~\cite{CPH} treats random access with nonsignalling boxes.

\emph{The disk representation.}
We derive the disk bound of Dong~\cite{Dong} directly for arbitrary finite dimensions. Alice's binary observables $M_0,M_1$ are Hermitian contractions. The combination relevant to request $y$ is $Q_y=(M_0+(-1)^yM_1)/2$. We can delay Alice's measurement, so after an observer history $h$ she has conditional state $\rho_h$. For a word $w$ of observer settings the two coordinates are
\[
 u_y(w)=\E[|\tr(\rho_h Q_y)|\mid w].
\]
Both coordinates are nondecreasing along a path. Averaging over the next outcome restores the preceding conditional state for either setting, so conditional Jensen applies. The reported sign times the conditional expectation of $Q_y$ is at most its absolute value, giving $S_t\le4\,\E u_{y_t}(y^t)$.

For real $c,d$, expanding the square gives
\[
 (cQ_0+dQ_1)^2\preceq
 \tfrac12(c^2+d^2)\Id+\tfrac14(c^2-d^2)\{M_0,M_1\}.
\]
The right side is unchanged if either coefficient changes sign. For $c,d\ge0$ we can thus align both signs with the two conditional expectations at each $h$. The variance inequality and Jensen's inequality, with $\E[\rho_h\mid w]=\rho_\varnothing$, give
\begin{align*}
 (cu_0(w)+du_1(w))^2&\le\tfrac12(c^2+d^2)\\
 &+\tfrac14(c^2-d^2)\tr(\rho_\varnothing\{M_0,M_1\}).
\end{align*}
To remove the dependence on Alice's observables, we pair $w$ with its bitwise complement $\bar w$ and define
\[
 v_y(w)=[u_y(w)+u_{1-y}(\bar w)]/\sqrt2 .
\]
Exchanging $c,d$ on $\bar w$ cancels the anticommutator when we add the two bounds. Cauchy--Schwarz gives $(cv_0+dv_1)^2\le c^2+d^2$, hence $\|v\|\le1$. Complement symmetry of the fair requests then gives $S_t\le2\sqrt2\,\E v_{y_t}(y^t)$.

A point starting at the origin can therefore earn reward $v_{y_t}(y^t)$ by increasing only the requested coordinate to that value. Since both targets are nondecreasing, the other coordinate never exceeds its target and the point stays in the disk.

Conversely, for the square code $Q_0=X/\sqrt2$, $Q_1=Z/\sqrt2$. If the signed coordinates are $(x,z)$ and the first magnitude is to increase to $u$, the observer steers Alice to $(\pm u,z)$ with probabilities $(1\pm x/u)/2$, interchanging axes for the other request. At $u=0$ the two signs are equally likely. This ensemble has the original mean. A local instrument on a purification realizes it and retains a purification on each branch~\cite{HJW}. For mean state $\rho$ and branch states $\rho_b$ of weights $p_b$, the Kraus operators in Schmidt bases have transposes $\rho^{-1/2}\sqrt{p_b\rho_b}$, with an arbitrary completion off the support. Keeping the record allows the next observer to use the appropriate purification. Reporting the sign attains the reward.

To prove Eq.~\eqref{rac:positive} we select rounds by their expected scores before the run. For each omitted round the strategy draws a fresh fair input and updates the simulated targets, keeping the disk point fixed. Only a retained round moves the point. If $T_j$ is the sum of the two disk coordinates after $j$ retained rounds, the unrequested coordinate has mean $\E T_{j-1}/2$ by fairness. The expected reward is therefore $\E T_j-\E T_{j-1}/2$. Weighting by $2^{j-1}$ telescopes to $2^{m-1}\E T_m$. On either constant word of retained inputs one coordinate stays zero, so $T_m\le1$. Otherwise $T_m\le\sqrt2$. As the former have total probability $2^{1-m}$, this gives
\[
 \sum_j 2^{j-1}(S_{t_j}-2)\le2\sqrt2-2 .
\]
The relation between the CHSH value and accuracy now gives Eq.~\eqref{rac:positive}, also implied by Dong's stronger Theorem~9.

\emph{Counting every round.}

Summing the same reward identity without weights determines the largest total reward $F_N$. At an optimum,
\[
  2F_N=\sum_{j=1}^N\E T_j+\E T_N .
\]
By symmetry we may fix the first request, with $a$ the coordinate chosen for it. If the second request repeats the first, the terms from $j=2$ onwards, including the extra $T_N$, contribute at most $2F_{N-1}$ in conditional expectation. The other coordinate is still zero, so a strategy starting from the origin can reach the same second point in one move.

If the request changes, the final point $(u,v)$ has $u$ on the first axis. Monotonicity bounds each remaining term by $u+v$. The two events are equally likely and $a\le u$, so with $\E_{\rm ch}$ denoting expectation conditional on a change,
\begin{align*}
 2F_N&\le F_{N-1}+a+\tfrac N2\E_{\rm ch}(u+v)\\
 &\le F_{N-1}+\tfrac12\sqrt{(N+2)^2+N^2}.
\end{align*}

Equality is attainable. With $n$ rounds left, including the current one, and while all requests have been for the same bit, the learner raises its coordinate to
\[
 a_n=\frac{n+2}{\sqrt{(n+2)^2+n^2}}\quad(n\ge2),
 \qquad a_1=1.
\]
These values increase as the run proceeds. At the first change the learner raises the other coordinate to reach the unit circle and keeps both coordinates fixed thereafter. A repeated request then realizes the shorter optimum inductively, and a change saturates both inequalities. Since $F_1=1$, multiplying by $2\sqrt2$ gives the recursion for $K_N$ following Eq.~\eqref{rac:net}. At $N=2$ the square code attains the optimum with one retained qubit~\cite{Mohan}. A L\"uders measurement of sharpness $\gamma=2/\sqrt5$ along the first requested axis, followed by a projective measurement along the second requested axis, gives
\[
 2A_1-1=\frac{\gamma}{\sqrt2},\qquad
 2A_2-1=\frac{1+\sqrt{1-\gamma^2}}{2\sqrt2}.
\]
Thus $J_2=(\sqrt{10}+\sqrt2-4)/8$. Both observers can beat the classical value in photonic experiments~\cite{Foletto,Anwer}. Refs.~\cite{DB,SDR} consider measurements by successive pairs on both wings.

For two observers the projective curve is Eq.~(5) of Steffinlongo and Tavakoli~\cite{ST}. For general $N$ we use the weighted direction of Dong's two-axis strategy~\cite{Dong} and fix the code of Eq.~\eqref{pair} before the run. After the first request we name its axis $X$ and the other $Z$. The expected numbers of requests are then $(N+1)/2$ for $X$ and $(N-1)/2$ for $Z$. Measuring along $(N+1)X+(N-1)Z$ and repeating the outcome gives $N/2+\sqrt{N^2+1}/4$ correct predictions on average, proving the lower bound in Eq.~\eqref{rac:net}.

To compare the bounds we isolate the excess $D_N=K_N-2N$ in the upper bound. Its recursion is
\[
 D_N=\tfrac12D_{N-1}+\sqrt{(N+1)^2+1}-(N+1).
\]
Substituting $1/N$ for $D_N$ leaves a residual of order $N^{-3}$. Iterating halves the preceding error at each step, so the last $N/2$ residuals contribute $O(N^{-3})$ and the earlier ones are exponentially suppressed. Expanding the lower bound gives the same leading term. Hence
\[
 J_N=\frac1{8N}+O(N^{-3}).
\]
The optimal mean accuracy with one retained qubit is therefore $3/4+1/(8N^2)+O(N^{-4})$.

\subsection{Unequal request probabilities}\label{bias}

The two independent fair signs $U,V$ are now requested with probabilities $r$ and $s=1-r$, with $1/2<r<1$ fixed. If two tables differ on $U$, it pays to choose by $U$ since $r>s$. If they agree on $U$, their accuracy is at most $(1+s)/2$. Thus $C=(1+r)/2$. Even this fixed preference changes the asymptotic law to
\begin{equation}
 J_N\sim s^{2N}/(4rN) .\label{biasrate}
\end{equation}

The learner prepares a qubit with Bloch vector $aUe_1+bVe_2$, where $a,b\ge0$, $a^2+b^2=1$ and $e_1,e_2$ are orthonormal. Whenever asked for $U$, it measures along $e_1$ and retains the resulting eigenstate. For $V$ it guesses at random, leaving the qubit untouched, except on the last round, when it measures along $e_2$. The second component survives precisely when every earlier request was for $V$. Since the correlation of a predicted sign with its target is twice the accuracy minus one, optimizing over $a,b$ gives
\[
 2J_N\ge\max_{a,b}\{s^N b-Nr(1-a)\}
 =\sqrt{N^2r^2+s^{2N}}-Nr .
\]
This is positive for every $N$ and gives the leading term in Eq.~\eqref{biasrate}.

For the converse it suffices to consider this family of encodings. With fixed instruments the score depends on the initial Bloch vector for $(U,V)$ through its scalar product with $Uf+Vg$ for fixed $f,g$. Opposite words admit opposite unit maximizers, even for zero functionals. The half-sum and half-difference of the vectors for $(+,+)$ and $(+,-)$ are orthogonal, as required.

We first show that an optimal encoding has $b=O(s^N)$. Conditional on a request string containing $n$ copies of the first request and $m=N-n$ of the second, the entire answer string is one measurement of the initial qubit. Its effects are $w_h(\Id+z_h\cdot\boldsymbol\sigma)$, where $\sum_h w_h=1$ and $\|z_h\|\le1$. The sum of the predicted signs for the first bit has magnitude at most $n$, and for the second at most $m$. Averaging over the four words and applying Cauchy--Schwarz to the two components of each $z_h$ bounds the sum of correlations by
\[
 \sqrt{a^2n^2+b^2m^2}\le n+\tfrac12 b^2(m^2/n-n)
 \qquad(n>0).
\]
For $n=0$ the bound is $Nb$. Under the binomial law of $n$, $\E[(m^2/n)\mathbf 1_{n>0}]/N\to s^2/r$, since $n<Nr/2$ has exponentially small probability and the integrand after division by $N$ is bounded on the complement. As $s^2/r<r$, subtracting the classical correlation $Nr$ gives $0\le 2J_N\le Nb s^N-cNb^2$ for some $c>0$ and all large $N$.

The preceding bound allows the measurement to depend on future requests. To recover the leading constant we follow what remains of the second component. The vectors $u_t,v_t$ are the images of $e_1,e_2$ under the linear part of the averaged Bloch channel before round $t$. Translations cancel on averaging against either fair sign. For the two signed answer observables, with Bloch vectors $f_t,g_t$, the loss of correlation along the first direction is $\ell_t=1-f_t\cdot u_t$ and its weighted sum is $L=r\sum_t\ell_t$. Then
\[
 2J_N=-Nr(1-a)-aL+bs\sum_t g_t\cdot v_t .
\]
Since the net gain is nonnegative, $L=O(Nb)$, so for large $N$ every $u_t$ is nonzero. We resolve the second component along the direction $n_t=u_t/\|u_t\|$ and a perpendicular axis,
\[
 v_t=\beta_t n_t+c_t w_t,\quad
 z_t=g_t\cdot n_t,\quad y_t=g_t\cdot w_t ,
\]
where $w_t$ is a perpendicular unit vector, $c_t\ge0$ and $c_1=1$. The linear part of a qubit channel is a contraction, so its row along $n_t$ gives $\beta_t^2\le1-\|u_t\|^2\le2\ell_t$.

To control the perpendicular component we need a tradeoff between reading one direction and preserving the other. For an instrument with signed answer vector $f$ and linear part $M$ after averaging the outcomes, orthogonal unit vectors $n,w$ satisfy
\[
 (f\cdot n)^2+\|Mw\|^2\le1 .
\]
Measuring the output spin along $Mw$ gives a joint measurement of two signs on the input. The two quantities before squaring are signed averages of the $n,w$ components of its Bloch vectors $z_h$. Jensen's inequality gives the claim, including the trivial case $Mw=0$.

The channel averaged over requests takes $n_t$ into the direction $n_{t+1}$. Applying the last inequality to the perpendicular component for each request gives
\[
 c_{t+1}\le c_t\big(r\sqrt{2\ell_t}+s\sqrt{1-z_t^2}\big).
\]
Here $1-(f_t\cdot n_t)^2\le2\ell_t$ for large $N$. Interchanging the axes on the second request gives $\ell_{t+1}\ge1-\|u_{t+1}\|\ge s(1-\sqrt{1-y_t^2})$. For large $N$ the recursion gives $c_t\le[(1+s)/2]^{t-1}$. Since $\ell_{t+1}\ge s y_t^2/2$, Cauchy--Schwarz gives $\sum_{t<N}c_t|y_t|=O(\sqrt L)$. To bound what survives until the final round, we use $R=\sum_{t<N} z_t^2$ and multiply the recursion to obtain
\[
 c_N\le s^{N-1}\exp[-R/2+O(\sqrt{NL})].
\]
This uses $\sqrt{1-z^2}+d\le e^{-z^2/2+\sqrt e\,d}$ for $d\ge0$ and the estimate $\sum_t\sqrt{\ell_t}\le\sqrt{NL/r}=o(1)$.

For the parallel component Cauchy--Schwarz gives $\sum_t\beta_t z_t\le\sqrt{2L(R+1)/r}$. Using $1-a\ge b^2/2$ and maximizing the resulting quadratic in $\sqrt L$ yields
\begin{align*}
 2J_N &\le b s^N e^{-R/2+o(1)}-b^2 H,\\
 H&=\frac{Nr}{2}-\frac{s^2}{4a}
       \left(\sqrt{2(R+1)/r}+O(1)\right)^2 .
\end{align*}
Since $R\le N-1$ and $s<r$, $H$ is positive for large $N$. The inequality $bX-Hb^2\le X^2/(4H)$ gives
\[
 2J_N\le\frac{s^{2N}}{2Nr}
 \frac{e^{-R+o(1)}}{1-(s/r)^2R/N+o(1)}.
\]
The errors are uniform in $0\le R\le N-1$. Since $s<r$, the denominator stays bounded away from zero, and $e^{-R}\le (1+R)^{-1}\le1-R/N$ throughout this interval. Together with the encoding lower bound this proves Eq.~\eqref{biasrate}.

\section{A deterministic threshold on random signs}\label{sec:threshold}

The article uses all $d$ coordinates. For the finite estimates we first omit three, so $n=d-3$ is even and the threshold is odd. The bias $b$ and baseline $C_0$ here correspond to $\beta$ and $C_1$ in the article. The end of Sec.~\ref{sec:more-bits-lower} returns to the full inner product.

A threshold near the centre of a sum of $d$ fair signs gives each sign a correlation of order $1/\sqrt d$ with the label. The product of \emph{all} the signs can also have a large correlation. A classical learner could store that product in one bit. Omitting three uniformly chosen coordinates on each input spreads the higher correlations over many products. At every degree $3\le k\le d-3$ there are at least $\binom d3$ possible products of $k$ signs of the rule.

For integer $q\ge 3$ the memory has dimension $D=2^q$. We use $d=D-1$, $n=d-3$ and $L=\ln D$. The rule consists of
$d$ independent fair signs $v_j$. Each input gives a uniform
$n$-subset $I$ of $[d]$ and independent fair signs $z_j$ on $I$.
For a positive odd integer $\theta<n$, the label is
\[
 \Lambda=\operatorname{sign}\left(\sum_{j\in I}v_jz_j-\theta\right).
\]
Since $n$ is even there are no ties.
Training uses $200d$ labelled examples, independent given the weights. The test inputs are fresh independent draws and the
learner receives no feedback.

\begin{proposition}\label{prop:threshold}\pdfbookmark[2]{Proposition S1. Learning a threshold from examples}{jump-prop-threshold}
For a suitable threshold and run length, the quantum
memory of dimension $D$ gains at least the following amount over $D$ classical messages,
\[
 G(q)\ge \sum_{t=1}^N(A_t-C)\ge
 \left(\frac{\sqrt{2/\pi}}8-o(1)\right)
 \sqrt{\frac{D}{\ln D\,\ln\ln D}}.
\]
At $q=50$ the gain exceeds $77\,198$ for $\theta=37$ in $d$ rounds, and
$151\,325$ for $\theta=41$ in $40d$ rounds. Allowing the coupling to vary with the round gives over $169\,000$ at $\theta=35$ in $16d$ rounds.
\end{proposition}

\noindent\emph{Correlations with the label.}
With $S_m$ the sum of $m$ independent fair signs, always predicting $-1$ gives accuracy $C_0=(1+b)/2$, where $b=-\E\Lambda=\Pr(|S_n|<\theta)$. By symmetry the Fourier coefficient $f_k$ of the threshold as a function of $u_j=v_jz_j$ depends only on the number $k$ of coordinates in the product. Flipping the first sign changes the label precisely when the other signs sum to $\theta$. Conditional on this event each of them has mean $\theta/(n-1)$. The first two coefficients are therefore
\[
 f_1=\alpha=\Pr(S_{n-1}=\theta),\qquad f_2=\alpha \theta/(n-1).
\]
We use the following bounds on the correlation and bias.
\begin{align}
 \ell&=\sqrt{\frac{2n}{\pi(n+1)}}\left(1-\frac{\theta^2-1}{2n}\right)
 \le\sqrt n\,\alpha,\nonumber\\
 \alpha&\le\beta=\sqrt{2/(\pi n)},\qquad
 \theta\alpha\le b\le B=\theta\beta .\label{eq:thcoeff}
\end{align}
By the Wallis inequalities the central probability $\Pr(S_n=0)$ lies between
$\sqrt{2/[\pi(n+1)]}$ and $\beta$. For $m=(\theta-1)/2$,
\begin{align*}
 \frac{\alpha}{\Pr(S_n=0)}
 &=\left(1-\frac{2m}{n}\right)
   \prod_{j=1}^m\left(1-\frac{4j-2}{n+2j}\right)\\
 &\ge 1-\frac{2m(m+1)}n .
\end{align*}
Each of the $\theta$ masses in $b$ lies between $\alpha$ and $\beta$, giving the remaining bounds in Eq.~\eqref{eq:thcoeff}.

\noindent\emph{Classical memory.}
Even given $v$ during training, the classical learner retains only a message $M$ with at most $D$ values. Switching to the positive label can improve on $C_0$ by at most $\E(\E[\Lambda\mid M,I,z])_+$. For a message $m$ of probability $p_m>0$ we split the conditional mean into the bias, the linear term and the remainder,
\[
 -b+W_m+R_m,\qquad
 W_m=\alpha\sum_{j\in I}z_j\E[v_j\mid m].
\]
For $J\subseteq[d]$ the product of rule signs is $v_J=\prod_{j\in J}v_j$. Parseval applied to the posterior density $\Pr(M=m\mid v)/p_m$ gives $\sum_J \E[v_J\mid m]^2\le1/p_m$. Orthogonality in $z$ and the probability that the uniform set $I$ contains the product coordinates give
\[
 \E_{I,z}R_m^2
 =\sum_{k=2}^n f_k^2\frac{\binom nk}{\binom dk}
              \sum_{|J|=k}\E[v_J\mid m]^2 .
\]
For $3\le k\le n$, Parseval for the label gives $\binom nk f_k^2\le1$. Omitting three coordinates ensures $\binom dk\ge\binom d3$ throughout this range. Including the quadratic term and averaging over messages gives
\[
 \sqrt{\E R_M^2}\le R=\sqrt D\max\left\{
 \frac{\theta\beta}{n-1},\,\binom d3^{-1/2}\right\}.
\]

To bound the linear term for fixed $I$, we use $Z=W_M/\alpha$. Entropy subadditivity and Pinsker's inequality give $\sum_j\E[v_j\mid m]^2\le2\ln(1/p_m)$, since the posterior density relative to the uniform prior is at most $1/p_m$. Independence of the input signs, $\cosh x\le e^{x^2/2}$ and then concavity give, for $0<t\le1$,
\[
 \E_z[e^{tZ}\mid M=m]\le p_m^{-t^2},
 \qquad \E e^{tZ}\le\sum_m p_m^{1-t^2}\le D^{t^2}.
\]
For $\theta\le2L$ the choice $t=\theta/(2L)$ in $x_+\le e^{tx-1}/t$ bounds the mean positive excess. Combining $b\ge\alpha\theta$ with the second moment bound on the remainder gives
\begin{equation}
 C-C_0\le \frac{2\beta L}{e\theta}e^{-\theta^2/(4L)}+R .
 \label{eq:thclass}
\end{equation}

\noindent\emph{Estimating the signs.}
At finite $q$ the learner's estimate $w_j$ is the sign of the sum of $\Lambda z_j{\bf1}_{j\in I}$ over training, with omitted entries set to zero and ties broken arbitrarily. Each summand has mean $(n/d)\alpha v_j$ given $v$. Hoeffding's inequality~\cite{Hoeffding} therefore bounds the mean alignment from below for $\ell>0$,
\[
 r=\frac1d\sum_j\E[v_jw_j]\ge r_0=1-2e^{-100\ell^2 n/d}.
\]
For the asymptotic constant we need $r\to1$. With the same sample size and $\theta=o(\sqrt d)$ the learner can achieve this by fitting any string consistent with the training labels.
For two strings at Hamming distance $k$ with $k/d\to x>0$,
the two normalized sums converge jointly to centred unit Gaussians
with correlation $1-2x$. This follows by splitting the signs into
matching and differing coordinates and applying the central limit
theorem. The three omissions have vanishing normalized contribution.
The probability of disagreement tends to
$\arccos(1-2x)/\pi=2\arcsin(\sqrt x)/\pi$ by rotational symmetry,
also at $x=1$ by continuity. For each $\epsilon>0$ the disagreement probability is therefore at least $\sqrt{k/d}/2$ uniformly for $k/d\ge\epsilon$ and large $d$. Otherwise a subsequence of distance fractions would converge to a point where the limiting bound fails. Since
$\ln\binom dk\le k\ln(ed/k)\le2\sqrt{kd}$, a union bound over the candidate strings gives probability at most
$d e^{-98d\sqrt\epsilon}$ that any string at these distances is consistent with all training labels. The expected fraction of sign errors therefore tends to zero.

\noindent\emph{Repeated measurements.}
The learner prepares the superposition $(\ket0+\ket{\widehat w})/\sqrt2$, where $\ket{\widehat w}=d^{-1/2}\sum_j w_j\ket j$. Only the amplitude along $\ket g=n^{-1/2}\sum_{j\in I}z_j\ket j$ couples to an auxiliary qubit. A fraction $0\le c<1$ of this amplitude remains in the memory. The auxiliary basis $\ket0,\ket1$ here corresponds to $\ket{\uparrow},\ket{\downarrow}$ in the article. With $s=\sqrt{1-c^2}$ the isometry acts as
\[
 \ket g\mapsto c\ket g\ket0+s\ket0\ket1,\qquad
 \ket\phi\mapsto\ket\phi\ket0\quad(\phi\perp g).
\]
The learner predicts $+1$ if the auxiliary qubit passes the projection onto $\sqrt{p_t}\ket0+\sqrt{1-p_t}\ket1$ and $-1$ otherwise. For entering state $\tau$ the probability of $+1$ is
\begin{align*}
 P_+={}&p_t+s^2(1-2p_t)\langle g|\tau|g\rangle\\
 &+2s\sqrt{p_t(1-p_t)}\,\operatorname{Re}\langle0|\tau|g\rangle .
\end{align*}
\input{advantage}

The last term comes from combining the two auxiliary amplitudes before reading the answer. A measurement in the transfer basis would remove it. In the notation of Ref.~\cite{IFM}, Eq.~(G1), the component with auxiliary state $\ket0$ is the survival operator for mode $g$ with transmission amplitude $c$. Here both components contribute to the prediction, and the interference depends on the coherence left after earlier predictions. The mean projector on $g$ is the identity on the sign subspace divided by $d$. Discarding the auxiliary qubit therefore multiplies the mean row of coherences with $\ket0$ by $1-(1-c)/d$ each round. The fraction remaining at the start of the round is $\delta_t=[1-(1-c)/d]^{t-1}$. Since $\E[\Lambda\ket g\mid v]=(\sqrt n\,\alpha/d)\sum_jv_j\ket j$, the gain over the constant prediction satisfies
\begin{align*}
 A_t-C_0&=\E[\Lambda P_+]\\
 &\ge -Bp_t-\frac{s^2}{d}
  +r\ell s\delta_t\sqrt{p_t(1-p_t)/d}.
\end{align*}
In the parameter ranges below $r,\ell>0$. Given a known lower bound $0<u\le r\ell$, the learner balances the interference term against the bias by using $\sqrt{p_t}=us\delta_t/(2B\sqrt d)$. The inequality $\sqrt{1-p_t}\ge1-p_t$ then gives
\begin{equation}
 d(A_t-C_0)\ge
 \frac{(1-2p_1)u^2s^2\delta_t^2}{4B}-s^2 .
 \label{eq:thround}
\end{equation}

The two competing terms and the changing optimal amplitude are shown in Fig.~\ref{fig:rare}.
For $N=\nu d$ rounds, summing the geometric series in Eq.~\eqref{eq:thround} yields
\begin{align}
 \sum_{t=1}^N(A_t-C_0)&\ge
 \frac{(1-2p_1)u^2(1+c)}{8B}
 (1-e^{-2\nu(1-c)})\nonumber\\
 &\quad-\nu s^2 .\label{eq:thsum}
\end{align}

At $q=50$ the estimate from Hoeffding's inequality allows $u=r_0\ell$. The last two columns give the lower bound in Eq.~\eqref{eq:thsum} and the upper bound in Eq.~\eqref{eq:thclass} multiplied by $N$, respectively, both rounded outwards.
\begin{center}
\begin{tabular}{rrr@{\quad}rr}
\toprule
$\theta$ & $c$ & $\nu$ & $\sum_t(A_t-C_0)$ & $N(C-C_0)$\\
\midrule
$37$ & $0$ & $1$ & $>78\,177$ & $<979$\\
$41$ & $0.95$ & $40$ & $>156\,242$ & $<4\,917$\\
\bottomrule
\end{tabular}
\end{center}

For every $q\ge50$ we obtain a per-round guarantee with the least odd integer $\theta$ at least $2\sqrt{L(\ln L+6)}$ and set $c=0$, $u=0.79$. Then
$37\le \theta\le 2\sqrt{L(\ln L+6)}+2\le 3L/2$, so $\theta/(2L)<1$.
Equation~\eqref{eq:thcoeff} gives $r_0\ell\ge u$, $\beta\le0.8/\sqrt d$,
$p_1\le1/(4\theta^2)$ and $dR\le2\theta$. For $t\le d$ we have
$\delta_t\ge e^{-1}$. Equations~\eqref{eq:thclass}
and~\eqref{eq:thround} imply
\[
 \theta\sqrt d\,(A_t-C)\ge
 \frac{0.998(0.79)^2}{3.2e^2}-1.6e^{-7}
 -\frac{\theta(1+2\theta)}{\sqrt d}>0.02 ,
\]
where the quantum gain over $C_0$ contributes at least $0.998(0.79)^2/(3.2e^2)-\theta/\sqrt d>0.025$. The classical gain over $C_0$ contributes at most $1.6e^{-7}+2\theta^2/\sqrt d<0.005$, in the same units. For the last error term in the display we used the upper bound $2L(1+4L)/\sqrt{e^L-1}$,
decreasing from $q=50$.

To obtain the asymptotic constant we allow a longer run and a weaker coupling. We use the least odd integer $\theta$ at least $2\sqrt{L(\ln L+\sqrt{\ln L})}$,
$\nu=\lceil\ln L\rceil$ and $1-c=\nu^{-1/2}$.
Then $\theta/(2L)=o(1)$ and Eq.~\eqref{eq:thclass} gives
$N(C-C_0)=O(\nu e^{-\sqrt{\ln L}}/B+\nu \theta)=o(1/B)$.
The consistent fit gives $u=r\ell\to\sqrt{2/\pi}$,
where $r$ is determined by the known prior and training algorithm.
Since $p_1=o(1)$, $\nu s^2=o(1/B)$ and
$B\sim2\sqrt{2/\pi}\sqrt{L\ln L/D}$, Eq.~\eqref{eq:thsum}
gives the asymptotic lower bound in Proposition~\ref{prop:threshold}.

\subsection{A stronger guarantee at fifty qubits}\label{more:fifty}

The learner can increase the coupling towards the end of the $N=\nu d$ rounds. With $h=1/(\nu+1)$ the parameters are
\[
 \delta_t=1-(t-1)h/d,\quad c_t=1-h/\delta_t,\quad
 s_t^2=1-c_t^2 .
\]
In fact the coherence decreases by exactly $h/d$ in every round, since $\delta_{t+1}=[1-(1-c_t)/d]\delta_t$. The learner needs only the round number. With $u=r_0\ell$ and $\sqrt{p_t}=us_t\delta_t/(2B\sqrt d)$ we have
\[
 s_t^2\delta_t^2=2h\delta_t-h^2,\qquad
 2p_t\le h/\theta^2 .
\]
The sum of the first expression divided by $d$ is $\nu h+\nu h^2/d$. Applying the calculation of Eq.~\eqref{eq:thround} at each $t$ gives
\[
 \sum_t(A_t-C_0)\ge
 \frac{(1-h/\theta^2)r_0^2\ell^2}{4B}\frac{\nu}{\nu+1}-\nu .
\]

We sharpen the classical estimate by applying the same tail bound twice, first to the posterior mean of the weights and then to its projection on the input. If $X$ is a weighted sum of independent fair signs with squared coefficients summing to at most one, then for $t>0$ and $0\le b'<1$,
\[
 \E(X-t)_+^3\le M_{b'}(t)=
 \frac{6e^{-(1-b'^2)t^2/2}}{\sqrt{2\pi}(1+b')^4 t^4}.
\]
We replace the signs one at a time by standard Gaussians. Conditional on the other terms, averaging over a sign gives the convex function $[(x+\sqrt y)_+^3+(x-\sqrt y)_+^3]/2$ of the squared increment $y$. Its second derivative for $y>x^2$ is $3(y-x^2)/(8y^{3/2})$ and it is affine below $x^2$. A Gaussian increment of the same variance has the same mean square, so Jensen's inequality permits each replacement. Adding independent Gaussian noise to reach variance one can only increase the moment. In the normal integral above $t$, we bound $-z^2/2$ by $-b'tz+b'^2t^2/2$ for the excess $z$ above $t$. Integrating $z^3 e^{-(1+b')tz}$ gives the stated bound.

For message $m$ the posterior mean has length $\sigma=\|\E[v\mid m]\|_2$. When $\sigma>0$ the projection of $v$ along its conditional mean has unconditional variance one and conditional mean $\sigma$. Applying Jensen's inequality conditional on $m$ gives
\[
 p_m\le P(\sigma)=\frac{M_{0.062}((1-u')\sigma)}{(u'\sigma)^3},
 \qquad u'=0.045 .
\]
We reserve $\alpha\epsilon$ of the bias for $R_m$, with $\epsilon=0.001$. The threshold for the normalized linear term is then $x=(\theta-\epsilon)/\sigma$. We use $v'=0.90$. Since
$(y-x)_+\le4(y-v'x)_+^3/[27(1-v')^2x^2]$, applying the same tail bound to $W_m/(\alpha\sigma)$ gives
\[
 \E_z(W_m-\alpha(\theta-\epsilon))_+\le\alpha H(\sigma),
 \quad H(\sigma)=\frac{4\sigma M_{0.22}(v'x)}{27(1-v')^2x^2}.
\]
For $\sigma=0$ the linear contribution vanishes.

At $\theta=35$ and $\nu=16$, a large posterior mean allows a larger gain but makes the message rarer. As functions of $\sigma$, $H$ and $P$ are proportional to $\sigma^7 e^{-A/\sigma^2}$ and $\sigma^{-7}e^{-B'\sigma^2}$, respectively, where
\[
 A=(1-0.22^2)v'^2(\theta-\epsilon)^2/2,\;
 B'=(1-0.062^2)(1-u')^2/2 .
\]
We choose $\sigma_*=8.141$ close to the crossing $DP(\sigma)=1$. This keeps the bound on $H$ small while ensuring that the factor $[DP(\sigma_*)]^{\lambda_*}$ below is at most one. For the parameters above, $DP(\sigma_*)<0.993$ and
$\lambda_*=(7+2A/\sigma_*^2)/(7+2B'\sigma_*^2)$ lies in $(0,1)$. As a function of $\ln\sigma$, $\ln(HP^{\lambda_*})$ is strictly concave with derivative zero at $\sigma_*$. Using $p_m\le P(\sigma)$ and $\sum_m p_m^{1-\lambda_*}\le D^{\lambda_*}$ gives
\[
 \E H(\sigma)\le H(\sigma_*)[DP(\sigma_*)]^{\lambda_*}
 \le H(\sigma_*).
\]
Since $(y-c)_+\le y^2/(4c)$ for $c>0$, the second moment bound on $R_M$ gives $\E(R_M-\alpha\epsilon)_+\le R^2/(4\alpha\epsilon)$. Together with $b\ge\theta\alpha$, this yields
\[
 N(C-C_0)\le N\left[\beta H(\sigma_*)+
     \frac{\sqrt n\,R^2}{4\ell\epsilon}\right]<10\,867 .
\]
The quantum gain over $C_0$ exceeds $179\,958$, so the net gain exceeds $169\,000$. The numerical comparisons follow by rational arithmetic with $e^{-x}\le(\sum_{j=0}^{100}x^j/j!)^{-1}$ for $x\ge0$. \hfill$\square$

Here the threshold is $35$ and the three omitted signs make the number of active signs even. A weaker coupling than full transfer extends the test to $16d$ predictions. At $q=m=50$ the lower guarantee corresponds to more than $9.38\times10^{-12}$ per prediction. For comparison, Sec.~\ref{qubit:bound} gives the finite upper bound $\tfrac12\sqrt{D-1}\arctan\sqrt{D-1}+\tfrac32\ln D$. Together the bounds read
\[
 169\,000<G(50)<26\,353\,642 .
\]

\subsection{The classifier against a larger classical memory}\label{sec:more-bits-lower}

The second moment estimate in Eq.~\eqref{eq:thclass} grows
as the square root of the number of messages. To allow many
more messages, we use the fact that switching from $-1$ to $+1$
helps only when the conditional label mean is positive. Higher
moments in the input signs control this positive part.

\noindent\emph{Lower bound.}
For some absolute $a_0,c_0>0$, all sufficiently large $q$ and
$q\le m$ with $m\ln m\le a_0D$, the classifier of
Sec.~\ref{sec:threshold} gives
\[
 G(q,m)\ \ge c_0\ \sqrt{\frac{D}{m\ln m}} .
\]
The quantum learner uses $200d$ labelled examples and leads in
each of the first $d$ rounds even if the classical encoder is
given the weights.

We write $L_m=m\ln 2$ and use the least odd integer
$\theta\ge256\sqrt{L_m\ln L_m}$. We choose $a_0$ small enough
that $\theta/\sqrt d\le10^{-3}$. As before, $n=d-3$ is even,
so no sum equals the threshold. Equation~\eqref{eq:thcoeff}
and the training estimate give $r_0\ell\ge0.79$ uniformly
for large $q$. With $c=0$ and $u=0.79$ in
Eq.~\eqref{eq:thround}, we have $p_1\le1/(4\theta^2)$,
$B\sqrt d\le0.8\theta$ and $\delta_t\ge e^{-1}$ for $t\le d$.
Consequently
\[
 \theta\sqrt d\,(A_t-C_0)
 \ge \frac{0.998(0.79)^2}{3.2e^2}
       -\frac{\theta}{\sqrt d}>0.02 .
\]

For the classical accuracy $C^{(m)}$ we give the encoder the weights. We write $p_w=\Pr(M=w)$.
Messages with $p_w<e^{-3L_m}$ together have probability at most
$2^m e^{-3L_m}=e^{-2L_m}$. For every other message $w$ and input set $I$ we expand the conditional label mean in the products $z_J=\prod_{j\in J}z_j$, $J\subseteq I$. It equals
$-b+\sum_{k=1}^n H_k(z)$, where
\[
 H_k(z)=f_k\sum_{\substack{J\subseteq I\\ |J|=k}}
                 z_J\,\E[v_J\mid w].
\]
We treat degrees $j$ and $n-j$ together. Multiplying $H_{n-j}$
by $z_I$ preserves every absolute moment and replaces each
product by the product on its complement in $I$. Its coefficients
then involve $\E[v_Iv_J\mid w]$ for $|J|=j$.

We use the even moment form of the hypercontractive inequality~\cite{OD}.
For a multilinear polynomial $F$ of degree at most $j$ in
independent fair signs and an even integer $h\ge2$,
\[
 \|F\|_h\le(h-1)^{j/2}\|F\|_2 .
\]
Indeed, for a single sign $\epsilon$, expanding the powers gives
$\E_\epsilon(a+\epsilon b')^h\le(a^2+(h-1)b'^2)^{h/2}$
since $\binom h{2i}\le\binom{h/2}i(h-1)^i$.
For $F=U+\epsilon V$, the triangle inequality in $L^{h/2}$
then gives $\|F\|_h^2\le\|U\|_h^2+(h-1)\|V\|_h^2$.
Induction on the number of signs proves the bound since $V$
has degree at most $j-1$.

We set $J_0=\lfloor3L_m\rfloor$. For $1\le j\le J_0$ and
$\chi=1$ or $v_I$, the Euclidean norm of the coefficients
$\E[\chi v_J\mid w]$, $J\subseteq I$, $|J|=j$, is the supremum
of $|\E[\chi F(v)\mid w]|$ over homogeneous multilinear degree-$j$
polynomials of unit $L^2$ norm on the signs in $I$.
H\"older's inequality on the joint law of $v,M$ gives
\[
 |\E[\chi F(v)\mid w]|\le p_w^{-1/h}\|F\|_h
 \le e^{3L_m/h}(h-1)^{j/2}.
\]
Taking $h=2\lceil3L_m/j\rceil$ bounds the norm by
$(9eL_m/j)^{j/2}$. The argument allows a randomized encoder.

By Parseval for the threshold, $|f_j|$ and $|f_{n-j}|$ are
at most $\binom nj^{-1/2}\le(j/n)^{j/2}$.
We apply the moment bound again, now in $z$, with
$h'=2\lceil2\ln L_m\rceil$. For $1\le j\le J_0$,
\[
 \max\{\|H_j\|_{h'},\|H_{n-j}\|_{h'}\}\le x^j,\qquad
 x=\sqrt{9e h'L_m/n}.
\]
For the full product, averaging over one sign leaves the
product of the other signs on the event that their sum is
$\theta$, and zero otherwise. The product is constant on
this event, so $|f_n|=\alpha$. Thus the sum $U$ of all
these terms, including $H_n$, satisfies
\[
 \|U\|_{h'}\le\alpha+\frac{2x}{1-x}\le b/2 .
\]
Indeed $h'\le5\ln L_m$, $x\le1/2$ and
$b\ge\theta\alpha\ge0.79\theta/\sqrt n$ for large $q$.
Since $(U-b)_+\le b|U/b|^{h'}$, we get
$\E_z(U-b)_+\le b\,2^{-h'}$.

The remaining degrees $J_0<k<n-J_0$ have
$\binom nk\ge\binom n{J_0}$. Parseval for the posterior density
and orthogonality in $z$ bound the squared $L^2$ norm of
their sum by
\[
 \frac{1}{p_w\binom n{J_0}}\le e^{-4L_m},
\]
since $\binom n{J_0}\ge(n/J_0)^{J_0}$ and $n/L_m$ tends
uniformly to infinity. Averaging over $I$ and the messages,
including the rare ones, bounds the best $m$-bit accuracy
with known weights by
\[
 C^{(m)}-C_0\le b\,2^{-h'}+2e^{-2L_m}
              =o\bigl(1/(\theta\sqrt d)\bigr).
\]
Here $b\theta\sqrt d=O(L_m\ln L_m)$ and $d\le e^{L_m}$.
Subtracting this bound in every round and summing over $d$
rounds proves the stated lower bound.
\hfill$\square$

\emph{Using every coordinate.}
Omitting three coordinates simplifies the numerical estimates at fifty qubits. Since the classical proof holds for each $I$ separately, we can also use the full inner product for the asymptotic separation. For $n=d=2^q-1$ we round the same threshold up to an \emph{even} integer. The label is again unambiguous. The pivot formula remains $\alpha=\Pr(S_{n-1}=\theta)$, so $|f_n|=\alpha$. Each of the $\theta$ masses of $S_n$ between $-\theta$ and $\theta$ lies between $\alpha$ and the central mass of $S_{n-1}$, by averaging neighbouring probabilities of $S_{n-1}$. In particular $b\ge\theta\alpha$. Stirling's formula, uniformly for $0\le\theta\le10^{-3}\sqrt n$, gives
\[
 \sqrt n\,\alpha=\sqrt{2/\pi}\,
 e^{-\theta^2/(2n)}+o(1).
\]
Thus $\sqrt n\,\alpha\ge0.795$ and $b\le B=0.8\theta/\sqrt d$ for all large $q$. The same training bound gives $r\sqrt n\,\alpha\ge0.79$. The mean input projector is still the identity divided by $d$, so the proof of Eq.~\eqref{eq:thround} and the preceding estimates apply without any other change. In particular for every fixed $\varepsilon>0$, $m\le D^{1-\varepsilon}$ implies $m\ln m=o(D)$, as needed for Theorem~\ref{many}. We have no matching upper estimate throughout $m\ln m\le a_0D$.

\emph{Errors in the training labels.}
The lower bound also holds when each training label is independently flipped with any fixed probability $\nu<1/2$. The prediction target remains the true label. The mean of each training summand is multiplied by $1-2\nu$. With $\lceil200d/(1-2\nu)^2\rceil$ examples, Hoeffding's inequality gives the same lower bound on $r$ for either choice of $I$. The test and memory update are unchanged, and the classical bound already gives the encoder the true weights. If the test labels are also flipped independently at rate $\nu$, every accuracy $A$ becomes $\nu+(1-2\nu)A$. In the absence of feedback this scales the difference by $1-2\nu$.

\section{How fast the total lead vanishes}\label{rigid}

Theorem~\ref{fixed} of the article combines Proposition~\ref{prop:rates}, the finite equality argument in Sec.~\ref{sec:ties} and Eq.~\eqref{eq:coefficient} in Sec.~\ref{sec:prefix}. Throughout this section the two memories have equal dimension. For a shorter proof of convergence without the rate, see Sec.~\ref{sec:beyond}.

\subsection{The gain on repeated inputs}\label{more:repeat}

Repeated inputs limit the sum of positive gains, even if the learner loses on other rounds. For $k$ supported inputs of probabilities $p_x>0$ and $m$ possible predictions,
\begin{align}
 \sum_t(A_t-C)_+&\le \left(1-\frac1m\right)
 \sum_x\frac{Np_x(1-p_x)}{1+(N-1)p_x}\nonumber\\
 &\le \left(1-\frac1m\right)\frac{N(k-1)}{N+k-1}.
 \label{sm:table}
\end{align}
For binary prediction on ten inputs this gives at most four and a half extra correct predictions in expectation, however long the run and however large the memory.

The history $H_t$ records the inputs and predictions through round $t$ in a simulated run, with $H_0$ empty. For a fixed $x$ of positive probability, $V_{t,x}$ is the best expected score on $x$ given $H_t$, averaged over histories, and $A_{t,x}$ is the learner's score conditional on $X_t=x$. The simulated learner can ignore the new pair for every value of $X_t$. When $X_t=x$ it can also repeat the answer it has just seen. Independence therefore gives
\begin{equation}
 \Delta V_{t,x}\equiv V_{t,x}-V_{t-1,x}
 \ge p_x(A_{t,x}-V_{t-1,x})_+ .\label{sm:repeat}
\end{equation}
Since $V_{t,x}\le V_{N,x}$, rearranging Eq.~\eqref{sm:repeat} and summing over rounds yields, with $\bar A_x=N^{-1}\sum_t A_{t,x}$,
\[
 N(\bar A_x-V_{N,x})\le (p_x^{-1}-1)(V_{N,x}-V_{0,x}).
\]
The rightmost difference equals $\bar A_x-V_{0,x}-(\bar A_x-V_{N,x})$. A uniform guess matches any chosen prediction with probability $1/m$ and otherwise loses at most one unit, so $\bar A_x-V_{0,x}\le1-1/m$. Solving for $\bar A_x-V_{N,x}$ and averaging over $x$ gives the first bound of Eq.~\eqref{sm:table} for the \emph{net} gain. Here we used that the entire simulated history is the outcome of one measurement, so $V_t=\sum_xp_xV_{t,x}\le C$ by Frenkel and Weiner~\cite{FW}. Concavity in $p_x$ gives the second bound.

The rounds with positive expected gains are determined before any input is drawn. Averaging the intervening updates into channels preserves the scores on this subsequence. Its net gain equals the sum of positive gains, and the bound increases with its length. Conversely we may extend any shorter strategy by arbitrary predictions, so in the notation of the article
\[
 \sup_{\rm strategies}\sum_{t=1}^N(A_t-C)_+
       =\max_{1\le j\le N}J_j .
\]

\subsection{Two halves of the run}\label{sec:rate}

To see why the net gain vanishes, we need the cost of retaining information for later predictions. We prove that
\begin{equation}
  0\le J_N(\mathcal P,D)\le K(k,m,p)/N
  \label{rate:main}
\end{equation}
for at most $k$ inputs, at most $m$ answers and every supported input probability at least $p>0$. All constants through the proof of Eq.~\eqref{rate:main} depend only on $k,m,p$. Of the $B\le m^k$ deterministic tables on the support, the learner can store a best one for each sample if $D\ge B$. The case $D=1$ is also immediate. It remains to consider $2\le D<B$.

We compare the value of the full sample with that of the last classical message. With $C_j$ the optimum for $j$ classical messages and $C_*$ the optimum given the training sample, the two differences are
\[
  F=C_*-C,\qquad \Delta=C-C_{D-1},\qquad C=C_D .
\]
Starting from $D-1$ optimal tables, we consider the improvement from adding each possible table separately. For each sample at least one addition attains its full optimum, so the improvements sum to at least $C_*-C_{D-1}$. Each improvement is at most $\Delta$, giving
\begin{equation}
 F\le (B-1)\Delta .\label{rate:spare}
\end{equation}

\emph{The cost of waiting for a repeat.}
For a strategy of nonnegative net gain we write $P=\sum_t(A_t-C)_+$ and $e_t=(C-A_t)_+$. The losses sum to at most $P$. We first bound the gains in terms of the cost of discarding the sample,
\begin{equation}
 P\le (k-1)F/p .\label{eq:clip}
\end{equation}
Given the input string so far, we track for each supported $x$ the least expected loss relative to the full-sample optimum on $x$ among its past occurrences. Before the first occurrence we use a cap of $F/p_x$. The minimum $l_x$ always includes this cap. The expectations average over the sample, rule and all outcomes for the specified inputs. Initially $W=\sum_x p_x l_x\le kF$. Throughout the run $W\ge F$. If any minimum still equals its cap, that term alone contributes $F$. Otherwise the indicated occurrence for each input supplies one entry of a table obtained by a single measurement of the initial state. Its score cannot exceed $C$.

If the next loss conditional on input $x$ and this prefix is $u_x$, the conditional expected decrease of $W$ is $\sum_x p_x^2(l_x-u_x)_+$. One factor is the probability of seeing that input and the other is its weight in the score. The decrease is at least $p(F-\sum_x p_xu_x)_+$. Averaging over prefixes gives at least $p(A_t-C)_+$. Summing the decreases proves Eq.~\eqref{eq:clip}.

\emph{The score of each half.}
We now simulate a block of $n$ successive rounds starting from the actual entering memory. Using local round indices, $V_i$ is the best fresh-input score given only the first $i$ input and answer pairs in this block. Averaging Eq.~\eqref{sm:repeat} over the fresh input gives
\begin{equation}
 V_i-V_{i-1}\ge p(A_i-V_{i-1}).\label{slack}
\end{equation}
Since $V_i\le C$, a block starting at round one bounds all subsequent positive gains,
\begin{equation}
 \sum_{t>n}(A_t-C)_+\le (p^{-1}-1)(C-V_n)
 \le \frac{1-p}{p^2(n+1)} .\label{sm:tail}
\end{equation}
Each positive gain is bounded by $(p^{-1}-1)(V_t-V_{t-1})$ by the repetition inequality. Summing Eq.~\eqref{slack} over the full run and using nonnegative net gain gives $\sum_{i=0}^N(C-V_i)\le(V_N-V_0)/p+C-V_N\le1/p$. The deficits are nonincreasing, which proves the last bound in Eq.~\eqref{sm:tail}.

We need a bound that improves as $P$ decreases and applies also when the block starts later. For the deficit $b_i=C-V_i$, Eq.~\eqref{slack} gives $b_i\le(1-p)b_{i-1}+pe_i$. Iterating and summing over the last half of the block counts each $e_i$ with total weight at most one. Since $b_i$ is nonincreasing,
\[
 C-V_n\le \frac2n(P+e^{-pn/2}/p).
\]
We split the run after $l=\lfloor N/2\rfloor$ rounds. Both halves therefore yield a table with score at least $C-O(\epsilon)$, where
\[
 \epsilon=(P+e^{-pN/4})/N .
\]
Each table uses only the history of its own half. Applying the first bound in Eq.~\eqref{sm:tail} to the first half shows that the positive gains after $l$ sum to $O(\epsilon)$.

If $\Delta\le1/N$, Eqs.~\eqref{rate:spare} and \eqref{eq:clip} already prove the bound. Otherwise we compare the table deficits with the value of the last message by setting $h=\sqrt{\epsilon/\Delta}$. The same equations give $h^2=O(1/N)$ uniformly. We may suppose $N$ is large, since Eq.~\eqref{sm:table} handles all smaller $N$.

\emph{Distinguishing states at the midpoint.}
The second table scores nearly optimally on the memory left by the first half. We show that $D$ test states can still be distinguished at the midpoint with error $O(h^2)$. They probe the update channel and need not be among the training preparations.

The instrument that produces the first table has Kraus operators $K_i$, at most $D^2$ per table. The effects of the second measurement split into terms $f_jf_j^\dagger$, at most $D$ per table. Each entry $u_{ij}=K_i^\dagger f_j$ of the resulting array specifies one joint effect. The matrices $u_{ij}u_{ij}^\dagger$ sum to $\Id$. Grouping the terms by the table attached to row $i$ gives the first measurement. Grouping by the table attached to column $j$ gives the second on the initial space.

We apply the determinant list of Sec.~\ref{flags:sec} to this joint measurement. The Born laws satisfy Eq.~\eqref{flags:hall}, also for mixed states by convexity. Given a list, either marginal scores at most the value of the tables it contains. If a table repeats in that marginal, its value is at most $C_{D-1}$. The deficit of each marginal thus bounds the probability of a repeat by $O(\epsilon/\Delta)$. Two distinct entries $u,v$ occur together with probability
\[
 |u\wedge v|^2=\|u\|^2\|v\|^2-|u^\dagger v|^2 .
\]
By Cauchy--Binet this squared area is the coefficient of $xy$ in $\det(\Id+xuu^\dagger+yvv^\dagger)$. Two entries in the same row repeat a first table, and two in the same column repeat a second table. In either case $|u\wedge v|^2\le12h^2/p$ by the block estimate for $n\ge\lfloor N/2\rfloor$.

The squared moduli of the determinants sum to one over all $D$-element selections. Since their number is bounded, some $D$ entries have determinant bounded away from zero in modulus. We use their unit directions $x_r$ as test states and denote their positions by $(i_r,j_r)$. Both the original norms and all $|x_r\wedge x_s|$ for $r\ne s$ are bounded below. For $y_r=K_{i_r}x_r$ the row estimate places every entry in the selected row close to the same line,
\[
 u_{i_r j}=x_r(y_r^\dagger f_j)+O(h).
\]
Here $\|y_r\|\ge |y_r^\dagger f_{j_r}|=\|u_{i_r j_r}\|$. Since the selected directions are separated, the column estimate for two such rows gives $|y_r^\dagger f_j|\,|y_s^\dagger f_j|=O(h)$. Their images are therefore nearly orthogonal. Summing over columns gives $y_r^\dagger y_s=O(h)$ for $r\ne s$, since $\sum_j f_j f_j^\dagger=\Id$.

We next account for all branches of the first instrument. For an arbitrary row $i$, the same column estimate gives $|f_j^\dagger y_r|\,|u_{ij}\wedge x_r|=O(h)$. Since $K_i^\dagger y_r=\sum_j(f_j^\dagger y_r)u_{ij}$, this vector is within $O(h)$ of the line through $x_r$. We normalize the $y_r$ and multiply their column matrix by the inverse square root of its Gram matrix. This changes the normalized vectors by $O(h)$ and gives an orthonormal basis $v_r$. The effects of its measurement on the initial space satisfy
\[
 M_r=\sum_i K_i^\dagger v_r v_r^\dagger K_i,\qquad
 \tr[(\Id-x_rx_r^\dagger)M_r]=O(h^2).
\]
As $\sum_r M_r=\Id$, the $D$ success probabilities $x_r^\dagger M_rx_r\le1$ sum to $D-O(h^2)$. Each test state is therefore identified with error $O(h^2)$.

\emph{How much can the earlier predictions gain?}
An exactly readable basis forces the preceding effects to be diagonal~\cite{KI}. To quantify the error we pull the measurement of $v_j$ back through the averaged channels to the start of round $t\le l+1$. Its effects $M_j^t$ still distinguish the states $\tau_{j,t}$ obtained by evolving the test states $x_j$. Giving each outcome its index as a numerical label, we track the observable for the mean label, the uniform mixture of test states and the second moment of the observable,
\[
 T_t=\sum_j jM_j^t,\quad
 \mu_t=D^{-1}\sum_j\tau_{j,t},\quad
 W_t=\tr(\mu_t T_t^2).
\]
For small $h$, $\mu_t\succeq\Id/(2D)$ and the $j$th eigenvalue of $T_t$ in increasing order is within $1/4$ of $j$. Otherwise a limiting tuple would distinguish $D$ states perfectly in dimension $D$ without being a basis and its projectors. The small probability of an incorrect label also gives $W_t=D^{-1}\sum_j j^2+O(h^2)$, since $\tr(\tau_{j,t}T_t^2)$ lies between $(\tr\tau_{j,t}T_t)^2$ and $\sum_i i^2\tr(\tau_{j,t}M_i^t)$.

We absorb $\sqrt{p_x}$ into each round-$t$ Kraus operator $K$ with input $x$. The pullback identity $\sum_K K^\dagger T_{t+1}K=T_t$ expresses the change in the second moment as a sum of squares. With $Z_K=T_{t+1}K-KT_t$ we obtain
\[
 \delta_t=W_{t+1}-W_t=\sum_K\tr(\mu_t Z_K^\dagger Z_K).
\]
In the ordered eigenbases at $t,t+1$ we decompose $K=D_K+R_K$ into its diagonal and remaining parts. Unequal indices differ in eigenvalue by at least $1/2$. The lower bound on the uniform mixture controls the off-diagonal entries, and the changes in the second moment telescope, giving
\begin{equation}
 \sum_K\|R_K\|_2^2\le 8D\delta_t,\quad
 Z=\sum_{t\le l}\delta_t=O(h^2)=O(1/N).
 \label{eq:leak}
\end{equation}

Only coherences in the entering state can make the off-diagonal terms affect the score. For sample $s$ of probability $\pi_s$ we write $q_{sj,t}$ for diagonal entry $j$ of its entering state $\rho_{s,t}$ averaged over past rounds, and $r_{sj,t}$ for the Euclidean norm of the rest of that row. Positivity gives $r_{sj,t}\le\sqrt{q_{sj,t}}$. Replacing the prediction effects by their diagonals gives a classical score $A'_t\le C$, since the learner could simulate the earlier rounds during training and measure in this basis. The diagonal strategy loses $L_t=C-A'_t$ relative to the classical optimum. With $g_s(x,y)$ the conditional score, its loss relative to the full sample on basis state $j$ is
\[
 d_{sj,t}=\sum_K [\max_z g_s(x,z)-g_s(x,y)]\,\|K\ket j\|^2 ,
\]
where $x$ and $y$ denote the input and answer associated with $K$. Averaging over samples and basis states gives $\sum_{s,j}\pi_s q_{sj,t}d_{sj,t}=F+L_t$.

For $i\ne j$ we split $\langle Ki,Kj\rangle$ into the component along output $i$ and its orthogonal complement, writing $Ki=K\ket i$. The first term uses $R_K\ket j$, the second $R_K\ket i$. After weighting by the loss above and summing over $K$, we use Cauchy--Schwarz and Eq.~\eqref{eq:leak} to bound the absolute value by $O(\sqrt{\delta_t})(\sqrt{d_{si,t}}+\sqrt{d_{sj,t}})$. Summing over the rows of the entering state gives
\begin{align}
 |A_t-A'_t|&\le c_1\sqrt{\delta_t}\sum_{s,j}\pi_s r_{sj,t}\sqrt{d_{sj,t}}
 \nonumber\\
 &\le c_2\sqrt{\delta_t(F+L_t)} .\label{eq:lossrow}
\end{align}
Since $C-A_t\le e_t$, the loss of the diagonal strategy satisfies $L_t\le e_t+c_2\sqrt{\delta_t(F+L_t)}$. We call a round exceptional if $L_t\ge\Delta/2$. Then $F\le2B L_t$ and $L_t=O(e_t+\delta_t)$. There are only $O(1)$ such rounds, since $\sum e_t\le P=O(\Delta)$ and $Z=O(\Delta)$.

\emph{Why coherence decreases.}
Outside these exceptions the decoder must make use of every basis index. Any two indices have answer distributions with total variation distance greater than $1/2$ for some input. Otherwise the decoder could reserve mass $1/2$ from their overlap separately on each input. A single fair coin would select the common or residual halves for all inputs at once. In the common half both indices give one table, costing at least $\Delta$. The mean loss would then be at least $\Delta/2$.

Under the map with operators $D_K$, each coherence between indices $i\ne j$ is multiplied by $\sum_K K_{ii}\overline{K_{jj}}$. Cauchy--Schwarz within each input and answer bounds its modulus by the mean affinity of the two answer distributions, where affinity is the sum of the geometric means of corresponding probabilities. Since affinity is at most $\sqrt{1-\mathrm{TV}^2}$, the modulus is at most $a=1-p(1-\sqrt3/2)<1$ outside the exceptional rounds, and at most one always.

For fixed $s,j$ we suppress these indices in $q,r$. Restoring $R_K$ changes the output by $O(\sqrt{\delta_t})$ in Hilbert--Schmidt norm by Eq.~\eqref{eq:leak} and $\sum_K\|K\|_2^2=D$. Thus $r_{t+1}\le a r_t+O(\sqrt{\delta_t})$, with $a$ replaced by one on the exceptions. The diagonal entries vary slowly as well, with $|\sqrt{q_{t+1}}-\sqrt{q_t}|=O(\sqrt{\delta_t})$. In fact $\sqrt{q_{t+1}}$ is the norm of the rows $\langle j|K\sqrt{\rho_{s,t}}$ stacked over $K$. Omitting $R_K$ changes that norm by $O(\sqrt{\delta_t})$ and leaves $\sqrt{q_t}(\sum_K|K_{jj}|^2)^{1/2}$, with $\sum_K|K_{jj}|^2=1-O(\delta_t)$.

Iterating both estimates from $r_1\le\sqrt{q_1}$ gives
\[
 r_t\le c_3(a^{t-1}\sqrt{q_t}+w_t),\quad
 w_t=\sum_{u<t}a^{t-1-u}\sqrt{\delta_u}.
\]
The second term allows for newly generated coherence. The bounded number of exceptions changes only $c_3$. In replacing the initial diagonal entry by the current one we used $a^{t-1}\sum_{u<t}\sqrt{\delta_u}\le w_t$. The geometric weights sum to at most $1/(1-a)$, so $\sum w_t^2=O(Z)$ by Cauchy--Schwarz.

On rounds with $A_t>C$, Eq.~\eqref{eq:lossrow} gives $L_t=O(F+\delta_t)=O(\Delta)$. Substituting the bound on $r_t$ in the first line of that equation and using $d_{sj,t}\le1$ gives
\[
 (A_t-C)_+\le c_4\sqrt{\delta_t}\,(a^{t-1}\sqrt\Delta+w_t).
\]
Summing by Cauchy--Schwarz and using $Z=O(\epsilon/\Delta)$ and $Z=O(\Delta)$ bounds the early gains by $O(\sqrt{\Delta Z}+Z)=O(\sqrt\epsilon)$. The later ones sum to $O(\epsilon)$. Substituting the definition of the common error scale gives
\[
 P^2\le c_5(P+e^{-pN/4})/N .
\]
Solving this quadratic gives $P=O(1/N)$. Taking the supremum of net gains proves Eq.~\eqref{rate:main}.

\emph{The number of possible answers.}
The constant can also depend only on $D,p$, with no bound on $m$ (and $k\le1/p$). In each round, for each input, we need to preserve the channel averaged over answers and the contribution to the round score. These require at most $D^4+1$ real coordinates, the Hermitian Choi matrix and one real number. Conic Carath\'eodory preserves their sum by rescaling at most $D^4+1$ answer operations. All subsequent average entering states and round scores stay unchanged. For the basis argument alone we compress the two resulting table measurements separately, preserving each averaged channel and score. This keeps the actual channel to the midpoint and bounds the size of the array.

Suppose that, for each input $x$, the learner must choose its answer from $Y_x$. Given the sample, its best score is
\[
  Q(Y)=\sum_{s,x}\pi_sp_x\max_{y\in Y_x}g_s(x,y).
\]
Starting with an optimal collection of $D-1$ tables, we add a copy of one table with one entry changed to $y\in Y_x$. The possible gain on its assigned samples is the sum of their positive improvements at $x$, weighted by $\pi_s p_x$. It is at most $\Delta$. Summing over the old tables, inputs and new answers gives
\[
 Q(Y)-C\le (D-1)\Delta\sum_x |Y_x|.
\]
In Eq.~\eqref{eq:clip} we use for $Y_x$ the answers of an optimal $D$-message strategy for input $x$ alone. The conditional score on that input for any fixed past input string is at most this one-input optimum by Ref.~\cite{FW}. With $C_D^{(x)}$ denoting these optima, the clipping argument works with $F$ replaced by $F_{\rm sep}=\sum_x p_x C_D^{(x)}-C$. Then $0\le F_{\rm sep}\le Q(Y)-C$, giving $P=O_{D,p}(\Delta)$. In Eq.~\eqref{eq:lossrow} we instead use $Y_x$ containing the compressed round's answers and those of an optimal $D$-table collection. Restricting the maximum in $d_{sj,t}$ to $Y_x$ replaces $F$ by $Q(Y)-C=O_{D,p}(\Delta)$. The row estimates are unchanged, proving the assertion.

\emph{Rare inputs.}
Uniformity can fail when both the least positive input probability and $\Delta$ tend to zero. In a variant of the two-bit problem an ordinary request occurs with probability $1/(10N)$ and the remaining inputs ask for a known constant. Both learners can answer the constant without touching the memory. The quantum learner uses the same square-code measurement on every ordinary request. The square encoding gains $(\sqrt2-1)/4$ on the first ordinary request and loses at most one on each further request. If $M$ counts ordinary requests, $\E(M-1)_+\le \E\binom M2\le1/200$ and $\Pr(M\ge1)\ge 1/10-1/200$. Hence the total gain stays bounded away from zero.

\emph{The best horizon.}
For rational $p$ a constant in Eq.~\eqref{rate:main} is computable. The basis argument involves bounded numbers of Kraus operators and columns satisfying completeness and squared row and column area bounds $\le 12h^2/p$. Under these constraints the assertion that some input unit vectors are identified by an output basis with errors $\le c h^2$ for $0\le h\le1/c$ is a first-order sentence over the reals. Trying increasing integers $c$ by quantifier elimination~\cite{Basu} terminates by the proof above. The threshold for the two spectral bounds on $\mu_t,T_t$ is obtained in the same way. All remaining constants use arithmetic, square roots, geometric sums and the bound $u e^{-pu/4}\le4/p$ for $u\ge0$. In particular the number of exceptions has a computable bound $M$, so their factor in $c_3$ is at most $a^{-M}$. Below the resulting threshold in $N$, Eq.~\eqref{sm:table} suffices.

For a fixed rational finite problem and dimension, the supremum of $J_N$ over $N$ is an exactly computable real algebraic number attained at a finite horizon. The same holds for the maximum over the class of all bounded scores and laws with fixed $k,m,D$ and rational lower bound $p_0>0$ on positive input probabilities, assuming the class is nonempty.

At a fixed horizon we can bound the number of samples even when optimizing the problem itself. For $D<B$ we index by $U$ the $M=\binom BD$ collections of $D$ distinct tables. For a proposed strategy, $a_s$ is its total expected score given $s$ and $c_U(s)$ the best mean score in $U$. Keeping the rule posteriors fixed, we reweight the samples to maximize $\min_U\sum_s w_s[a_s-Nc_U(s)]$ on the probability simplex. This cannot lower the lead. Introducing a variable for the minimum gives a linear program. An optimal vertex with $l$ positive weights needs at least $l$ active collection inequalities besides normalization, so $l\le M$.

For labelling rules there are at most $m^k$ functions. The joint law of sample and rule, the scores, input probabilities, initial density matrices and instrument Choi matrices now range over compact semialgebraic sets. The quantum score is polynomial and the classical benchmark a finite maximum of polynomials. Real quantifier elimination~\cite{Basu} therefore computes the optimum and algebraic witnesses. Any round can be made the first by simulating its predecessors during training. If the one-round optimum is zero, every horizon gives zero. Otherwise a rational $0<\delta$ below it excludes horizons above $K(k,m,p)/\delta$ by Eq.~\eqref{rate:main}. This gives no efficient algorithm or cutoff for unbounded alphabets.

\subsection{When the inverse bound is attained}\label{sec:ties}

We now fix the problem and dimension, restricting to inputs and samples of positive probability. If $D=1$ or $C=C_*$ there is no gain. In the latter case each sample must attain its full optimum, so tied best tables agree in score on every supported input. Otherwise $\Delta>0$.

\begin{proposition}\label{prop:rates}\pdfbookmark[3]{Proposition S2. Ties and the rate of decay}{jump-prop-rates}
For every such fixed problem, $J_N=O(1/N)$. We have $J_N=\Theta(1/N)$ if and only if some optimal collection of $D$ classical tables contains two tables tied for best on a sample but giving different conditional scores there on some input. In the absence of such a tie, $J_N=O(e^{-pN/4}/N)$.
\end{proposition}

Here a tie compares the mean scores over the input law. The condition on individual inputs compares the scores $g_s(x,y)$ after conditioning on the sample. Neither the optimal tables nor the assignment of samples to them need be unique.

\emph{How a tie produces a gain.}
In an optimal collection, $T$ denotes the set of samples on which tables $i,j$ are both best. Their conditional score difference $d_s(x)$, that of $i$ minus that of $j$, has mean $\bar d_s=\sum_x p_xd_s(x)$. For $s\notin T$ the learner selects any best index $j(s)$. Given signs $\eta_x=\pm1$ we quantify the possible improvement and the cost of switching indices by
\begin{align*}
 a&=\sum_{s\in T}\pi_s\left|\sum_xp_x\eta_xd_s(x)\right|,\\
 b&=\sum_{s\notin T:\,j(s)\in\{i,j\}}\pi_s|\bar d_s|.
\end{align*}
Taking $\eta_x$ to agree with the sign of one nonzero difference vector on $T$ gives $a>0$, with either choice at zero. Each table is uniquely best for some sample, since deleting an inessential table would give $C_{D-1}=C$ despite $\Delta>0$. Hence $b>0$.

For $s\in T$ the sign $\xi_s=\pm1$ of the inner sum in $a$, again arbitrary at zero, determines the relative phase. The learner encodes $s$ as $(\ket i+\xi_s\ket j)/\sqrt2$ and stores $\ket{j(s)}$ on other samples. On the first input $x$ it measures in the basis rotated through $\eta_x\theta$ in this plane. Outcome $i$ on a tied sample then has probability $(1+\eta_x\xi_s\sin(2\theta))/2$. The learner stores the observed index in the original basis and uses that table for this and all later predictions.

The samples in $T$ gain $a\sin(2\theta)/2$ on the first input after averaging, and nothing thereafter since $\bar d_s=0$ on $T$. Elsewhere the only change is a swap of $i$ and $j$ with probability $\sin^2\theta$ independent of $x$. This costs $b\sin^2\theta$ in each round, including the first. Optimizing the difference gives
\begin{equation}
 J_N\ge\frac{\sqrt{N^2b^2+a^2}-Nb}{2}.
 \label{eq:tielower}
\end{equation}
For two fair bits the learner can use $00,11$ as tables and opposite signs for the two inputs. The tied words $01,10$ give $a=1/2$, and the other two give $b=1/2$. Equation~\eqref{eq:tielower} then recovers the lower bound in Eq.~\eqref{twoasym} of the article.

\emph{When all tied scores agree input by input.}
In the two halves of Sec.~\ref{sec:rate} we now have $Z=O(\epsilon)$ since $\Delta>0$ is fixed. Suppose every tie for best within every optimal collection gives the same conditional score on each input. We show that the small loss of the diagonal decoder then limits how much the off-diagonal entries can contribute.

At a fixed early round we draw a table independently for each basis index from the diagonal decoder, using its answer probabilities $\sum_{K:x,y}\|K\ket j\|^2/p_x$. Its loss $L=C-A_t'$ has two sources. With probability $\eta$ the collection is suboptimal. With probability $l_{sj}$ the collection is optimal but its table $j$ is not best for sample $s$. For the diagonal probabilities $q_s(j)$ of the entering state, finiteness of the collections and of the positive score gaps gives
\[
  \eta+\sum_s\pi_s\sum_j q_s(j)l_{sj}=O(L).
\]
In fact $L$ includes the gap to the optimum for every suboptimal collection and the loss from any nonbest choice within an optimal collection.

For fixed $s,x$ and $i\ne j$, the scores $U_i,U_j$ of the two independently drawn answers can differ only if the collection is suboptimal or one of the tables is not best. Since the scores lie in the unit interval,
\[
 \E[(U_i-U_j)^2]\le\eta+l_{si}+l_{sj}=r_{sij}.
\]
Independence gives $\E[(U_j-v)^2],\E[(U_i-v)^2]\le r_{sij}$ with $v=\E U_i$. For effects $E_{xy}$ of this round we may subtract $v$ from every score in the off-diagonal entry since $\sum_y E_{xy}=\Id$. Using
\[
 [K^\dagger K,T_t]=Z_K^\dagger K-K^\dagger Z_K
\]
and the spectral gaps of the observable from Sec.~\ref{sec:rate}, Cauchy--Schwarz gives
\[
 \left|\sum_y (g_s(x,y)-v)(E_{xy})_{ij}\right|
                =O(\sqrt{r_{sij}\delta_t}).
\]
Indeed on column $i$ or $j$ the score-weighted Kraus vectors have summed squared norm at most $p_x r_{sij}$ for this input, while the corresponding $Z_K$ vectors have summed squared norm $O(\delta_t)$. Recovering the effects divides by $p_x\ge p$.

The magnitude of the off-diagonal state entry is at most $\sqrt{q_s(i)q_s(j)}$. Since $\sum_s\pi_s\sum_{i\ne j}q_s(i)q_s(j)r_{sij}=O(L)$, another Cauchy--Schwarz inequality yields
\[
 A_t-C\le -L+c_1\sqrt{L\delta_t}\le c_1^2\delta_t/4.
\]
Summing over the first half and using Eq.~\eqref{eq:leak} bounds all early positive gains together by $O(\epsilon)$. The later ones also sum to $O(\epsilon)$, so
$P\le O((P+\exp(-pN/4))/N)$. Absorbing the term proportional to $P/N$ and taking the supremum proves $J_N=O(\exp(-pN/4)/N)$ and completes the dichotomy.

\emph{Exact equality after a finite horizon.}
Suppose the optimal deterministic map from samples to tables using at most $D$ distinct tables is unique on the support. This means both that the optimal set is unique and that each sample has a unique best table in that set. We show $J_N=0$ for all sufficiently large $N$.
The assigned tables are $b_{j(s)}$ and the sample probabilities $\pi_s$. For input law $q$, $C_b(q)$ denotes the score of this same assignment. Since the assignment is uniquely optimal among finitely many maps $s\mapsto b_{j(s)}$ using at most $D$ tables, its gap to every other map exceeds some $\gamma>0$ throughout a neighbourhood of the true law.

The cost of failing to read the assigned table depends on how well a single measurement of the actual initial states $\rho_s$ can identify it. The minimum error is
\[
 r=\min_{\{M_j\}}\sum_s\pi_s
       [1-\tr(\rho_sM_{j(s)})],
\]
where the minimization is over measurements of the assigned index. Conditional on the entire input string, with empirical law $q$, the output string is the result of one measurement on the initial state. For each input we select one of its occurrences uniformly and use the corresponding prediction, filling absent entries arbitrarily. Under $q$ the expected score of this table equals the conditional mean accuracy, or mean score, of the run.

By Frenkel and Weiner~\cite{FW} the conditional table law given each sample is a mixture of deterministic assignments using at most $D$ tables. Their mean probability of disagreeing with $b_{j(s)}$ is at least $r$, since the actual measured table can be used to guess $j(s)$. Thus the conditional score is at most $C_b(q)-\gamma r$ when $q$ is in the neighbourhood.

On atypical strings it is important to bound the possible gain by the same error. For any $q$ we claim the upper bound $C_b(q)+O(r)$. For a top unit eigenvector $u_j$ of each optimal $M_j$, the corresponding eigenvalue is $1-O(r)$ since some sample is assigned to $j$. As $\sum_j\tr M_j=D$, all remaining eigenvalues sum to $O(r)$. Hence for each $s$ assigned to $j$,
\[
 1-\langle u_j|\rho_s|u_j\rangle=O(r).
\]
Changing the table at input $x$ to an answer $y\ne b_j(x)$ costs $a_s=g_s(x,b_j(x))-g_s(x,y)$ on this group. Its weighted sum $\beta=\sum_{s:j(s)=j}\pi_s a_s$ is strictly positive, since changing just this table entry gives a different feasible assignment. If $E$ is the effect for answer $y$ and $z=\langle u_j|E|u_j\rangle$, then
\[
 |\sqrt{\tr \rho_s E}-\sqrt z|^2
 \le 2(1-\langle u_j|\rho_s|u_j\rangle).
\]
For a pure state we choose its phase so that its overlap with $u_j$ is nonnegative. The reverse triangle inequality after applying $\sqrt E$ gives the bound, which extends to mixed states by convexity in $\tr\rho_s E$. Thus the score lost on this group through answer $y$ is
\[
 \sum_{s:j(s)=j}\pi_s a_s \tr\rho_s E
 \ge \beta z-O(\sqrt{rz}+r)\ge-O(r).
\]
Summing and averaging over $q$ proves the claim. As $N$ grows the probability of leaving the neighbourhood tends to zero, whereas $\E C_b(q)=C$. The negative term on typical strings therefore dominates the possible gain on all other strings, uniformly in the encoding, even if $r$ tends to zero. This proves eventual equality. The argument even allows the decoder to know the entire input string after the state is committed.

\subsection{The coefficient of the inverse law}\label{sec:prefix}

To see why $\kappa=\lim_N NJ_N$ exists, we ask how long the learner needs to retain coherence. In the restricted optimum $J_N^{[T]}$ only the first $T$ predictions use quantum memory. Before the next input the learner measures once and stores one of $D$ table indices. With the contraction factor $a<1$ from Sec.~\ref{sec:rate}, we claim that for $0\le T\le N/4$,
\begin{equation}
 0\le N(J_N-J_N^{[T]})\le c(a^T+N^{-1/2})
 .
 \label{eq:shortread}
\end{equation}
In the nontrivial case $\Delta>0$ we keep the first $T$ rounds of an optimal strategy, for which $P=O(1/N)$.

The best score $B_T$ from the final measurement and its tables is at most $C$ and at least \emph{every} subsequent diagonal score $A'_t$, in any basis. To realize the score of any one such round, the learner can pull its basis measurement back through the intervening averaged channels and choose the best table for each outcome. We can therefore compare a single readout with diagonal strategies in different bases, choosing the bases separately at two cuts of the run.

At a cut after round $l$, if both blocks give tables within $\eta$ of $C$, the array argument through Eq.~\eqref{eq:leak} gives $Z=O(\eta/\Delta)$ for the first block. The number of exceptional rounds is bounded as before since $\Delta$ is fixed. For $0\le u<l$, the first line of Eq.~\eqref{eq:lossrow}, $d_{sj,t}\le1$ and the estimate on $r_t$ give
\[
 \sum_{u<t\le l}|A_t-A'_t|
 \le c'\sum_{u<t\le l}\sqrt{\delta_t}\,(a^{t-1}+w_t)
 =O(a^u\sqrt Z+Z),
\]
by Cauchy--Schwarz and $\sum_t w_t^2=O(Z)$.

The midpoint cut $l=\lfloor N/2\rfloor$ tells us how close $B_T$ is to the classical optimum. Both deficits are $O(N^{-2})$, so with $u=T$ the error is $O(a^T/N+N^{-2})$. Averaging over these $l-T$ rounds gives $C-B_T=O(N^{-2})$, since the actual losses sum to at most $P$.

A second cut at $l'=N-\lceil\sqrt N\rceil$ leaves only $\lceil\sqrt N\rceil$ rounds to estimate separately. The shorter block still gives deficit $O(N^{-3/2})$ by the block estimate, so the error from $l+1$ through $l'$ is $O(N^{-3/2})$ by taking $u=l$. The measurement attaining $B_T$ therefore costs at most the sum of these errors through round $l'$ when the learner retains its index. On the remaining rounds it loses at most
\[
 (N-l')(C-B_T)+\sum_{t>l'}(A_t-C)_+=O(N^{-3/2})
\]
by Eq.~\eqref{sm:tail} and the block estimate for the prefix. This proves Eq.~\eqref{eq:shortread}.

\emph{The cost of keeping a table.}
For fixed $T$, a strategy for the first $T$ predictions followed by one measurement produces a pair of numbers. Its expected lead so far is $u=\sum_{t\le T}(A_t-C)$, and each later prediction costs $z=C-B_T\ge0$. We write $f_T(h)$ for the largest $u$ attainable with $z\le h$. Since a classical strategy attains $(0,0)$ and every such strategy can run for $N>T$ predictions,
\[
 0\le f_T(h)\le J_N+(N-T)h.
\]
In particular $f_T(0)=0$ and $N=\lceil h^{-1/2}\rceil$ gives $f_T(h)=O(\sqrt h)$ as $h\downarrow0$. The finite polynomial description in Sec.~\ref{sec:rate} makes $f_T$ semialgebraic~\cite{Basu}. The bounded ratio $f_T(h)/\sqrt h$ has a limit $\alpha_T$ at zero, since every strict superlevel set is a finite union of points and intervals. Subtracting the cost of keeping the table over the remaining rounds gives
\begin{equation}
 J_N^{[T]}=\max_{0\le h\le1}\{f_T(h)-(N-T)h\}.
 \label{eq:tangent}
\end{equation}
The maximizers in Eq.~\eqref{eq:tangent} tend to zero since $f_T\le T$. For any $\delta>0$ we can therefore bound the maximum using $(\alpha_T+\delta)\sqrt h$ above and $(\alpha_T-\delta)_+\sqrt h$ below, the latter evaluated at $h=[(\alpha_T-\delta)_+/(2(N-T))]^2$. Letting $\delta$ decrease to zero gives
\begin{equation}
 \kappa_T=\lim_{N\to\infty}NJ_N^{[T]}=\alpha_T^2/4,\qquad
 \kappa=\sup_T\kappa_T .
 \label{eq:coefficient}
\end{equation}
For the second identity in Eq.~\eqref{eq:coefficient}, one may retain an already classical index through extra rounds, so the $\kappa_T$ increase weakly. Equation~\eqref{eq:shortread} forces the lower and upper limits of $NJ_N$ to equal their supremum and gives $0\le\kappa-\kappa_T\le c a^T$. For algebraic data, quantifier elimination applied to the limit defining $\alpha_T$ computes the algebraic number $\kappa_T$. The bounds in Sec.~\ref{sec:rate} and the positive gap $\Delta$ give an effective $c$, so $\kappa$ is computable to any prescribed accuracy.

For example, a small rotation $\phi$ that earns $u=a_1\phi+o(\phi)$ and incurs $z=b_1\phi^2+o(\phi^2)$, with $a_1,b_1>0$, gives $\kappa\ge a_1^2/(4b_1)$. For the two fair bits $a_1=b_1=1/2$, recovering $1/8$ with a single measurement.

\emph{The value of the last classical message.}
For nonnegative net gain we have $P=O(\Delta/N)$, and the constant in Eq.~\eqref{eq:shortread} depends only on $k,m,p$. Both statements are immediate if $F=0$. Otherwise, to obtain estimates that remain uniform as the last message becomes less valuable, we cap the loss on each sample without changing either classical optimum. The loss weighted by the sample probability is
\[
 \ell_s(x,y)=\pi_s[\max_z g_s(x,z)-g_s(x,y)] .
\]
For each collection $U$ of $D$ or $D-1$ tables, $h_U(s)$ is the minimum of $\sum_xp_x\ell_s(x,b(x))$ over $b\in U$, and $h_U=\sum_s h_U(s)$. Both sizes matter here. We average $h_U(s)/h_U$ over all $M_*=\binom BD+\binom B{D-1}$ such collections to obtain a prior $\nu_s$. Each $h_U\ge F>0$. With $R=M_*B\Delta/p$ we cap each $\ell_s$ at $R\nu_s$. A table in $U$ affected on $s$ now loses at least
\[
 pR\nu_s\ge B\Delta h_U(s)/h_U .
\]
Hence the capped loss of $U$ lies between $\min(h_U,B\Delta)$ and $h_U$. Since $F+\Delta\le B\Delta$ by Eq.~\eqref{rate:spare}, both optimal losses are unchanged.

The auxiliary problem has prior $\nu_s$ and scores $1-\min\{1,\ell_s/(R\nu_s)\}$ on its support, arbitrary elsewhere. Dividing both optimal losses by $R$ gives $\Delta'=\Delta/R=p/(M_*B)$. Capping can only reduce the learner's loss, so $A_t-C\le R(A_t^{\rm new}-C^{\rm new})$ for the same instruments. Section~\ref{sec:rate} applies to any bounded conditional scores, giving $P\le RP^{\rm new}=O(\Delta/N)$.

We now make both cuts in the auxiliary problem. Since $\Delta'$ is bounded below, the estimates on $Z$ and the number of exceptions are uniform. They concern the same instruments, so the row recursion holds for \emph{every} original state. We obtain the uniform bound by returning to the original scores both in Eq.~\eqref{eq:lossrow}, where $d_{sj,t}\le1$, and in choosing $B_T$.

\emph{Reading the trained state before the first input.}
The classical simulation in the proof of Lemma~\ref{lem:advance} of the article uses the sample. Here we have only the state prepared by the learner.

\begin{proposition}\label{prop:readout}\pdfbookmark[3]{Proposition S3. Reading the initial state once}{jump-prop-readout}
For a strategy with $\sum_{t=1}^N A_t\ge NC$, let $B_0$ be the best mean score obtained by measuring its initial state once, before testing, and storing the index of one of $D$ fixed tables. For $D\ge2$,
\[
  0\le C-B_0=O(\Delta/N^2+N^{-3}).
\]
Replacing the strategy by this measurement costs at most $O(\Delta/N+N^{-2})$ in total expected score. The constants depend only on $k,m,p$.
\end{proposition}

The readout may depend on the problem, strategy and horizon. For $F>0$ the new prior gives $P^{\rm new}=O(1/N)$. Cutting the auxiliary run at $l=\lfloor N/2\rfloor$ gives deficits $O(N^{-2})$ on both halves and therefore $Z=O(N^{-2})$. With $u=\lfloor N/4\rfloor$ the same argument as for Eq.~\eqref{eq:shortread} gives, for the original prior,
\[
  \sum_{u<t\le l}|A_t-A'_t|=O(a^u\sqrt Z+Z)=O(N^{-2}).
\]
Pulling the basis measurement back to the initial state and choosing a best table per outcome gives at least $A'_t$. Hence $(l-u)(C-B_0)\le P+O(N^{-2})$. Both claims follow since $P=O(\Delta/N)$.

When $F=0$, every round attains the full conditional optimum almost surely. We may therefore run the instruments on a prescribed sequence of $n=\lfloor N/k\rfloor$ blocks, each listing all supported inputs once, since this sequence has positive probability. Each block gives an optimal table for the actual sample with certainty. The issue is that more than $D$ tables may occur.

For block $i$ we write $E_i(W)$ for the effect of obtaining a table in $W$, and $q_i(W)$ for the probability that the distinct tables in its determinant list form exactly $W$ (Sec.~\ref{flags:sec}). Some nonempty $W$ of size at most $D$ has $\sum_i q_i(W)\ge n/2^B$, since there are at most $2^B$ such sets. On every entering state, even after earlier misses, the chance of hitting $W$ is at least $\lambda_{\min}(E_i(W))\ge\det E_i(W)\ge q_i(W)$, since the determinant is the probability that all entries belong to $W$. Taking the first hit, or any member of $W$ on failure, defines a single measurement with at most $D$ outcomes. Each hit is optimal, so $C-B_0\le\exp(-n/2^B)$ even for $\Delta=0$. For $D=1$ the scores coincide.

Both orders in $N$ are sharp at fixed positive $\Delta$. In the fair two-bit code of Eq.~\eqref{pair}, the learner replaces each initial state by the maximally mixed state with probability $r=1/(4N^2)$. Before testing, measuring along the axis of the opposite words $00,11$ attains $C=3/4$ on the original code, while the common mixed component scores $1/2$ under every readout. Hence $C-B_0=r/4$. The first measurement attaining the lower bound in Eq.~\eqref{rac:net} still gives a lead of $(1-r)(\sqrt{N^2+1}-N)/4-Nr/4\sim 1/(16N)$ when its answer is repeated.

Convergence of $NJ_N$ itself need not be uniform. Biasing the bit requests changes $\kappa$ discontinuously while each finite-$N$ optimum is continuous.

\emph{One finite list for all run lengths.}
When the finite rule set, input law and reward $g(R,x,y)$ are fixed, only the joint law of sample and rule varies. For $D<B$ the sample bound in Sec.~\ref{sec:rate} lets us use the same $\binom BD$ sample labels for every horizon when maximizing the lead. Each classical assignment has linear score on the simplex of joint laws. The region where it is optimal is a polytope. There each fixed quantum strategy also has linear lead, so $J_N$ is convex and some vertex maximizes it. The union of these vertex sets is finite and independent of $N$. Thus the limit of the largest $NJ_N$ equals the largest fixed-problem coefficient $\kappa$.

For binary answers even varying the reward gives no larger maximum than ordinary accuracy. Given $s$, a posterior on functions can be constructed from independent labels with $\Pr[R(x)=1\mid s]=(1+g_s(x,1)-g_s(x,0))/2$. Accuracy differs from the original score by an answer-independent term that cancels in the lead.

\emph{Allowing the input law to vary.}
Even when the input probabilities and rewards vary, one fixed finite problem attains the largest leading coefficient. We fix $k,m,D$ and a lower bound $p_0>0$ on supported input probabilities. We allow all joint laws of sample and labelling rule and all rewards in $[0,1]$, or keep the reward fixed, as for ordinary accuracy. For either nonempty class,
\begin{equation}
 \lim_{N\to\infty}\sup_{\mathcal P}N J_N(\mathcal P,D)
   =\max_{\mathcal P}\kappa(\mathcal P,D).
 \label{eq:moving}
\end{equation}
Although the input law affects every update, Eq.~\eqref{eq:shortread} reduces the comparison to finitely many early inputs.

The case $D\ge m^k$ is immediate. We consider a sequence of problems approaching the upper limit on the left. If this limit is zero the claim follows from nonnegativity, so we may restrict to supports with more than $D$ possible tables. By the sample reduction in Sec.~\ref{sec:rate}, a common finite number $M$ of sample labels suffices, padding by zero weights. Along a subsequence the input support is fixed, the input laws $p_N$ converge to $p_*$ and the joint laws $z_{N,sR}$ and rewards $g_N$ converge. We denote the limit problem by $\mathcal P_*$. The arrays
\[
 h_N(s,x,y)=p_N(x)\sum_R z_{N,sR}g_N(R,x,y)
\]
converge to $h_*$. Some deterministic classical assignment is optimal along a further subsequence and hence also at the limit.

For fixed $T$ and a strategy attaining $J_N^{[T]}$, we track the remaining lead $U_t$ from rounds $t+1$ through $N$ conditional only on the first $t$ inputs, averaging past outcomes. For each fixed input prefix the entering states are admissible encodings of the samples, so $U_t\le c/(N-t)$ by Eq.~\eqref{rate:main}. Also $\E U_t\ge-O(1/N)$ for $t\le T$ since the net lead is nonnegative and all positive gains sum to $O(1/N)$. Hence $\E|U_t|=O_T(1/N)$.

To separate the input used for scoring from those that determined the state, we associate to a string of $T$ inputs the sum
\[
 Z=\sum_{t=1}^T\big(U_{t-1}-\E[U_t\mid X^{t-1}]\big)+U_T .
\]
Each difference is the gain in round $t$ given the preceding inputs, with the current input averaged afresh. Thus $\E Z=J_N^{[T]}$ and $\E|Z|=O_T(1/N)$. We change only the law used to average these strings to $p_*^{\otimes T}$, keeping all current-input weights inside $h_N$. For fixed $T$ the likelihood ratios tend uniformly to one by the probability floor, so $N\E Z$ changes by $o(1)$.

With the strategy and this last averaging law fixed, the resulting scaled mean is a linear function $L_N(h)$ on the polytope in $[0,1]^{Mkm}$ where the common classical assignment is optimal. We use only coordinates for supported inputs. Linearity holds because each difference above evaluates only the present score, and the final $N-T$ scores all use the same table index. If $h_N\ne h_*$ we extend the segment from the limit through the current array. With $\epsilon_N=\sqrt{\|h_N-h_*\|}$ this gives
\[
 h_N=(1-\epsilon_N)h_*+\epsilon_N h'_N .
\]
For large $N$, $h'_N$ lies in this polytope. Every inequality tight at $h_*$ holds along the ray through $h_N$, and $h'_N\to h_*$ preserves all strict inequalities. For every $h$ in the polytope the auxiliary array with input law $p_*$, uniform sample prior and conditional scores $p_0h(s,x,y)/p_*(x)$ has scaled lead $(p_0/M)L_N(h)$ for the chosen strategy. Section~\ref{sec:rate} applies directly to such arrays, whether or not they arise from the original rule set. Hence $L_N(h'_N)$ is bounded above uniformly by Sec.~\ref{sec:rate}. At $h_*$ we have $L_N(h_*)\le NJ_N(\mathcal P_*,D)$. The same comparison holds directly if $h_N=h_*$. The uniform estimate in Eq.~\eqref{eq:shortread} now bounds the original upper limit by $\kappa(\mathcal P_*,D)+ca^T$. Letting $T$ grow proves Eq.~\eqref{eq:moving}, since every fixed problem gives a lower bound on the lower limit. This argument does not require the maximizing problems at finite $N$ to come from a common finite list.

\subsection{An input law with no lower bound on its probabilities}\label{general}

We prove, for $D\ge2$ and $\Delta=C_D-C_{D-1}\ge\Delta_0>0$,
\begin{equation}
 J_N\le K(D,\Delta_0)/N .\label{eq:arbitrary}
\end{equation}
There is no bound on the number of inputs, answers or samples. We first work with finite sets to use the preceding results, then pass to measurable spaces. All constants in this proof may depend on $D,\Delta_0$ alone.

\emph{A readable basis without a repeated input.}
For a strategy of nonnegative net gain we have $\sum e_t\le P=O_D(1)$ by Theorem~\ref{bound} of the article. In a block of $n$ rounds, $V_i$ again denotes the best fresh score given its first $i$ input and answer pairs. Drawing the next answer from its conditional law given this history and the current input scores at most $V_{i-1}$. The Pinsker and Holevo argument in Sec.~\ref{root} of the article therefore gives
\[
 \sum_{i=1}^n(A_i-V_{i-1})_+^2\le\tfrac12\ln D,\quad
 C-V_n\le P/n+\sqrt{\ln D/(2n)} .
\]
The second inequality follows by averaging and monotonicity of $V_i$. It replaces the wait for a repeated input by an estimate of the information still available.

We split the run into blocks of lengths $N-l$ and $l$ with $l\le N/2$ sufficiently large. Both table scores are within $O(l^{-1/2})$ of $C$. Compressing each table instrument to at most $D^4+1$ outcomes as in Sec.~\ref{sec:rate} preserves the score and averaged channel. In particular the actual channel to the cut stays unchanged. On the joint determinant list, a repeated table in either block costs at least $\Delta$, so every squared area used in the array argument is $O(l^{-1/2})$. The array argument uses the input probabilities only to obtain this area bound. The array now has bounded size, so the resulting $D$ test states are distinguishable at the cut with errors $O(l^{-1/2})$. Pulling the measurement back through the actual rounds gives, as in Eq.~\eqref{eq:leak},
\[
 Z=\sum_{t\le N-l}\delta_t=O(l^{-1/2}).
\]

\emph{Why the later part of a prefix costs less.}
In the successive bases of a prefix with small $Z$, we track the largest coherence over all samples. This is measured by $o_t$, the maximum Hilbert--Schmidt norm of the off-diagonal part of the entering state. The first line of Eq.~\eqref{eq:lossrow} with $d_{sj,t}\le1$ gives $|A_t-A'_t|\le c\sqrt{\delta_t}\,o_t$. Thus $L_t=C-A'_t\le e_t+c\sqrt{\delta_t}$ and only a bounded number of rounds have $L_t>\Delta_0/2$.

On every other round the input-averaged total variation distance of the answer laws of any two indices is at least $\Delta_0/2$. Otherwise using one index's decoder for both would lose less than $\Delta_0/2$, contradicting the definition of $C_{D-1}$. The mean affinity is therefore at most $a=\sqrt{1-\Delta_0^2/4}<1$ by concavity. The diagonal parts of the Kraus operators multiply each off-diagonal entry by a number of modulus at most $a$. Including the remaining terms gives $o_{t+1}\le a o_t+c\sqrt{\delta_t}$, with $a$ replaced by one on the exceptions. As in Sec.~\ref{sec:rate}, summing the geometric convolution gives
\[
 \sum_t o_t^2=O(1),\qquad
 \sum_{t\ge N/4}o_t^2=O(Z+e^{-c' N}).
\]
Here and below the sums stop at the prefix end. Consequently the sum of $|A_t-A'_t|$ is $O(\sqrt Z)$ over the prefix, and only $O(Z+e^{-c'N})$ over its part from $N/4$ onwards.

\emph{Using one of the learner's own basis measurements.}
A small loss late in the prefix gives a more accurate measurement for the earlier rounds. If $2l\le 3N/4$, averaging over the last part of the prefix gives some $N-2l<t\le N-l$ with
\[
 L_t\le c(P+Z+e^{-c'N})/l=:\xi .
\]
This particular basis measurement already distinguishes $D$ sample states with error $O(\xi)$. Keeping its $D$ stochastic answer tables and assigning each sample its best table improves the score by at most $\xi$. Deleting table $j$ would lose at least $\Delta-\xi$. For each sample, $d_s$ denotes the positive part of the mean score of $j$ minus that of its best competitor. Then
\[
 \sum_s\pi_s d_s\ge\Delta-\xi,\qquad
 \sum_s\pi_s d_s(1-q_{sj,t})\le\xi .
\]
Some sample thus gives outcome $j$ with probability at least $1-\xi/(\Delta-\xi)$. For $l$ large enough that $\xi<\Delta_0/3$ the selected samples are distinct. Pulling this measurement back to the start gives a new variance bound $O(\xi)$ through round $N-2l$. Writing $Z_l$ for the bound through round $N-l$, we obtain
\[
  Z_{2l}\le c_1(P+Z_l+e^{-c'N})/l .
\]
The bases may change in this step.

Applying the improvement twice, first with $l$ and then with $2l$, proves that for $l\le N/8$ sufficiently large the prefix ending at $N-4l$ admits bases with
\[
 Z=O(P/l+l^{-5/2}).
\]
With $l=\lfloor N/16\rfloor$ the first quarter's positive gains are at most $O(\sqrt{P/N}+N^{-5/4})$. Moreover, at some time between $N/4$ and $N/2$ we have $o_t=O(\sqrt P/N+N^{-7/4})$ by averaging the squared coherences. Dephasing then changes every later score by at most $\sqrt D\,o_t$ by trace distance contraction. Each dephased score is at most $C$, since a classical learner can sample the basis index during training and simulate the later rounds up to any specified prediction.

Finally $l=\lceil\sqrt N\rceil$ leaves a short enough tail for this dephasing estimate. From the end of the first quarter through round $N-4l$ the later-part estimate bounds positive gains by $O(P/\sqrt N+N^{-5/4})$. For the last $4l$ rounds we use the same dephasing time $t$ chosen with $l=\lfloor N/16\rfloor$. Their total positive gain is at most $4l\sqrt D\,o_t=O(\sqrt{P/N}+N^{-5/4})$ with the new $l=\lceil\sqrt N\rceil$. Adding the three bounds yields $P=O(\sqrt{P/N}+P/\sqrt N+N^{-5/4})$, proving Eq.~\eqref{eq:arbitrary}.

\emph{Measurable data and predictions.}
We allow the rule, training sample, input and answer to take values in standard Borel spaces. The model permits bounded measurable scores in $[0,1]$, measurable encodings and measurable instrument kernels with trace-preserving totals. The test inputs remain independent draws from a known common law, independent of rule and training, with no feedback or other persistent record. Classical values are suprema. Under these assumptions the supremum of $J_N$ over problems is unchanged at each fixed $N,D$, and Eq.~\eqref{eq:arbitrary} continues to hold up to a change in its constant.

For a given strategy, horizon and $\varepsilon>0$, we first group samples whose initial states are close. Compactness gives a finite partition into cells of trace distance diameter at most $\varepsilon$, which we refine by the message of a deterministic classical encoder scoring within $\varepsilon$ of $C_D$. Using the mean initial state in each positive-mass cell $i$ preserves the initial mean and changes each round's score by at most $\varepsilon$, since the expected score given a rule is the expectation of an effect on the initial state.

To obtain finitely many answers, we round the vector $(\E[g(R,x,y)\mid i])_i$ down to a grid of mesh at most $\varepsilon$. The finitely many vectors $v_j$ partition the answers at each input $x$ into sets $B_j(x)$. To track which sets either learner uses, we form an equal mixture $\mu_x$ of the answer laws on $\Id/D$ in all rounds and the near-optimal classical answer laws for all messages. The input need only specify $H(x)=\{j:\mu_x(B_j(x))>0\}$. An absent cell has zero operation in every round by faithfulness of $\Id/D$.

At input $H$, the operation for answer $j$ is the conditional mean of the instrument on $B_j(x)$ given $H(x)=H$, with score $v_{j,i}$ if $j\in H$ and zero otherwise. The averaged channel in every round is unchanged and rounding costs at most another $\varepsilon$. These are measurable kernel integrals over finitely many cells. If rules must be functions, distinct constant functions with extra zero-score answer symbols can label the cells $i$.

Every classical strategy for this finite problem lifts to the original by drawing an answer from $\mu_x$ conditioned on $B_j(x)$, using any answer for an absent cell. Its score can only increase. Conversely, averaging the near-optimal classical decoder's probabilities of the cells given $H$ attains at least $C_D-2\varepsilon$ in the finite problem. Thus $C_j^{\rm fin}\le C_j$ for every $j$ and $\Delta^{\rm fin}\ge\Delta-2\varepsilon$. The original strategy's lead is at most $J_N^{\rm fin}+2N\varepsilon$ since $C_D^{\rm fin}\le C_D$. For $\Delta\ge\Delta_0>0$ we take $\varepsilon<\Delta_0/4$ and apply the finite bound at $\Delta_0/2$ before letting $\varepsilon$ tend to zero at fixed $N,D$. For a finite input law we can retain $x$ itself, so the bound with constant depending only on $D,p$ also transfers.

If $\Delta=0$, adding any one table to a near-optimal collection of $D-1$ tables improves the score by arbitrarily little. Summing over any finite collection shows $C_j=C_D$ for $j\ge D$. Any quantum strategy can be approximated in any specified round by a classical one with finitely many messages, by sending the initial state cell and simulating the protocol. Hence $J_N=0$ in this case. This proves inverse-horizon decay for every fixed problem in this model. The exact coefficient and tie criterion above use finiteness.

\section{Prediction without error}\label{conflict}

We return to finite supports. Orthogonality graphs arise in communication tasks based on contextuality~\cite{SHP,Gupta} and memory bounds for finite automata~\cite{Prakash}. Here one state must answer every successive input with certainty. Conditional on rule $i$, inputs are independent draws from a law $\mu_i$ and are independent of training.

For deterministic labels the vertices of the graph in Sec.~\ref{input} of the article can be the possible training samples. Two samples are adjacent if rules compatible with the respective samples give different labels on a common possible input. This is the characteristic graph for computing a function with side information~\cite{Witsenhausen,OR}. A loop precludes certainty even with the full sample. Otherwise the proof in the article applied to encoded supports gives the chromatic number and orthogonal rank as the classical and quantum minima.

With quantum training data the encoding channel must give orthogonal output supports for conflicting rules. The single-question condition~\cite{Stahlke} suffices for every round since projections onto the answer subspaces preserve the states. For promise equality the corresponding graph characterization appears in Refs.~\cite{Wolf,Briet}.

\subsection{The probability of a perfect run}
When the memory is too small for certainty, we can still ask how often the learner answers every input correctly. Here training reveals a deterministic rule $i$ drawn from the prior $\pi$. Conditional on $i$, each input has law $\mu_i$.
If $s_i(h)$ is the accuracy of table $h$ under rule $i$, the optimal classical probability of a perfect run is
\begin{equation}
 W_N^{\rm cl}(D)=\max_{h_1,\ldots,h_D}
       \sum_i\pi_i\left[\max_j s_i(h_j)\right]^N .
 \label{static}
\end{equation}
To allow for updates, let $s_{ti}$ be the highest accuracy in round $t$ over the decoder's possible entering messages for rule $i$. Even after an entirely correct past, the next input has law $\mu_i$. Multiplying the conditional bounds and using the arithmetic--geometric mean inequality gives the upper bound
\[
 \sum_i\pi_i\prod_t s_{ti}
 \le\frac1N\sum_t\sum_i\pi_i s_{ti}^N.
\]
Each inner sum is convex in the decoder probabilities and hence is maximized by deterministic tables. For a maximizing collection the learner can keep the index of the best table for each rule throughout the run, attaining Eq.~\eqref{static}. The same maximization at power one gives the optimal mean accuracy $A^{\rm cl}$.

\subsection{The qutrit}
In the qutrit example each input presents two candidates for the hidden ray, a list of size two~\cite{Briet}. Pair discrimination has been studied under bounds on dimension~\cite{BNV} and on the probability of identifying the preparation without the pair~\cite{CS,MCS}. In the latter setting Manna, Chaturvedi and Saha~\cite{MCS} average over all pairs. Here the candidates must be adjacent in the Yu--Oh graph, whose chromatic number is four~\cite{MR}. We draw a uniform ray and then a uniform incident edge. Cruzeiro's endpoint game~\cite{Cruzeiro} gives equal weight to all $48$ incidences.

The thirteen rays consist of the axes $e_1,e_2,e_3$, the six rays $d_i^\pm=e_{i+1}\pm e_{i+2}$ with cyclic indices, and the four sign vectors $(\pm1,\pm1,\pm1)$ modulo overall sign, as in Yu and Oh~\cite{YO}. Two rays conflict exactly when orthogonal. Of the $24$ edges, four meet each axis and each of the six $d$ rays, and three meet each sign ray.

Since the axes form a triangle, we may name their colours $1,2,3$. In any three-colouring $d_i^\pm$ must take the two colours other than $i$. The neighbours of the four sign rays are precisely the four triples $d_1^{s_1},d_2^{s_2},d_3^{s_3}$ with $s_1s_2s_3=-1$. Of the eight possible triples, only the two cyclic shifts of the colours use all three. Their signs differ in all positions, so exactly one has the required parity. Its sign ray needs a fourth colour.

Giving this ray any existing colour creates a single conflict with a $d$ ray. If their common table favours the sign ray on that pair, it errs on just one of four inputs at the $d$ ray. Every collection of three tables must err on at least one input, of probability at least $1/4$ at its ray. This attains the smallest possible loss both in mean accuracy and in the probability of a perfect run by Eq.~\eqref{static}, giving the two values in the article. For uniform incidences the one-round optimum is $47/48$.

We can preserve the distribution of one labelled test while making inputs independent of the rule. In both experiments training consists of a uniformly chosen edge incident to the hidden ray, labelled by that endpoint. Only the test distribution changes. For $e=(u,v)$ with endpoint degrees $d_u,d_v$, the first experiment gives pair probability $(1/d_u+1/d_v)/13$ and probability $p_e=d_v/(d_u+d_v)\in[3/7,4/7]$ of the first label given $e$. In both experiments we independently assign labels before training to all pairs missing the hidden ray, using first-label probabilities $r_e=(13p_e-1)/11$. These labels are unused in the first experiment. In the second, test pairs are drawn independently of the rule with the same marginal probabilities. One ray forces the first label and eleven use the assigned label, giving $(1+11r_e)/13=p_e$.

\section{When a measurement is uniquely determined by the states it distinguishes}\label{sec:beyond}

Suppose two measurements read the same classical index without error. They may still differ on another state. A learner could then use the input to choose between them, gain on that state and retain the index for all later predictions. We show that this is the only way a memory with the following simulation property can keep a lead.

We place a finite-dimensional compact convex state space $\mathcal K$ at height one. The height functional $u$ on its cone satisfies $u(\sigma)=1$ on normalized states. We allow all affine effects from $\mathcal K$ to $[0,1]$ and all finite measurements, whose effects sum to $u$. An instrument consists of positive linear maps on the cone whose sum preserves $u$. Each branch gives a vector of height equal to its probability. For a branch of positive probability, dividing by that probability gives the updated state. The upper bound allows all positive instruments. The lower bound needs only measurement followed by state preparation, so restrictions permitting these operations are harmless.

We assume that $D\ge2$ states can be perfectly distinguished. For every finite family of preparations we require that $D$ classical messages and shared randomness independent of the preparation suffice to simulate the statistics of any one measurement. The signalling dimension is then $D$~\cite{Hyp,DTB}. We return to independent inputs drawn from a common law independent of the rule and sample. The learner receives no feedback and retains only this system between predictions. The optimum $J_N^{\mathcal K}$ of $\sum_t(A_t-C)$ with $C=C_D$ is nonnegative because the learner can read a distinguishable index and prepare its state again.

\begin{theorem}\label{thm:readout}\pdfbookmark[2]{Theorem S1. Unique measurements and vanishing lead}{jump-thm-readout}
The optimal total gain $J_N^{\mathcal K}$ tends to zero in every fixed finite problem if and only if each ordered tuple $\sigma_1,\ldots,\sigma_D$ admits at most one measurement $(e_1,\ldots,e_D)$ satisfying $e_i(\sigma_j)=\delta_{ij}$. If uniqueness fails, a binary prediction problem with the rule revealed in training gives a fixed positive gain for every $N$.
\end{theorem}

Pfister and Wehner~\cite{PW} ask whether each pure effect can be implemented without disturbing any state on which its outcome is certain. Here uniqueness concerns the outcome probabilities on \emph{other} states, and no restriction on disturbance is imposed. Quantum memory satisfies the simulation property by Frenkel and Weiner~\cite{FW}. Perfect discrimination in dimension $D$ requires $D$ orthogonal rays and fixes the measurement to their projectors. Barnum, Lee and Selby discuss uniqueness for perfectly distinguishable pure states under strong symmetry and the no-restriction hypothesis~\cite{BLS}. Here the tuple has size $D$ and its states need not be pure.

\subsection{Two ways of reading the same index}

Suppose two measurements $e,e'$ distinguish the same tuple but satisfy $e_i(\sigma_*)>e'_i(\sigma_*)$ on some other state. We use this difference on a single input. The $2D$ inputs $(j,b)$, with $1\le j\le D$ and $b=0,1$, are equiprobable. Rule $l$ gives the bit $\mathbf1_{\{j=l\}}$ and rule $*$ gives $1-b$. The prior assigns $0<\varepsilon<1/(D^2+1)$ to $*$ and divides the rest equally among the $D$ other rules. Training reveals the rule.

The $D$ tables of the ordinary rules each score $1/2$ on $*$. Omitting any one costs at least $(1-\varepsilon)/(2D^2)>\varepsilon/2$, more than the most one could gain on the extra rule. Hence $C=1-\varepsilon/2$. The learner stores the state of the given rule and measures $e'$ if the first input is $(i,1)$, or $e$ for any other first input. It answers with the table of the observed index $l$, prepares $\sigma_l$ and uses that table thereafter. Only the first answer on $*$ changes the mean score relative to the classical optimum, giving a total gain of
\[
 \frac{\varepsilon}{2D}\big[e_i(\sigma_*)-e'_i(\sigma_*)\big]>0 .
\]

\subsection{A necessary condition for a persistent lead}

For the converse we assume uniqueness and consider only samples and inputs of positive probability. If $C_{D-1}=C$, adding the best table for any sample to an optimal collection of $D-1$ tables cannot help. Even a learner retaining the full sample then scores at most $C$. It remains to treat $C_{D-1}<C$.

We denote by $\pi_s$ the probability and by $g_s(x,y)$ the conditional score of sample $s$. To locate the gains we use the best fresh score $V_t$ given the first $t$ simulated inputs and answers. The whole history is one measurement, so simulation gives $V_t\le C$. The repeated-input estimate of Sec.~\ref{sec:rate} gives, for $p=\min_xp_x>0$ on the support,
\[
 V_t-V_{t-1}\ge p(A_t-V_{t-1})_+ .
\]
Since $C-V_{t-1}\ge V_t-V_{t-1}$, the sum of positive gains after $T$ is at most $(p^{-1}-1)(C-V_T)$. For nonnegative total gain both the positive gains and the losses therefore sum separately to at most $1/p$. Summing the displayed inequality through $T$ gives $C-V_T\le2/(pT)$.

If a fixed positive lead persists along a sequence $N\to\infty$, this tail bound forces some early round to have gain bounded away from zero. Along a subsequence we may keep that round fixed. In the second half all but $O(\sqrt N)$ rounds have $|A_t-C|\le N^{-1/2}$, by the separate bounds on gains and losses. At each such round the entering states form a tuple, one state per sample averaged over past inputs and answers. By compactness the distance between the closest two of these tuples tends to zero.

Along a further subsequence we obtain joint limits of the early entering states $\rho_s$, the early instrument $E$, the first late instrument $M$ and the averaged channels $\Theta,\Psi$ from just after each of these rounds to just before the next selected round. These families of maps are compact since their values on an affine basis lie in the compact cone segment of heights in $[0,1]$ and the constraints are closed. Averaged channels compose because inputs are independent and only the memory persists. With $\bar E=\sum_{x,y}p_x E_{x,y}$ and the analogous average for $M$, the common entering states of the two late rounds satisfy
\[
 \tau_s=\Theta\bar E(\rho_s),\qquad
 \Phi=\Psi\bar M,\qquad \Phi(\tau_s)=\tau_s .
\]
In this limit the early score exceeds $C$ and the late score equals $C$.

\emph{Reading the late states.}
To read the late states repeatedly, we return each branch to the set of fixed states. Any limit point $\Pi$ of $n^{-1}\sum_{a=0}^{n-1}\Phi^a$ fixes every fixed state of $\Phi$ and maps every state to one, since telescoping gives $\Phi\Pi=\Pi$. For an extreme point $\tau$ of this set, the normalized nonzero branches of $\Pi\Psi M_{x,y}$ are fixed states averaging to $\tau$ with weights
\[
  p_x u(M_{x,y}\tau).
\]
Extremality forces every such branch to equal $\tau$. The instrument can therefore be repeated to give independent records $(x,y)$ with this law.

Comparing empirical frequencies distinguishes any $n$ distinct laws with error tending to zero. Each finite record is one measurement, so for a uniform choice among the $n$ laws simulation bounds success by $D/n$. There can therefore be at most $D$ laws. The error at each length depends only on the law. A convergent subsequence of the measurements guessing among these laws thus gives one measurement identifying the law exactly on every extreme fixed state.

Every $\tau_s$ is a convex combination of extreme fixed states. Reading the law and drawing the answer from its conditional distribution given the fresh input therefore reproduces the late score. Replacing these random answers by the best deterministic tables for the outcomes gives at least $C$ and, by simulation, exactly $C$. The measurement must have $D$ outcomes since $C_{D-1}<C$. We denote their tables by $b_j$.

\emph{Returning to the early answer.}
For a fixed early input $x$, applying $E$, then $\Theta$, then the measurement of the law gives a joint measurement of the early answer $y$ and the index $j$ on $\rho_s$. Its index effects are $G_{x,j}$. On a fresh input the index with tables $b_j$ scores at most $C$ for each fixed $x$ and exactly $C$ on average, hence exactly $C$ for every $x$.

For each $j$ some sample $s_j$ strictly prefers $b_j$ to the others, since otherwise we could drop it. Optimality forces $G_{x,j}(\rho_{s_j})=1$ for every $x$. These index measurements distinguish the same tuple, so by uniqueness the index measurement is independent of $x$. We denote it by $(G_j)$.

For the same fixed $x$ the joint outcome $(y,j)$ also specifies a new table in which just the entry $b_j(x)$ is replaced by $y$. This table still comes from one measurement before the fresh input, so it cannot improve on $C$. The two tables can differ only when the fresh input repeats the early one. With $A_{E,x}$ denoting the early score conditional on $x$, we obtain
\[
 p_x\left[A_{E,x}-\sum_{s,j}\pi_s G_j(\rho_s)
                   g_s(x,b_j(x))\right]\le0 .
\]
Because the index measurement is common to all inputs, summing over $x$ bounds the early score by $C$, a contradiction.

\subsection{Two distinguishable states}\label{sec:smooth}

For $D=2$ uniqueness is equivalent to smoothness of $\mathcal K$, meaning that each boundary point has a unique supporting hyperplane in the affine hull. The link is central symmetry, which follows from the information storage bound~\cite{MK,Frenkel}. The simulation assumption must cover every finite number of outcomes, since one bit can simulate any binary measurement on any state space simply by carrying its outcome.

Using a maximizing state for each outcome, simulation gives $\sum_i\max e_i\le2$ for every measurement. This bound implies that some state $o$ satisfies $f(o)\ge\frac12\max f$ for every nonnegative affine $f$. Otherwise finitely many such constraints would already fail by compactness. Separating the joint range of these $f_i$ from the orthant above their half-maxima would give weights $\lambda_i\ge0$ with
\[
 M=\max_{\mathcal K}\sum_i\lambda_i f_i
       <\tfrac12\sum_i\lambda_i\max_{\mathcal K}f_i .
\]
The effects $\lambda_i f_i/M$ and the remainder would contradict the bound on the sum of maxima. Thus $f(2o-v)\ge0$ for every state $v$ and every such $f$, so $2o-v\in\mathcal K$ by separation.

Two different supporting planes at $v$ now give two effects normalized to one at $v$ and zero at $2o-v$. Conversely, two distinct binary measurements identifying the same ordered pair give distinct supporting planes at the first state, since the value zero at the second fixes the scale.

The square $[0,1]^2$ illustrates why the simulation assumption alone does not ensure uniqueness. A bit suffices to simulate any one measurement~\cite{Frenkel}. In centred coordinates $v,w\in[-1,1]$ the effects have the form $c_i+a_i v+b_i w$. Positivity gives $c_i\ge |a_i|+|b_i|$, and the coefficients sum to $1,0,0$, respectively. With probability $A=\sum_i|a_i|$ the encoder sends a sign of mean $v$ and the decoder outputs $i$ with probability $(|a_i|\pm a_i)/A$ given that sign. The same procedure for $w$ uses weight $B=\sum_i|b_i|$. The remaining probability supplies the fixed masses $c_i-|a_i|-|b_i|$, with zero-weight cases omitted.

Both coordinates distinguish the opposite corners $(0,0)$ and $(1,1)$. For two independent fair bits encoded in the four corners, the learner can read either requested bit exactly~\cite{HL}. It retains that answer by preparing the corresponding diagonal corner. All later accuracies are $3/4=C$. The gain $1/4$ is optimal for every $N$, since even the positive gains sum to at most $(p^{-1}-1)(C-V_0)=1/4$.

\section{Two requests and the quantum bound on Bell correlations}\label{sec:geometry}

For the square the lead on two fair bits persists. For a smooth state space it vanishes at a rate that depends on the geometry. Under the assumptions of Sec.~\ref{sec:beyond} with $D=2$, central symmetry allows us to place the centre at zero and regard the state space as the unit ball of a real normed space $X$.

Training reveals two independent fair bits. Each request independently selects either bit with equal probability. We denote by $J_N^{\rm once}$ the optimal lead from measuring on the first request and repeating the binary answer, and by $J_N^{\mathcal K}$ the unrestricted optimum on this task.

\begin{theorem}\label{thm:geometry}\pdfbookmark[2]{Theorem S2. The ellipsoid criterion}{jump-thm-geometry}
For any one integer $n\ge2$, the following are equivalent.
\begin{enumerate}
\item $\liminf_{N\to\infty}8N J_N^{\rm once}\le1$.
\item The state space is an ellipsoid.
\item $\liminf_{N\to\infty}8N J_N^{\mathcal K}\le1$.
\item $J_n^{\rm once}\le(\sqrt{n^2+1}-n)/4$.
\end{enumerate}
In affine dimension at least two the right side in condition 4 is the \emph{minimum} of $J_n^{\rm once}$ over these systems. In those dimensions an ellipsoid gives $J_N^{\mathcal K}=1/(8N)+O(N^{-3})$. In dimension one both leads vanish. Under any of the four conditions every bipartite Bell experiment with local affine measurements and a nonsignalling assemblage prepared by the other party admits a quantum realization.
\end{theorem}

To infer that the state space is an ellipsoid from either single-measurement condition, we need only central symmetry, all binary affine measurements and the ability to keep one bit. Both conditions bound the optimum over preparations and measurements. The score of a particular learner can be lower.

\subsection{The norm measured by repeated prediction}

We may encode $00,11$ as $x,-x$ and $01,10$ as $y,-y$ even for a strategy that updates the memory. With inputs fixed, the probability of each answer is affine in the initial state, and opposite words require opposite answers. Replacing the pair of states $v,w$ by $\pm(v-w)/2$ therefore preserves each mean score.

On the first request a binary observable has mean $c+f(z)$ on state $z$, with $|c|+\|f\|_*\le1$ in the dual norm. Its constant term cancels between opposite words. If the first request is for the first bit, repeating the answer gives an expected number correct of $N/2+f(Nx+y)/4$. On words with equal bits the first answer counts $N$ times. On words with unequal bits it has zero correlation with every later requested bit. Requesting the other bit first changes $y$ to $-y$. Optimizing the two functionals separately and subtracting the classical score $3N/4$ gives
\begin{align}
 8J_N^{\rm once}
 &=\max_{x,y}
 \{\|Nx+y\|+\|Nx-y\|-2N\}\nonumber\\
 &=\max_{f,g}
 \{N\|f+g\|_*+\|f-g\|_*-2N\}.
 \label{eq:dualread}
\end{align}
Here $x,y$ range over the unit ball and $f,g$ over the dual unit ball. The second line results from optimizing the states first. The first line measures how much the norm increases on average under opposite displacements. In particular $8J_N^{\rm once}=2N\rho_X(1/N)$, where $\rho_X(t)$ is the modulus of smoothness, the largest excess of $(\|x+ty\|+\|x-ty\|)/2$ over one for unit vectors $x,y$. Convexity permits the restriction to unit vectors.

At $N=1$ the formula also has a measurement incompatibility interpretation. The norm ratio for two binary measurements on centrally symmetric state spaces~\cite{BJN} involves the same sum of the norms of the sum and difference, up to normalization. For the underlying comparison of tensor norms and its interpretation in XOR games see Ref.~\cite{ALPSW}.

\emph{Why two requests suffice.} Characterizations of inner product spaces by equality at a single distance have a long history~\cite{AlonsoU,Baronti}. We give an area proof in the coordinates of the two preparations (compare Ref.~\cite{Cook}). With $c=\sqrt{N^2+1}$, we can bound the four lengths obtained by interchanging the preparations. In any plane there are unit vectors $x,y$ maximizing the absolute determinant. Both pairs
\[
  (Nx+y,Ny-x),\qquad (Nx-y,Ny+x)
\]
have determinant $c^2$ times the original one. Dividing each vector by its norm cannot give a pair of larger area than $x,y$. The product of the norms in each pair is therefore at least $c^2$, so the four norms sum to at least $4c$. Applying the first line of Eq.~\eqref{eq:dualread} to $x,y$ in both orders gives
\begin{equation}
 J_N^{\rm once}\ge(\sqrt{N^2+1}-N)/4 .
 \label{eq:areatest}
\end{equation}
This bound holds even at $N=1$. In a Euclidean ball of dimension at least two, Cauchy--Schwarz and the parallelogram identity give the reverse inequality.

Equality in Eq.~\eqref{eq:areatest} requires equality in both the product and the sum estimates, so all four lengths equal $c$. The first pair divided by $c$ again maximizes area. In coordinates $x,y$ this operation rotates the pair by $\phi=\arctan(1/N)$. For integer $N\ge2$ the angle is an irrational multiple of $\pi$. Otherwise $2\cos(2\phi)$ would be a rational algebraic integer as a sum of roots of unity, yet its value $2-4/(N^2+1)$ lies strictly between one and two.

Since every new pair also maximizes area, iteration puts a dense subset of the coordinate circle on the unit sphere. Continuity gives the whole circle and homogeneity fixes the norm on every ray. Every plane thus satisfies the parallelogram identity, which makes the ball an ellipsoid. This proves the equivalence of conditions 2 and 4.

Central symmetry matters because without it the single-measurement gain depends only on the difference body $B=(\mathcal K-\mathcal K)/2$. The two half-differences of opposite preparations range independently over $B$. A linear functional $f$ extends by a constant to an observable in $[-1,1]$ exactly when $\max_{\mathcal K}f-\min_{\mathcal K}f\le2$, or equivalently $\max_B f\le1$. Thus Eq.~\eqref{eq:dualread} holds with $B$ as unit ball, and condition 4 characterizes ellipsoidal $B$. An ellipsoidal $B$ means constant width after an affine transformation. This need not make $\mathcal K$ itself an ellipsoid.

\emph{The large-$N$ criterion.} The second line of the prediction formula relates the lead to the distance of a midpoint from the dual unit sphere. In any plane $Y\subset X^*$, for unit $f,g\in Y$ separated by $\varepsilon$, let $\delta_Y(\varepsilon)$ be the smallest possible value of $1-\|f+g\|_*/2$. Evaluating Eq.~\eqref{eq:dualread} at a minimizing pair gives
\begin{equation}
  8J_N^{\rm once}\ge\varepsilon-2N\delta_Y(\varepsilon).
  \label{eq:curved}
\end{equation}

At $\varepsilon=2/\sqrt{N^2+1}$, equality in Eq.~\eqref{eq:areatest} forces equality in Nordlander's estimate~\cite{Nordlander} for every dual plane. The finite characterization therefore also follows from Alonso and Ben\'itez~\cite{AlonsoFull}, since $\varepsilon/\sqrt{4-\varepsilon^2}=1/N$ and $\arctan(1/N)/\pi$ is irrational for integer $N\ge2$. The direct area proof will also let us control deviations from equality.
In fact $8NJ_N^{\rm once}$ always has a limit, possibly infinite. We show that it equals $L=\liminf_{t\downarrow0}2\rho_X(t)/t^2$. When finite, this lower limit is approached along some sequence $t_j\downarrow0$. For unit $x,y$ and $0<a<1$, the restriction of the norm to a line is given by $F(s)=\|x+sy\|$ on $[-a,a]$. At each interior point we use the step $h_j=t_j F(s)$. Normalizing $x+sy$ in the definition of $\rho_X$ then gives
\[
 \liminf_{h\downarrow0}\frac{F(s+h)+F(s-h)-2F(s)}{h^2}
 \le\frac{L}{F(s)}\le\frac{L}{1-a}.
\]
The bound on the lower second difference quotient implies that $G(s)=F(s)-Ls^2/[2(1-a)]$ is concave. If it fell below a chord $\ell$ on $[u,v]$, then $G-\ell-\delta(s-u)(s-v)$ would still attain a negative minimum in the interior for small $\delta>0$. There the lower second difference quotient of $G$ would be at least $2\delta$, contradicting the bound. Applying concavity at the midpoint and maximizing over the two unit vectors gives $2\rho_X(a)\le La^2/(1-a)$. The full limit is therefore $L$, and Eq.~\eqref{eq:dualread} gives the same limit along $a=1/N$. The case $L=\infty$ is immediate.

Under condition 1 this limit is at most one. For every sufficiently small $\varepsilon>0$ choose $N$ nearest to $2/\varepsilon$, so $N\varepsilon\to2$ and $8NJ_N^{\rm once}\le1+o(1)$. Equation~\eqref{eq:curved} now gives
\[
 \frac{1-o(1)}8\le\frac{\delta_Y(\varepsilon)}{\varepsilon^2}
 \le\frac{1-\sqrt{1-\varepsilon^2/4}}{\varepsilon^2}.
\]
The right inequality is Nordlander's~\cite{Nordlander}. Both bounds tend to $1/8$, so Senechalle's plane theorem~\cite{Senechalle} makes $Y$ Euclidean. Since every dual plane satisfies the parallelogram identity, $X^*$ and hence $X$ are Euclidean. This proves condition 2. In particular every nonellipsoidal ball exceeds the qubit coefficient by a strictly positive amount for all sufficiently large $N$, even with a single measurement.

\subsection{Allowing every subsequent measurement}

On a Euclidean ball of dimension at least two a learner attains the right side of Eq.~\eqref{eq:areatest} with orthogonal unit $x,y$. To bound the gain from arbitrary updates, we reproduce the entire sequence of answers using an initial qubit and an unrestricted record after the first request.

The antipodal preparations lie in a central disk. For each history $h$ of inputs and answers, the probability $e_h(z)$ of its answers with its inputs fixed is an affine effect on this disk. The point $z=(z_1,z_2)$ corresponds to the real qubit state $(\Id+z_1 X_1+z_2 X_2)/2$, where the two matrices are the real Pauli matrices. Each $e_h(z)=c+b\cdot z$ is represented by $E_h=c\Id+b_1X_1+b_2X_2$, a positive contraction since $\|b\|_2\le\min(c,1-c)$. Summing over the next answer recovers the probability of the preceding history, so
\[
 E_\varnothing=\Id,\qquad \sum_y E_{h,x,y}=E_h
\]
for each next input $x$.

With the record available after the first request, the qubit can realize this entire tree of effects~\cite{AO}. At $h,x$ the Kraus operators are $E_{h,x,y}^{1/2}E_h^{-1/2}$ with the inverse on the support. The sum of their $K^\dagger K$ is the support projection, so its complement can be added as a Kraus operator to any branch. Since each child is supported on its parent, the cumulative operator on each realized branch is $E_{h,x,y}^{1/2}$. The extra Kraus operator has probability zero.

The qubit upper bound in Eq.~\eqref{rac:net} allows precisely this enlargement of memory after the first request and therefore gives the same leading term as measuring once. The remaining one-dimensional case is an interval, so a classical bit simulates it by sampling an endpoint with the appropriate probability. This proves condition 3, which implies condition 1 by restriction.

For each $N\ge2$ a nonellipsoidal ball in this class beats the qubit optimum for a \emph{single} measurement. The minimum in Theorem~\ref{thm:geometry} concerns this restricted strategy. Only for sufficiently large $N$, with a threshold depending on the ball, does the argument guarantee a lead above that of a qubit allowed unlimited subsequent memory.

\subsection{Bell experiments with an arbitrary second system}\label{sec:jointbell}

Information causality~\cite{IC} bounds the information retrieved with shared correlations and a message. More general tasks give further constraints~\cite{CCNC}, and even correlations passing any fixed finite level of the Navascu\'es--Pironio--Ac\'in hierarchy can violate information causality~\cite{ICNPA}. Here the prediction bound already fixes the geometry of one isolated memory. We ask what correlations this permits when a distant party prepares ensembles of its states.

Stevens and Busch~\cite{SB} relate CHSH violation to incompatible measurements under a steering hypothesis. Here the optimization runs over all assemblages with a common average state.

Barnum \emph{et al.}~\cite{BBD} obtain quantum correlations from local quantum measurements and no signalling. Our local state space is a ball of arbitrary finite dimension. A nonsignalling assemblage consists of subnormalized local states $(p_{b|y},v_{b|y})$ with $\|v_{b|y}\|_2\le p_{b|y}$, whose sum over outcomes $b$ is the same normalized state for every remote setting $y$. Euclidean balls are the normalized state spaces of spin factors. Their Clifford representation~\cite{MG} allows us to represent the local states and measurements on a Hilbert space, and the steering argument~\cite{HJW,Sainz} realizes all the ensembles on a common purification.

For the local representation we use traceless anticommuting Hermitian unitaries $\Gamma_i$ of a common size $d'$ with $\tr(\Gamma_i\Gamma_j)=d'\delta_{ij}$. One construction uses as many qubits as coordinates, with a Pauli $X$ on qubit $i$, a Pauli $Z$ on every earlier qubit and identities elsewhere. The subnormalized state and affine effect are represented respectively by
\[
  \omega(p,v)=\frac{p\Id+v\cdot\Gamma}{d'},\qquad
  E(c,f)=c\Id+f\cdot\Gamma .
\]
Since $(v\cdot\Gamma)^2=\|v\|_2^2\Id$, the states are positive and affine measurements give quantum measurements. Their trace pairing is $pc+f\cdot v$. For the local states $\omega_{b|y}=\omega(p_{b|y},v_{b|y})$, no signalling gives the common average $\omega=\sum_b\omega_{b|y}$. On the other half of a purification of $\omega$, the effects $(\omega^{-1/2}\omega_{b|y}\omega^{-1/2})^{\mathsf T}$ in Schmidt coordinates realize the assemblage on its support. All the joint probabilities are therefore quantum. This proves the last assertion of Theorem~\ref{thm:geometry}, including the CHSH bound $2\sqrt2$~\cite{Tsir}. The argument requires neither quantum dynamics nor a quantum description of the entire composite.

\emph{The same optimum in a Bell experiment.} The two terms in the prediction optimum also arise for biased settings. For $N\ge1$ the distant setting $i$ takes values $0,1$ with probabilities $N/(N+1),1/(N+1)$, independently of the local fair setting $j$. For outcomes in $\{\pm1\}$, their conditional product mean is $E_{ij}$. The biased CHSH game of Lawson, Linden and Popescu~\cite{Lawson} has winning probability $1/2+W_N/[4(N+1)]$, where
\begin{align}
 W_N&=N(E_{00}+E_{01})+E_{10}-E_{11},\nonumber\\
 \max W_N&=2N+8J_N^{\rm once}.
 \label{eq:biasgeometry}
\end{align}
The maximum in Eq.~\eqref{eq:biasgeometry} ranges over all nonsignalling assemblages on the norm ball and all local binary measurements. A particular composite may allow fewer assemblages.

A binary observable $c+f$ is a mixture of a constant and a centred contraction since $|c|+\|f\|_*\le1$. A constant setting is jointly measurable with the other local setting and gives at most the local bound $2N$. For centred observables $f,g$, the difference of the two subnormalized states steered at each setting has vector part of norm at most one. Pairing these differences with the sum and difference of the local observables gives $W_N\le N\|f+g\|_*+\|f-g\|_*$. The distant party attains both norms by preparing fair antipodal pairs $\pm x$ and $\pm y$ with common average zero. This proves Eq.~\eqref{eq:biasgeometry} by the dual expression for the prediction optimum in Eq.~\eqref{eq:dualread}.

A single state on the maximal nonsignalling product with the dual ball suffices to prepare both pairs. Its value on affine effects is $\Omega((c,f),(d,z))=cd+f(z)$, which is normalized and positive since $c\ge\|f\|_*$ and $d\ge\|z\|$. Measuring $x$ or $y$ on the dual system prepares the respective pair.

The quantum maximum~\cite{Lawson} is $2\sqrt{N^2+1}$. On a purification, applying the two local sign observables to the state gives vectors $u,v$ of length at most one. The remote vectors have the same bound, so Cauchy--Schwarz gives
\[
 W_N\le N\|u+v\|_2+\|u-v\|_2\le2\sqrt{N^2+1}.
\]
A maximally entangled qubit pair with remote observables $Z,X$ and local observables $(NZ\pm X)/\sqrt{N^2+1}$ attains equality. Thus for \emph{one} integer $N\ge2$ the quantum ceiling on $W_N$ over all assemblages gives condition 4 of the theorem and hence a quantum realization of every bipartite distribution considered here.

\emph{Why one request fails.} For ordinary CHSH on polygons, Janotta \emph{et al.}~\cite{Janotta} study maximally entangled states and Takakura~\cite{Takakura} treats the maximal tensor product. A single request does not exclude a regular octagon with vertices $(\cos(k\pi/4),\sin(k\pi/4))$ as the dual unit ball. By convexity the maximum in Eq.~\eqref{eq:dualread} occurs at vertices. Up to interchange, the pairs of lengths $\|f+g\|_*,\|f-g\|_*$ for angular separations $0,\pi/4,\pi/2$ are
\[
 (2,0),\qquad (2,2(\sqrt2-1)),\qquad(\sqrt2,\sqrt2).
\]
This gives $J_N^{\rm once}=(\sqrt2-1)/4$ for every $N$. With $a=\sqrt2-1$, the local observables $f=(1,0)$ and $g=(1,1)/\sqrt2$ and the two steered pairs generated by $x=(1,a)$ and $y=(a,-1)$ give
\[
  (E_{ij})=\begin{pmatrix}1&1\\ a&-a\end{pmatrix}.
\]
The same correlations give $W_1=2\sqrt2$ and $W_2=2+2\sqrt2>2\sqrt5$. The ordinary CHSH maximum alone therefore misses the violation at unequal weights.

\emph{Which weights determine the geometry?}
For positive row weights $a,b$, we use $c=\sqrt{a^2+b^2}$ and $\phi=\arctan(b/a)$ for the length and angle of the weight vector. For $W_{a,b}=a(E_{00}+E_{01})+b(E_{10}-E_{11})$ the argument of Eq.~\eqref{eq:biasgeometry} gives
\begin{align*}
 \max W_{a,b}
 &=\max_{f,g}\big\{a\|f+g\|_*+b\|f-g\|_*\big\}\\
 &=\max_{x,y}\big\{\|ax+by\|+\|ax-by\|\big\},
\end{align*}
over the dual and primal unit balls, respectively. The classical and quantum maxima are $2\max(a,b)$ and $2c$. Swapping the rows and flipping the outcome at the second local setting interchanges the weights.

For $a\ge b$ the same test uses two independent fair requests, with rewards $b$ and $a-b$ for correct answers. On words with equal bits the first answer counts for $a$. On words with unequal bits only the first reward $b$ contributes above chance. Measuring once and repeating therefore gives an optimal excess of $(\max W_{a,b}-2a)/8$ over the classical $3a/4$. Both rewards can be rescaled together to lie in $[0,1]$.

\begin{proposition}\label{prop:angles}\pdfbookmark[3]{Proposition S4. Rotations that force an ellipse}{jump-prop-angles}
In the plane, the ceilings $\max W_{a,b}\le 2c$ for a nonempty family of weights force an ellipse exactly when the rotations by their angles $\phi$ generate an infinite group. In particular, a single pair suffices if and only if $\phi/\pi$ is irrational. In dimension at least three every single pair suffices.
\end{proposition}

Alonso and Ben\'itez~\cite{AlonsoFull} noted the polygon exception for a single angle. For several weights the area proof of Eq.~\eqref{eq:areatest} applies to the pairs $(ax\pm by,ay\mp bx)$. At equality, rotation by $\pm\phi$ in the coordinates of any maximizing pair produces another maximizing pair. An infinite subgroup of the circle is dense, giving the ellipse.

For a rational ratio $b/a=v/u$ in lowest terms, a rational $\phi/\pi$ would make $2\cos(2\phi)=2-4v^2/(u^2+v^2)$ an integer. Since the numerator and denominator of the ratio are coprime, $u^2+v^2$ must divide four, so $u=v=1$. This recovers the integer cases and explains the exception at equal weights.

Conversely, for a finite rotation group there is a multiple $M$ of four such that each angle is an integer multiple of $\alpha=2\pi/M$. The regular $M$-gon of circumradius one as dual unit ball then satisfies every ceiling in the family. As for the octagon, it suffices to check vertex pairs. At separation $j\alpha\in[0,\pi]$ their sum and difference point along vertex radii for even $j$ and edge normals for odd $j$, whenever nonzero. Their weighted norm sum is
\[
  2c\,\frac{\cos(j\alpha/2-\phi)}{r_j},
  \qquad
  r_j=\begin{cases}
  1& j\text{ even},\\
  \cos(\alpha/2)& j\text{ odd}.
  \end{cases}
\]
For odd $j$ the angular difference has magnitude at least $\alpha/2$, so the ceiling holds in both cases. Equality occurs at $j\alpha=2\phi$. Any angle strictly between successive grid angles violates the ceiling for odd $j$ with $j\alpha/2$ at their midpoint. As shown in Sec.~\ref{sec:polygon}, every centrally symmetric planar ball admits one-bit simulation.

In dimension at least three, Chelidze's theorem~\cite{Chelidze} applies to the dual space. At separation $\varepsilon=2b/c$, the ceiling implies $\|f+g\|_*/2\le a/c$ for unit $f,g$. The modulus of convexity therefore satisfies $\delta_{X^*}(\varepsilon)\ge1-\sqrt{1-\varepsilon^2/4}$, which by that theorem makes the space Euclidean. Thus the exception for equal weights can occur only in the plane.

\emph{Quantitative bounds.} In affine dimension at least two, for a finite limiting prediction coefficient we write
$L=\lim_N 8N J_N^{\rm once}$ with $1\le L<\infty$.
For any two unit dual vectors at distance at least $\varepsilon$, the dual expression in Eq.~\eqref{eq:dualread} bounds their midpoint deficit below by $\varepsilon/(2N)-4J_N^{\rm once}/N$. Choosing $N$ nearest to $2L/\varepsilon$ gives a lower limit of at least $1/(8L)$ for the modulus of convexity of $X^*$ divided by $\varepsilon^2$. Theorem~1.1 of Ivanov, Pallares and Troyanski~\cite{IPT} with parameter $1+1/L$ therefore bounds the Banach--Mazur distance of every dual plane from the Euclidean plane by
\[
 d_L=\frac{1+\sqrt2\,k_0(L-1)}{1+k_0(L-1)},\qquad
 k_0=(2+\sqrt2)/2 .
\]
Only one such plane is needed for two centred local settings $f,g$. Equation~\eqref{eq:biasgeometry} at $N=1$ bounds CHSH by $\|f+g\|_*+\|f-g\|_*$. On their span there is a Euclidean norm satisfying $|v|\le\|v\|_*\le d_L|v|$. Applying the parallelogram identity in this norm gives
\begin{equation}
 |S_{\rm CHSH}|\le 2\sqrt2\,d_L .
 \label{eq:robustCHSH}
\end{equation}
Conversely, Eq.~\eqref{eq:robustCHSH} gives a lower bound on the limiting prediction coefficient even for a single measurement. For $2\sqrt2<|S_{\rm CHSH}|<4$ we obtain
\[
 L\ge 1+\frac{|S_{\rm CHSH}|-2\sqrt2}{k_0(4-|S_{\rm CHSH}|)} .
\]

\subsection{Why mere convergence gives no such bound}\label{sec:polygon}

Smoothness alone permits very different rates of decay and CHSH values. The planar balls $\|z\|_r\le1$ for $1<r<\infty$ are smooth, and each admits single-measurement simulation with one bit~\cite{Frenkel}. To see the simulation directly, we can rescale linearly dependent effects in opposite directions until an effect vanishes. Iteration expresses any planar measurement as a mixture of measurements with at most three nonzero effects.

For three effects $e_i$, central symmetry gives $\sum_i\max e_i\le2\sum_i e_i(0)=2$. Since $\sum_i(1-\max e_i)\ge1$, the encoder and decoder can share a random pair of outcomes by omitting outcome $i$ with probabilities $q_i\le1-\max e_i$ summing to one. For every state the desired mass of each singleton is at most the probability that it is available, and every pair is hit surely. These are precisely the flow conditions of Sec.~\ref{flags:sec}. Two distinguishable states exist at opposite coordinate points.

For $1<r<2$, taking the two coordinate vectors in Eq.~\eqref{eq:dualread} gives
\[
 J_N^{\rm once}\ge ((N^r+1)^{1/r}-N)/4
 \sim N^{1-r}/(4r).
\]
These lower bounds decay with arbitrarily small positive powers, even though Theorem~\ref{thm:readout} forces convergence.

For $r\ge2$ we examine two copies of the ball with the maximal nonsignalling tensor product, allowing all normalized bilinear forms positive on pairs of positive effects. With dual exponent $s=r/(r-1)$ and matrix $H=\left(\begin{smallmatrix}1&1\\1&-1\end{smallmatrix}\right)$, the form
\[
 \omega((c,f),(d,g))=cd+2^{-1/r} f^{\mathsf T}Hg
\]
is positive since $\|H\|_{s\to r}\le2^{1/r}$ by interpolation between $\|H\|_{1\to\infty}=1$ and $\|H\|_{2\to2}=\sqrt2$. Here positivity of the local effects means $c\ge\|f\|_s$, $d\ge\|g\|_s$. The coordinate tests give the correlators of Ver Steeg and Wehner~\cite{VSW} and CHSH value $4\cdot 2^{-1/r}$.

To prove optimality it suffices as before to bound $\|f+g\|_s+\|f-g\|_s$ for centred contractions. Concavity of $t^{s/2}$ and subadditivity give the coordinate estimate
\[
 |a+b|^s+|a-b|^s\le2(a^2+b^2)^{s/2}
 \le2(|a|^s+|b|^s).
\]
Summing over coordinates and applying the power mean inequality bounds the value by $2\cdot2^{1/s}=4\cdot2^{-1/r}$. Thus even when each local memory loses its lead in every fixed finite problem, the CHSH value can approach four. We impose no simulation condition on the composite.

\subsection{How close the Bell probabilities are to quantum probabilities}\label{sec:approxball}

For a single fixed $N\ge2$, the area proof also controls deviations from the quantum prediction bound. In affine dimension $n\ge2$, with $c=\sqrt{N^2+1}$ and $\phi=\arctan(1/N)$, we measure the excess over the qubit optimum by
\[
  \eta=\frac{8J_N^{\rm once}-2(c-N)}{c}\ge0 .
\]
An upper bound on the optimum may replace $J_N^{\rm once}$ in this definition. For $m\ge1$ the coverage of the circle is measured by $r_m$, half the largest circular gap between $j\phi$ for $-m\le j\le m$, reduced modulo $\pi/2$. The resulting bounds use
\[
 b_m=(1+4m^2\sqrt\eta)\sec r_m,\qquad
 h=\left\lceil\log_2\frac{n(n+1)}2\right\rceil .
\]
For every $m$ the CHSH value and the Banach--Mazur distance from Euclidean space satisfy
\begin{equation}
 |S_{\rm CHSH}|\le2\sqrt2\,b_m^2,\qquad
 d_{\rm BM}(X,\ell_2^n)\le b_m^{4h}.
 \label{eq:finiteclose}
\end{equation}
For any distribution $P$ obtained from local affine measurements and a nonsignalling assemblage, mixing in the local statistics at the centre gives a quantum distribution
\begin{equation}
 P_{\rm q}(a,b|x,y)=vP(a,b|x,y)+(1-v)c_{a|x}P(b|y),
 \label{eq:visible}
\end{equation}
where $v=b_m^{-4h}$ and $c_{a|x}$ is the local outcome probability at the centre. The total variation distance at each setting pair is at most $1-v$. The rotations are dense, so $r_m\to0$. Choosing $m$ first and then decreasing $\eta$ makes this error arbitrarily small at fixed dimension.

\emph{Controlling the accumulated error in a plane.} In the coordinates of a maximal-area pair, rotations at equality preserve the unit lengths of both columns. Away from equality we normalize after each step. Starting at $U=\Id$, we rotate the columns of the current unit pair $U=[u,w]$ by right multiplication with $R_{\pm\phi}$, using independent fair signs at successive steps. Dividing the rotated columns by their norms $r,s$ gives the next unit pair $U'$. The two possible first columns before normalization are $(Nu\pm w)/c$. By Eq.~\eqref{eq:dualread} their lengths sum to at most $2+\eta$, and likewise for the second columns. Hence $\E[r+s-2\mid U]\le\eta$.

Maximality gives $Z(U)=-\ln|\det U|\ge0$. Its change bounds the squared normalization error $e^2=(r-1)^2+(s-1)^2$. Since $0<r,s\le\sqrt2$, the second derivative of the logarithm gives $\ln r\le r-1-(r-1)^2/4$, and likewise for $s$. Thus $Z(U')=Z(U)+\ln(rs)$ obeys
\[
  \E[Z(U')+e^2/4\mid U]\le Z(U)+\eta .
\]
For $1\le j\le m$ the sum of the signs first reaches $\pm j$ at a stopping time $\tau$ of mean $j^2$. This follows by stopping the squared walk minus the time at $\tau\wedge k$ and taking $k\to\infty$, since the stopped walk is bounded. Summing the last estimate up to the same truncation, dropping the nonnegative final $Z$ and using monotone convergence gives $\E\sum_{k\le\tau}e_k^2\le4\eta j^2$.

By Cauchy--Schwarz on the two unit columns, each normalization changes the operator by at most $e_k$ in the norm from the Euclidean coordinate plane to the given normed plane. Later right rotations preserve this norm. For exit sign $\sigma$ the triangle inequality and Cauchy--Schwarz give
\[
 \E\|U_\tau-R_{\sigma j\phi}\|_{\rm op}
 \le\E\sum_{k\le\tau}e_k
 \le\sqrt{\E\tau\,\E\sum_{k\le\tau}e_k^2}
 \le 2j^2\sqrt\eta .
\]
Each exit sign has probability $1/2$, so conditioning on either sign bounds the norms of both columns of the corresponding deterministic rotation by $1+4j^2\sqrt\eta$. These columns and their negatives, including the initial pair, have angular covering radius $r_m$. Their convex hull contains the disk of radius $\cos r_m$ by projection onto each direction. Every Euclidean unit vector thus has norm at most $b_m$. Its norm times that of its perpendicular companion is at least one by maximality of the initial area. These two estimates give, on every plane,
\[
 b_m^{-1}|z|\le\|z\|\le b_m |z|.
\]
The first expression in Eq.~\eqref{eq:dualread} on the plane of $x,y$ at $N=1$ now gives the CHSH bound in Eq.~\eqref{eq:finiteclose}, since Eq.~\eqref{eq:biasgeometry} identifies the same norm sum with the CHSH maximum.

\emph{From planes to one Euclidean metric.} To control all the probabilities at once, we need one Euclidean norm on the entire space. We give the argument to track the dependence on dimension (compare Refs.~\cite{Passer,Grund}). If every plane has Euclidean distortion at most $d$, the parallelogram identity in each plane bounds
\[
  \frac{\|z+w\|^2+\|z-w\|^2}{2(\|z\|^2+\|w\|^2)}
\]
between $d^{-2}$ and $d^2$ for every nonzero pair. For at most $2^h$ independent symmetric random vectors $Z_i$ with finite second moments, we can pad the family with zeros and combine the sums in pairs. Reversing the sign of either partial sum preserves the law, so the two terms in the numerator have the same expectation. Iterating $h$ times bounds $\E\|\sum_i Z_i\|^2$ between $d^{-2h}\sum_i\E\|Z_i\|^2$ and $d^{2h}\sum_i\E\|Z_i\|^2$.

We seek a Euclidean norm minimizing the ratio $M/a$ of the largest to the smallest value of $\|z\|$ on its unit sphere. A minimizer exists because fixing $a=1$ and bounding $M$ by any feasible value leaves a compact set of quadratic forms. At a minimizer the convex hulls of $uu^{\mathsf T}$ at the maxima and minima must intersect. Otherwise a separating quadratic form takes strictly larger values at the maxima. Adding a small positive multiple of it to the squared Euclidean norm then reduces $M/a$, since compactness keeps the new extrema near the respective sets.

The projectors have trace one, so by Carath\'eodory a common point is a convex combination of at most $n(n+1)/2$ projectors of each kind. It has representations $\sum p_i u_i u_i^{\mathsf T}=\sum q_i w_i w_i^{\mathsf T}$ with $\|u_i\|=M$ and $\|w_i\|=a$. These are the covariances of the sums $\sum\sqrt{p_i}\,G_i u_i$ and $\sum\sqrt{q_i}\,G_i w_i$ for independent standard Gaussians $G_i$. The sums have the same law, so the lower estimate for the first and upper estimate for the second give $d^{-2h}M^2\le d^{2h}a^2$. Thus $M/a\le d^{2h}$. The planar bound gives $d=b_m^2$, proving Eq.~\eqref{eq:finiteclose}.

After rescaling, $|z|\le\|z\|\le d^{2h}|z|$. A steered vector with $\|z\|\le p$ satisfies $|z|\le p$, and a positive affine effect $c+f$ has Euclidean dual norm $|f|\le d^{2h}c$ for its linear part. Replacing $f$ by $d^{-2h}f$ preserves normalization and gives positive effects on the Euclidean ball. Only the deviation from the probability at the centre is rescaled. The quantum realization in Sec.~\ref{sec:jointbell} therefore gives Eq.~\eqref{eq:visible} with $v=d^{-2h}$. Applying the argument to $X^*$ and dualizing gives the same conclusion for $d=d_L$ in Sec.~\ref{sec:jointbell}.

\subsection{Three binary tests for the Bloch ball}\label{sec:threegames}

The game in Eq.~\eqref{eq:dualread} pairs each word with its opposite and so only measures widths. The sample in Sec.~\ref{outlook} breaks this pairing. Its three possible values are a star and the signs $+1,-1$. The star occurs with probability $6/16$ and gives conditional means $(1,0)$ for $(U,V)$. Each sign occurs with probability $5/16$. Given a sign, the odds for $U=+1$ against $U=-1$ are $1:4$, while the sign predicts $V$ with probability $9/10$. The other two mean vectors are therefore $(-3/5,\pm4/5)$.

\emph{The shape.} Choosing any origin in the affine hull of the state space $\mathcal K$, we write
\[
 h(a)=\max_{z\in\mathcal K} a(z),\qquad
 \|a\|=\tfrac12[h(a)+h(-a)]
\]
for a linear functional $a$. The second quantity is a norm on the dual space. As in Sec.~\ref{sec:geometry}, an observable with linear part $a$ takes values in $[-1,1]$ for a suitable offset exactly when $\|a\|\le1$. Both requested signs are fair, so the offsets cancel in the mean score. For fixed slopes $a,b$ the best preparation for each sample maximizes the corresponding linear combination of $a,b$. Since the question is uniform and success is half of one plus the mean correlation, we obtain
\begin{equation}
\begin{aligned}
64(P_\star-\tfrac12)
  =\max_{\|a\|,\|b\|\le1}\big[&6h(a)+h(-3a+4b)\\
                               &{}+h(-3a-4b)\big].
\end{aligned}
\label{eq:parttrain}
\end{equation}
Independent shared randomness averages scores and cannot increase the maximum. Tavakoli \emph{et al.}~\cite{Tav3} use three preparations and two binary measurements to certify particular states assuming a qubit. Here we leave the state space unknown.

Suppose $P_\star\le3/4$. Averaging the expression in Eq.~\eqref{eq:parttrain} over $(a,b)$ and $(-a,-b)$ gives, for unit slopes,
\[
 \|3a+4b\|+\|3a-4b\|\le 10 .
\]
In each plane we choose unit vectors $a,b$ of maximum absolute determinant. The pairs $(3a\pm4b,3b\mp4a)$ have $25$ times this determinant. In each pair the product of the lengths is thus at least $25$. The displayed inequality and its version with $a,b$ interchanged bound the sum of all four lengths by $20$. All four must equal five. As in the proof of Eq.~\eqref{eq:areatest}, dividing either pair by five gives another maximizing pair. This time the angle $\phi$ satisfies $2\cos\phi=6/5$, so $\phi/\pi$ is irrational. Iteration and continuity give the Euclidean circle in these coordinates. The parallelogram identity on each plane makes the dual norm Euclidean.

\emph{The centre.} Adding the two scores for opposite slopes bounded the widths. Subtracting them isolates the odd part of the support function, $d(a)=h(a)-\|a\|$. For every orthonormal pair $a,b$ the average of the two opposite expressions in Eq.~\eqref{eq:parttrain} is $16$. Each is at most $16$, so both equal it. With $u_\theta=a\cos\theta+b\sin\theta$ and $F(\theta)=d(u_\theta)$, subtracting them for the rotated pair gives
\[
 F(\theta+\phi)+F(\theta-\phi)=2\cos\phi\, F(\theta).
\]
There is a unique linear functional on this plane agreeing with $d$ at $u_0$ and $u_\phi$. It obeys the same recurrence, so the two agree at every integer multiple of $\phi$ and hence everywhere on the circle. Homogeneity extends agreement to the plane. Since every pair lies in a plane, $d$ is additive and therefore linear. Thus $h(a)=\|a\|+a(o)$ for a fixed point $o$. A compact convex set is determined by its support function, so $\mathcal K$ is an ellipsoid centred at $o$.

Conversely, on a Euclidean ball the sum of the last two norms in Eq.~\eqref{eq:parttrain} is at most $2\sqrt{9\|a\|^2+16\|b\|^2}\le10$. Orthogonal unit slopes attain equality and give $P_\star=3/4$. In affine dimensions zero and one the optima are $1/2$ and $23/32$, respectively. In the latter case the two absolute values sum to $2\max(3|a|,4|b|)$.

\emph{The dimension.} On the unit ball in $\mathbb R^n$, write $v_i$ for the slope of the observable for bit $i$. The word $\sigma$ consists of independent fair signs. Optimizing its preparation as above gives the random access bound~\cite{ALMO,ManSt}
\[
 \begin{aligned}
 2k(P_k-\tfrac12)
  &=\max_{\|v_i\|\le1}\E_\sigma\Big\|\sum_i\sigma_i v_i\Big\|\\
  &\le \max_{\|v_i\|\le1}\sqrt{\sum_i\|v_i\|^2}=\sqrt k .
 \end{aligned}
\]
Equality requires unit lengths and a constant squared norm of the signed sum. Multiplication by $\sigma_i\sigma_j$ and averaging then gives $2v_i\cdot v_j=0$ for $i\ne j$. Conversely, for $k$ orthonormal directions the preparation $\sum_i\sigma_i v_i/\sqrt k$ attains the bound. The maximum exists by compactness, so the inequality is strict for $n<k$. The last two conditions in Eq.~\eqref{eq:threetests} now give $3\le n<4$. This proves Theorem~\ref{blochtest}. \hfill$\square$

\subsection{What two-level faces can miss}\label{sec:sectors}

In a complex $D$-level system, ruling out $D-2$ members of an orthonormal basis leaves a Bloch ball. The tests of Theorem~\ref{blochtest} identify that ball. We show why even testing every such face cannot by itself identify the whole state space. A face here is a convex subset containing both ends of any segment whose relative interior it meets.

\begin{proposition}\label{prop:extra}\pdfbookmark[3]{Proposition S5. Extra coordinates and proper faces}{jump-extra}
For integers $D\ge3$ and $r\ge1$ there is a state space of affine dimension $D^2-1+r$ satisfying the assumptions of Theorem~\ref{thm:readout} with $D$ messages. It has the same nonsingleton proper faces as the complex $D$-level system. Every perfectly distinguishable ordered $D$-tuple has a unique distinguishing measurement, so the lead vanishes on every fixed finite problem.
\end{proposition}

\emph{Construction.} The extra coordinates must disappear as soon as the density matrix loses rank. The determinant gives precisely this behaviour. We take
\begin{equation}
 \mathcal K_{D,r}=\{(\rho,z):\|z\|_2\le(\det\rho)^{1/D}\}
 \label{eq:extension}
\end{equation}
where $\rho$ ranges over complex $D\times D$ density matrices and $z\in\mathbb R^r$. All affine measurements and positive instruments are allowed as in Sec.~\ref{sec:beyond}. For $A\ge0$, the arithmetic--geometric mean inequality on the eigenvalues of $A^{1/2}\rho A^{1/2}$ gives
\[
 \tr(A\rho)\ge D(\det A\det\rho)^{1/D}.
\]
Minimizing $\tr(A\rho)/D$ over $\det A=1$, $A>0$, gives $(\det\rho)^{1/D}$ as an infimum, by taking $A$ proportional to $(\rho+\epsilon\Id)^{-1}$ and sending $\epsilon$ to zero. This proves concavity and hence convexity of Eq.~\eqref{eq:extension}. The set is compact and has the stated dimension since the point $(\Id/D,0)$ is interior.

Every affine functional has the form $e(\rho,z)=\tr(A\rho)+D u\cdot z$. It is nonnegative exactly when
\begin{equation}
 A\ge0,\qquad \|u\|_2\le(\det A)^{1/D}.
 \label{eq:extrapos}
\end{equation}
Sufficiency follows from the same trace inequality. Necessity follows first at $z=0$, then by taking $\rho$ proportional to $(A+\epsilon\Id)^{-1}$ and choosing $z$ opposite to $u$ at the allowed radius.

If $u\ne0$, a zero of a nonnegative functional requires $\rho$ proportional to $A^{-1}$ and fixes $z$ uniquely by equality in the two inequalities. If $u=0$ and $A\ne0$, its zeros are the ordinary states supported on $\ker A$ with $z=0$. Every nonempty proper face lies in a supporting hyperplane, obtained at a relative interior point of that face. Thus each nonsingleton proper face is a face of an ordinary quantum support face. It too is a support face, since a density matrix dominates a positive multiple of every state on its support. Conversely every proper support subspace occurs by choosing $A$ to project onto its orthogonal complement. All binary effects on such a face extend by zero on the complement, with $u=0$.

\emph{Perfect discrimination.} For any nonzero effect $e$ we have $e\le\tr A$, strictly at full-rank $\rho$. Indeed the eigenvalues $\lambda_i$ of $\rho$ obey
\[
 \det(\Id-\rho)=\prod_i\sum_{j\ne i}\lambda_j
 \ \ge\ (D-1)^D\det\rho .
\]
Applying the trace inequality to $A$ and $\Id-\rho$ proves strictness when $A>0$. For singular $A$, $u=0$ and $\tr A(\Id-\rho)>0$ at full rank. At singular $\rho$, equality requires $\rho$ pure and $A$ supported on its ray. Since the traces of a measurement sum to $D$, perfect discrimination of $D$ states requires $D$ rank-one projections forming an orthonormal basis, and the states must be those rays. Each basis indeed works, with a unique measurement.

\emph{Simulation by $D$ messages.} We verify the stronger requirement that every single measurement can be simulated, even on states with $z\ne0$. Let its effects be $(A_i,u_i)$, so $\sum_i A_i=\Id$ and $\sum_i u_i=0$. We modify the shared list in the proof of Eq.~\eqref{flags:hall}. Write $M$ for the symmetric multilinear polarization of the determinant, normalized by $M(B,\ldots,B)=\det B$. For positive semidefinite matrices,
\begin{equation}
 M(B_1,\ldots,B_D)\ \ge\ \prod_j(\det B_j)^{1/D}.
 \label{eq:polar}
\end{equation}
For completeness, positive definite matrices suffice by continuity. A common congruence reduces $B_D$ to $\Id$ and scales both sides equally. Expansion along $\Id$ gives the average of the $D$ mixed determinants obtained by deleting row and column $j$ in all remaining matrices. Induction from dimension one and the arithmetic--geometric mean inequality give Eq.~\eqref{eq:polar}, since the principal deletions of each $B$ satisfy
\[
 \prod_j\det B^{(j)}
 =(\det B)^D\prod_j(B^{-1})_{jj}\ge(\det B)^{D-1}
\]
by Hadamard's inequality.

The probability of the ordered list $i_1,\ldots,i_D$, allowing repetitions, is
\[
 M(A_{i_1},\ldots,A_{i_D})
 -(u_{i_1}\cdot u_{i_2})\prod_{j=3}^D\|u_{i_j}\|_2 .
\]
It is nonnegative by Eqs.~\eqref{eq:extrapos} and~\eqref{eq:polar}, and sums to one. For a subset $S$ of outcomes put $A=\sum_{i\in S}A_i$, $u=\sum_{i\in S}u_i$. By multilinearity the probability that the entire list lies in $S$ is at most $\det A-\|u\|_2^D$, since $\sum_{i\in S}\|u_i\|_2\ge\|u\|_2$.

Let $h\in[0,\lambda_{\min}(A)]$ satisfy $\det(A-h\Id)=\|u\|_2^D$. Such an $h$ exists by Eq.~\eqref{eq:extrapos}, which also implies that the measurement gives $S$ probability at least $h$ on every state. We need
\begin{equation}
 \det A-\det(A-h\Id)\le h .
 \label{eq:extrah}
\end{equation}
The endpoints $h=0,1$ are immediate. Otherwise write the eigenvalues of $A$ as $h+(1-h)b_j$. Positivity of the complementary effect gives $\det(\Id-A)\ge\|u\|_2^D$, or $\prod_j(1-b_j)\ge\prod_j b_j$.

For independent Bernoulli variables of means $b_j$, let $p_k$ be the probability of $k$ successes. Thus $p_0\ge p_D$, and the arithmetic--geometric mean inequality on the $D$ single-success events gives $p_1\ge D(p_Dp_0^{D-1})^{1/D}\ge Dp_D$. The left side of Eq.~\eqref{eq:extrah} is
\[
 \sum_{k=0}^D p_k h^{D-k}-(1-h)^D p_D .
\]
Compared with $h\sum_k p_k$, only $k=D$ can contribute an excess. It contributes at most $(D-1)h(1-h)p_D$, while $k=1$ saves $(h-h^{D-1})p_1\ge h(1-h)p_1$ because $D\ge3$. This proves Eq.~\eqref{eq:extrah}. Applying the result to complements, every set of outcomes is hit by the list with probability at least its required mass. The flow argument following Eq.~\eqref{flags:hall} therefore completes the simulation. Theorem~\ref{thm:readout} gives the assertion about the lead. \hfill$\square$

\emph{Which pairs are missed.} For a unit vector $w$, the two pure states $(\Id/D,\pm w/D)$ are distinguished by the effect $(1+D w\cdot z)/2$. Each is exposed by the corresponding extremum of this effect. Their midpoint is interior, so no proper face contains them both. They cannot be extended to a perfectly distinguishable $D$-tuple. This distinguishes the hypothesis in Proposition~\ref{prop:extra} from conditions on the faces generated by \emph{all} pairs of pure states~\cite{AHS}.

An additional assumption about how the faces fit together can change the conclusion. Suppose every state is a mixture of perfectly distinguishable pure states and affine symmetries act transitively on ordered tuples of such states of each length. By Barnum and Hilgert~\cite{BarnHil} the state space is a simplex or the normalized state space of a simple Euclidean Jordan algebra. For capacity $D\ge3$, the faces generated by two members of a maximal distinguishable tuple are then segments or balls of dimension $2,3,5$ or $9$. Indeed the two diagonal entries of a trace-one two-by-two block contribute one real parameter, and its off-diagonal entry contributes $1,2,4$ or $8$ in the real, complex, quaternionic or exceptional case. Positivity gives the ball, and the exceptional case occurs only at $D=3$. Under these hypotheses Eq.~\eqref{eq:threetests} on such a face selects precisely the complex $D$-level state space.

\section{Binary classifiers against larger classical memories}\label{sec:linearbits}

A constant lead for $m$ up to a sufficiently small multiple of $D$ already follows from the one-question relation of Anselm \emph{et al.}~\cite{ADGG}. Their success probabilities of at least $3/4$ and at most $2/3$ give a difference of at least $1/12$ with many admissible answers. In a trapped-ion experiment, Kretschmer \emph{et al.}~\cite{KGD} demonstrated a memory advantage for a string of outcomes scored by linear cross-entropy. We prove the bounds here directly for deterministic binary labels. Equation~\eqref{eq:binone} explains why a constant lead against this many bits then requires repeated prediction.

\subsection{A projection on every question}

A binary classifier can still give a constant total lead when the number of classical bits is proportional to the dimension of the quantum memory. We also obtain a lower bound when the number of bits per dimension grows. The learner projects onto the direction of the question and predicts $+1$ only on a successful projection. This favours questions in proportion to a squared overlap. We choose the labels so that this weighting favours $+1$, although averaging over the uncertainty left by a classical message favours $-1$.

\begin{proposition}\label{prop:linearbits}\pdfbookmark[3]{Proposition S6. A binary classifier using repeated projections}{jump-prop-linearbits}
For all sufficiently large $D=2^q$, uniformly for $0<a\le q/32$ and $q\le m\le aD$,
\[
 G(q,m)\ge c\,2^{-5a}
\]
with an absolute $c>0$. A finite deterministic binary classifier attains this lower bound with $O(D(1+a)2^{10a})$ independent labelled examples, even if the classical encoder knows the rule.
\end{proposition}

\emph{Proof.}
We first take a uniform real unit vector $v$ in dimension $D$ and independent standard Gaussian questions $g$ in the same dimension. The label is $h(v\cdot g)$ for a function $h$ taking values $\pm1$. We pass to finite alphabets at the end. For a standard normal variable $Z$ we define
\[
 \eta=2^{-2a-2}\ge D^{-1/16}/4,\qquad
 \epsilon=10^{-4}\eta^{3/2}.
\]

\emph{Choosing the labels.}
We need the positive weighted mean and negative ordinary mean
\begin{equation}
 A=\E Z^2 h(Z)\ge40\epsilon,\qquad
 -2\sqrt\eta\le\mu=\E h(Z)\le-\epsilon .
 \label{eq:linear-moments}
\end{equation}
For the classical bound we need the negative mean to persist under arbitrary shifts if the Gaussian variance is at least $\eta$. We will arrange that $h\le h_+\le1$, where $h_+$ is Lipschitz and
\begin{equation}
 \E h_+(b+\sigma Z)\le-\epsilon
 \quad (b\in\mathbb R,\ \sigma^2\ge\eta).
 \label{eq:linear-smoothing}
\end{equation}

To obtain the sign in Eq.~\eqref{eq:linear-smoothing}, we make the Gaussian average a negative square. With $u=t^2/\eta$, let
\[
 f_0(t)=-(1-2u+u^2/2)e^{-u}.
\]
We have $|f_0|\le1$. Completing the square in the Gaussian integral gives
\begin{align*}
 \E f_0(b+\sqrt\eta Z)
 &=-\frac{(b^2/\eta-9)^2}{162\sqrt3}\,e^{-b^2/(3\eta)},\\
 \E Z^2 f_0(Z)
 &=\eta^{3/2}\frac{1/2+2\eta-\eta^2}{(2+\eta)^{7/2}}
 >100\epsilon .
\end{align*}
The same integration gives $|\E f_0(Z)|\le\sqrt\eta$. Adding independent Gaussian noise preserves the first sign. Thus $f=(f_0-4\epsilon)/2$ has mean at most $-2\epsilon$ for all the shifts and variances in Eq.~\eqref{eq:linear-smoothing}.

On each interval of a regular mesh of width $\delta$, set $h=+1$ on a centred subinterval and $h=-1$ elsewhere, choosing the length to give $h$ the same integral as $f$ there. For any smooth density $r$, subtracting a constant from $r$ on each interval gives
\[
 \left|\int(h-f)r\right|\le 2\delta\|r'\|_1 .
\]
Extend the value $+1$ down to $-1$ by linear ramps of width $\rho$ outside the positive subintervals. Since $\sup f\le1/2$, ramps of width at most $\delta/8$ stay within their mesh intervals. This gives a Lipschitz majorant $h_+$. The added integral is at most $4\rho(\delta^{-1}+\|r'\|_1)$, since the supremum of $r$ on each interval is at most its average plus the integral of $|r'|$ there. For the Gaussian densities in Eq.~\eqref{eq:linear-smoothing}, $\|r'\|_1=\sqrt{2/\pi}/\sigma\le\eta^{-1/2}$. The density $r(t)=t^2e^{-t^2/2}/\sqrt{2\pi}$ has a fixed integrable derivative. Taking
\[
 \delta=c_1\epsilon\sqrt\eta,\qquad \rho=c_2\delta\epsilon
\]
with sufficiently small absolute $c_1,c_2>0$ makes the combined error at most $\epsilon$. This proves Eqs.~\eqref{eq:linear-moments} and~\eqref{eq:linear-smoothing} with Lipschitz constant $L_a=2/\rho=O(\eta^{-7/2})$.

\emph{The component outside the estimated subspace.}
Predicting $-1$ on every question scores $C_0=(1-\mu)/2$. The best improvement given a message $w$ and question $g$ is the positive part of the conditional label mean. We bound it even when the encoder sees $v$.

We put $r=\lceil D^{3/4}\rceil$. For each message of positive probability let $W_w$ be the span of the eigenvectors of $\E[vv^{\mathsf T}\mid w]$ with eigenvalues greater than $1/r$. Its dimension is at most $r$ by the trace. Except with exponentially small probability, the component of $v$ outside this span has squared length at least $\eta$. Indeed, for any fixed $r$-dimensional $W$, write a uniform unit vector as a normalized Gaussian, with independent squared lengths $X,Y$ outside and inside $W$ before normalization. Applying Markov's inequality to $\exp[(\eta Y-(1-\eta)X)/(4\eta)]$ gives
\[
 \Pr(\|P_{W^\perp}v\|^2<\eta)
 \le 2^{r/2}\left(\frac{2\eta}{1+\eta}\right)^{(D-r)/2}.
\]
We enlarge smaller spans to dimension $r$ and sum over at most $2^{aD}$ messages. Since $2\eta=2^{-2a-1}$, the resulting bound is at most $2^{-D/2+(1+a)r}$, even for a randomized encoder. Here $(1+a)r=o(D)$ and $1/\epsilon=O(D^{3/32})$. By Markov's inequality, outside a set of messages of exponentially small probability the conditional probability of this exception is at most $\epsilon/4$.

For such a message, fix the component $g_0$ of the question in $W_w$. Its remaining component $z$ is an independent standard Gaussian in $W_w^\perp$. Consider
\[
 F(z)=\E[h_+(v\cdot(g_0+z))\mid w],
\]
where the expectation is over the posterior of $v$. For each $v$ the variance of $v\cdot z$ is $\|P_{W_w^\perp}v\|^2$. Equation~\eqref{eq:linear-smoothing} therefore gives $\E_z F(z)\le-\epsilon/2$. If $h_+$ has Lipschitz constant $L_a$, Cauchy--Schwarz gives
\begin{align*}
 |F(z)-F(z')|
 &\le L_a\big(\E[(v\cdot(z-z'))^2\mid w]\big)^{1/2}\\
 &\le (L_a/\sqrt r)\|z-z'\|.
\end{align*}

Pisier's Gaussian rotation argument~\cite{Pis} shows that a $K$-Lipschitz function of a standard Gaussian satisfies $\|F-\E F\|_p\le(\pi/2)K\sqrt p$ for even $p\ge2$. By Jensen it suffices to bound the difference on two independent Gaussians $z,z'$. We integrate the derivative along $z\cos t+z'\sin t$ from $0$ to $\pi/2$. At each $t$ the velocity is a standard Gaussian independent of the position, so the derivative has $p$th moment norm at most $K\|Z\|_p\le K\sqrt p$. The triangle inequality gives the estimate, with smooth approximation for Lipschitz functions.

We now choose the moment order $p$ to be the largest even integer below $\epsilon^2 r/(4\pi^2L_a^2)$. This makes the moment norm at most $\epsilon/4$, while
\[
 p\ge c_4\eta^{10}D^{3/4}\ge c_4\,4^{-10}D^{1/8}.
\]
Since $\E_z F\le-\epsilon/2$, Markov's inequality gives $\Pr_z(F>0)\le2^{-p}$ uniformly in $g_0$ and in the retained messages. Including the exceptional messages, the classical improvement over $C_0$ is $o(\epsilon/D)$.

\emph{Learning the direction.}
The sign of $v$ is immaterial to a projection. We can learn the ray from labelled examples because
\[
 \E[h(v\cdot g)gg^{\mathsf T}\mid v]
   =\mu\Id+(A-\mu)vv^{\mathsf T}.
\]
The identity follows by resolving $g$ along $v$ and its orthogonal complement. The learner uses a finite $\tau$-net of the unit sphere with $\tau=10^{-3}\sqrt\eta$. A maximal $\tau$-separated set suffices and has at most $(1+2/\tau)^D$ points by packing balls of radius $\tau/2$. On this net the learner chooses $\widehat v$ maximizing the empirical mean of $h(v\cdot g)(u\cdot g)^2$ over directions $u$.

For each $u$ the absolute value of a summand has the law of $Z^2$. The centred summand $B$ satisfies $\E e^{tB}\le 1+C t^2$ for $|t|\le1/8$ with absolute $C$, by Taylor expansion and $\E[(Z^2+1)^2e^{(Z^2+1)/8}]<\infty$. For $n$ examples, exponential Markov bounds give probability at most $2e^{-c_3 n b^2}$ of error larger than $b=10^{-6}\eta\epsilon$ in any fixed direction, with absolute $c_3>0$. The logarithm of the net size is $O(D(1+a))$ and $b^{-2}=O(\eta^{-5})$. A union bound therefore gives simultaneous errors at most $b$ with failure probability at most $e^{-D}$ using $O(D(1+a)\eta^{-5})$ examples. Comparing with a net point within $\tau$ of $v$, the squared overlap loss is at most
\[
  \tau^2+\frac{2b}{A-\mu}
\]
on success. Since $A-\mu\ge41\epsilon$ by Eq.~\eqref{eq:linear-moments}, $R=\E(v\cdot\widehat v)^2\ge1-10^{-4}\eta$ for large $D$.

\emph{Repeated prediction.}
The learner keeps $\ket{\widehat v}$. On question $g$ it measures the projector $P=zz^{\mathsf T}$ with $z=g/\|g\|$, predicting $+1$ on success and $-1$ otherwise. Averaging the two projected states and then the question gives, for a real density matrix $\rho$,
\begin{align*}
 \E[P\rho P+(\Id-P)\rho(\Id-P)]
 &=\lambda\rho+(1-\lambda)\Id/D,\\
 \lambda&=D/(D+2).
\end{align*}
Here $\E P=\Id/D$ and $\E P\rho P=(2\rho+\Id)/(D(D+2))$, obtained by factoring a standard Gaussian into its independent radius and direction and using the second and fourth moments.

For fixed $v$ the score from changing the prediction to $+1$ on a successful projection is governed by $D\E_g[h(v\cdot g)P]$. Its eigenvalue along $v$ is $A_D=D\E_g[h(v\cdot g)(v\cdot z)^2]$. Since $|h|=1$ and the radius and direction are independent,
\begin{align*}
 |A_D-A|&\le\E_g\big[(v\cdot z)^2|D-\|g\|^2|\big]\\
 &=D^{-1}\E_g|D-\|g\|^2|
 \le\sqrt{2/D}=o(\epsilon).
\end{align*}
By rotational symmetry the other eigenvalues are $B_D=(D\mu-A_D)/(D-1)=\mu+O(D^{-1})$. The expected accuracy on round $t$ therefore satisfies
\begin{align*}
 D(A_t-C_0)&=s_t A_D+(1-s_t)B_D,\\
 s_t&=\lambda^{t-1}R+(1-\lambda^{t-1})/D .
\end{align*}
For $t\le N=\lfloor10^{-4}\eta D\rfloor$ we have $1-s_t\le3\cdot10^{-4}\eta$. For large $D$, $A_D\ge39\epsilon$ and $B_D\ge-3\sqrt\eta$, giving $D(A_t-C_0)\ge 29\epsilon$. The classical improvement is at most $\epsilon/D$ for large $D$.

\emph{Finite alphabets.}
For each allowed $D,a$, we approximate $v$ by a nearest point of a finite sphere net, and truncate and round each Gaussian question to a finite mesh avoiding zero. The weight and questions remain independent and the label function is unchanged. As the meshes shrink and the truncation radius grows, labels agree with the continuous ones with probability tending to one because $h$ has countably many discontinuities. Any finite classical strategy given the weights can be run on the continuous data by rounding first. Its change in accuracy is at most this mismatch probability uniformly over strategies.

We use the same rounding for the training and test draws. There are finitely many draws for fixed $D,a$. Distinct rays in the training net have different empirical scores almost surely. For any fixed sequence of labels a tie is the zero set of a nonzero quadratic polynomial in the training questions. Opposite directions yield the same projector. Thus the selected projector eventually agrees almost surely, and the expected quantum accuracies converge by continuity of the projective operations and bounded convergence. Taking the meshes sufficiently fine leaves a lead of at least $20\epsilon/D$ on each of the $N$ tests. Since $\eta D\ge D^{15/16}/4$, we have $N\ge10^{-4}\eta D/2$ uniformly for large $D$. Summing gives an absolute constant times $\eta^{5/2}=2^{-5a-5}$, as claimed. \hfill$\square$

\emph{Noisy labels.}
Independent training label flips of fixed probability $\nu<1/2$ multiply the population score of each direction by $1-2\nu$. The same moment bound applies to each summand, whose absolute value is unchanged. Reducing the error tolerance $b$ by this factor multiplies the required sample bound by $(1-2\nu)^{-2}$ and gives the same overlap guarantee. As in Sec.~\ref{sec:more-bits-lower}, independent flips on the test also multiply the lead by $1-2\nu$.

\subsection{More than one third of an extra correct prediction}\label{sec:firstclick}

A successful projection can tell the learner when to stop. We make the
projection weak enough that a failed attempt changes the state very little.
Then the first success selects a question with probability nearly
proportional to the squared overlap with the original state.

\begin{proposition}\label{prop:firstclick}\pdfbookmark[3]{Proposition S7. Weak measurement until the first success}{jump-prop-firstclick}
For all sufficiently large $D=2^q$,
\[
 G(q,m)>0.345\qquad(q\le m\le10^{-5}D).
\]
For $a=m/D\le q/14$ and $m\ge q$,
\[
 G(q,m)\ge c\,2^{-2a}
\]
with an absolute $c>0$. Finite deterministic binary classifiers attain
these bounds with $O(D)$ and $O(D2^{3a})$ independent labelled
examples, respectively. The classical encoder may know the rule.
\end{proposition}

\emph{Proof.}
We reserve one of the $D$ levels as a stop flag. In the other $d=D-1$
levels the rule is a uniform unit vector $v$, real for the first bound
and complex for the second. We write $k=1$ or $2$ accordingly. A question
is a Gaussian vector $g$, with $k$ independent real components of
variance $1/k$ in each coordinate. The label is
$h(\sqrt{k}\,|v^\dagger g|)$ for a sign function $h$ on $[0,\infty)$.
We pass to finite alphabets below. For $Z\sim{\cal N}(0,\Id_k)$ put
\[
 \mu=\E h(\|Z\|),\qquad
 A=\E\big[\|Z\|^2 h(\|Z\|)/k\big].
\]
Always answering $-1$ scores $C_0=(1-\mu)/2$. The quantum learner
benefits from $A>0$. To control the classical score we construct a
Lipschitz majorant $h\le h_+\le1$ with
\begin{equation}
 \E h_+(\|b+\sigma Z\|)\le-\epsilon
 \quad (b\in{\mathbb R}^k,\ \sigma^2\ge\eta).
 \label{eq:firstsmooth}
\end{equation}

\emph{The real classifier.}
We choose the interval so that $|Z|$ in this interval accounts for much of $\E Z^2$, yet $\Pr(l\le |Z+b|\le u)<1/2$ for every shift $b$ of a standard normal $Z$. We take $\eta=0.9999$, $\epsilon=0.0002$ and
\[
 h(t)=2{\bf1}_{[l,u]}(t)-1,\qquad l=0.865,\quad u=2.185 .
\]
Let $\varphi,\Phi$ be the standard normal density and distribution
function. Integration by parts gives
\[
 A=4\,[\Phi(u)-\Phi(l)+l\varphi(l)-u\varphi(u)]-1>0.34542 .
\]
We verify that $R(b)=\Pr(l\le|Z+b|\le u)<0.4998$ for every $b$.
For $b>0$, $R'(b)$ has the sign of
$e^{-l^2/2}\sinh(lb)-e^{-u^2/2}\sinh(ub)$. The ratio
$\sinh(ub)/\sinh(lb)$ is strictly increasing since $t\coth t$ is
strictly increasing for $t>0$. Thus the maximizer on the positive
half-line is unique. We bracket it by the two derivative tests below. Since the bracket has half-width $10^{-5}$, the bound on $|R^\prime|$ below puts the maximum within $2\cdot10^{-5}$ of the value at its midpoint.
\begin{align*}
  R'(1.46349)&> 3\cdot10^{-6},&
  R'(1.46351)&<-3\cdot10^{-6},\\
  R(1.46350)&<0.499757,& |R'(b)|&<2 .
\end{align*}
The rational estimates follow from
$R(b)=\Phi(u-b)-\Phi(l-b)+\Phi(u+b)-\Phi(l+b)$.
In both the density and its integral we replace $e^{-t^2/2}$ by
$\sum_{j=0}^{40}(-t^2/2)^j/j!$ with pointwise error at most
$7^{41}/41!$, since all arguments have $t^2/2<7$.
The bounds $0.39894228040<(2\pi)^{-1/2}<0.39894228041$ suffice.
Evenness and the derivative bound now give the claim.

The normal density of variance $s$ has derivative in $s$ of
$L^1$ norm at most $1/s$. Reducing the variance from $1$ to $\eta$
can therefore increase the mean of $h$ by at most
$-\ln\eta<0.000101$. We extend each end of the positive interval by a
linear ramp of width $10^{-6}$ to obtain $h_+$. The increase in the
mean is at most $8\cdot10^{-6}/\sqrt{2\pi\eta}$.
This proves Eq.~\eqref{eq:firstsmooth} at variance $\eta$.
Adding independent Gaussian noise proves it for every larger variance.

\emph{The complex classifier.}
For the second bound we take $\eta=2^{-a-2}$ and
$\epsilon=10^{-5}\eta^2$. With $w=t^2/\eta$ define
\[
 f_0(t)=-\frac{40-48w+9w^2}{40}e^{-w},
 \qquad f(t)=\frac{f_0(t)-4\epsilon}{2}.
\]
Here $|f_0|\le1$. Completing the square with
$B=\|b\|^2/\eta$ gives
\[
 \E f_0(\|b+\sqrt\eta Z\|)
   =-\frac{(4-B/3)^2}{120} e^{-B/3}.
\]
Indeed, after the exponential tilt the two coordinates have variance
$\eta/3$ and mean vector $b/3$. For the weighted mean the variable
$\|Z\|^2/2$ is exponential of mean one. With $z=1+\eta/2$ this gives
\begin{align*}
 \E[\|Z\|^2 f_0(\|Z\|)/2]
   &=\frac{\eta^2(-40z^2+96z-54)}{160z^4}
     \ge \frac{\eta^2}{130},\\
 \E f_0(\|Z\|)&=-\frac{\eta(40z^2-48z+18)}{80z^3} .
\end{align*}
The first inequality uses $1\le z\le9/8$. In the second line $40z^2-48z+18\ge10$ and termwise integration of absolute values gives $|\E f_0|\le1.325\eta$. These bounds keep the mean separated from zero even after rounding the labels.

We turn $f$ into deterministic labels. On each interval of a radial
mesh of width $\Delta$, let $h$ be $+1$ on a centred subinterval
and $-1$ elsewhere, with the same integral as $f$ on that interval.
For any differentiable radial density $r$ the error in its mean is at
most $2\Delta\|r'\|_1$, by subtracting a constant on each interval.
Adding linear ramps of width $\rho\le\Delta/8$ outside each positive
subinterval increases the mean by at most
$4\rho(\Delta^{-1}+\|r'\|_1)$. The ramps fit because $f\le1/2$.
For the radius of $Y=b+\sigma Z$ in the plane,
\[
 \|r'\|_1\le \E\|Y\|^{-1}+\sigma^{-2}\E\|Y-b\|
 \le (2+\sqrt 2)/\sigma .
\]
The first bound follows by differentiating the Gaussian density
times the radial Jacobian. For the inverse radius we integrate the
density bound $1/(2\pi\sigma^2)$ inside the disk of radius $\sigma$
and use $1/\sigma$ outside. The density for the weighted mean at
$b=0,\sigma=1$ also has integrable derivative. Taking
$\Delta=c_1\epsilon\sqrt\eta$ and $\rho=c_2\Delta\epsilon$ with
sufficiently small absolute constants makes the total error at most
$\epsilon$. Thus Eq.~\eqref{eq:firstsmooth} holds, the Lipschitz
constant is $O(\eta^{-9/2})$, and
\[
   A\ge 300\epsilon,\qquad -2\eta\le\mu\le-\eta/24 .
\]

\emph{The subspace identified by a message.}
We give the encoder $v$. For a message $w$ of positive probability
let $W_w$ span the eigenvectors of $\E[vv^\dagger\mid w]$ whose
eigenvalues exceed $1/r$, where $r=\lceil d^{27/28}\rceil$. Its
dimension over the chosen field is at most $r$. For this estimate we enlarge each fixed
subspace to dimension $r$ and write a uniform vector as
a normalized Gaussian. The squared lengths $X,Y$ outside and inside
the subspace before normalization are independent chi-squared
variables with $k(d-r),kr$ degrees of freedom after a common rescaling.
Markov's inequality applied to
$\exp[(\eta Y-(1-\eta)X)/(4\eta)]$, followed by a union bound, gives
\[
 \Pr_{v,w}\big(\|P_{W_w^\perp}v\|^2<\eta\big)
 \le 2^m\,2^{kr/2}
       \left(\frac{2\eta}{1+\eta}\right)^{k(d-r)/2}.
\]
For $k=1$, the logarithm is at most
$10^{-5}D\ln 2-0.000025(d-r)+O(r)$.
For $k=2$ it is at most $[-d+a+(a+2)r]\ln2$.
Both bounds are at most $-c d$ for some $c>0$ and all large $d$. The probability on the left averages over the random message as well as $v$. By Markov's inequality, except on messages of exponentially small total probability, the posterior probability of the exceptional vectors is at most $\epsilon/4$.

We condition on a remaining message $w$ and the component of $g$ in $W_w$.
The other component has independent standard real Gaussian
coordinates after multiplication by $\sqrt{k}$. As a function of
these coordinates the posterior mean
$F=\E[h_+(\sqrt{k}|v^\dagger g|)\mid w,g]$ has mean at most
$-\epsilon/2$ by Eq.~\eqref{eq:firstsmooth}. Its Lipschitz constant is
at most $\operatorname{Lip}(h_+)/\sqrt r$, by Cauchy--Schwarz and
the definition of $W_w$. The Gaussian rotation argument of Ref.~\cite{Pis} used above gives, for an absolute $c_3>0$,
\[
 \Pr(F>0)\le
 \exp\left(-\frac{c_3\epsilon^2 r}{\operatorname{Lip}(h_+)^2}\right).
\]
For the complex classifier the exponent in magnitude is at least $c_4 d^{27/28}\eta^{13}\ge c_5 D^{1/28}$ for absolute $c_4,c_5>0$.
For the real classifier it is at least a constant times $d^{27/28}$.
Since only a positive conditional mean can improve on always
answering $-1$, the classical improvement is smaller than every
inverse power of $d$, uniformly in the stated ranges.

\emph{Learning the direction.}
The training examples are independent copies of the question and its
label $\Lambda$ conditional on $v$. Rotational invariance gives
\[
 \E[\Lambda gg^\dagger\mid v]=\mu\Id+(A-\mu)vv^\dagger .
\]
We take $\xi=10^{-5}$ in the real case and $\xi=10^{-5}\eta$ in the
complex case. On a sphere net of radius $\sqrt{\xi/4}$ we choose
$\widehat v$ maximizing the empirical mean of
$\Lambda|u^\dagger g|^2$ over net points $u$. Its population score
is $\mu+(A-\mu)|u^\dagger v|^2$. Each summand is bounded in absolute
value by a variable with law $\chi_k^2/k$. Taylor expansion of its
centred moment generating function near zero gives
$\E e^{t(X-\E X)}\le e^{Ct^2}$ uniformly for $|t|\le1/8$.
We write $B=A-\mu$ and let $E$ denote the difference of the empirical and population matrices. On a separate $1/4$-net with at most $9^{kd}$ points, the probability of any quadratic form exceeding $B\sqrt{\xi}/16$ in absolute value is at most $2\cdot9^{kd}\exp(-c'n B^2\xi)$ for $n$ examples. On its complement $\|E\|\le B\sqrt{\xi}/8$, since moving a unit vector by at most $1/4$ changes its quadratic form by at most $\|E\|/2$.

Let $t,t_0$ be the sines of the angles to $v$ of the empirical maximizer and a nearest point of the original fine net. Comparing their empirical scores gives
\[
 B(t^2-t_0^2)\le2\|E\|(t+t_0).
\]
Indeed the trace norm of the difference of the two projectors is at most $2(t+t_0)$ by comparison with $vv^\dagger$. Hence $t\le t_0+2\|E\|/B\le3\sqrt{\xi}/4$. With $O(d/(B^2\xi))$ examples the failure probability is at most $e^{-d}$, so $R=\E|\widehat v^\dagger v|^2\ge1-\xi$. This takes $O(d)$ examples in the real case and $O(d\,2^{3a})$ in the complex case.

\emph{Weak readout up to the first success.}
The learner starts with $\ket{\widehat v}$. We put $z=g/\|g\|$, $P=zz^\dagger$,
$\lambda=\xi$ and $u=1-\sqrt{1-\lambda}$. Until a success the two
Kraus operators on the active subspace are
\[
 K_-=\Id-uP,\qquad K_+=\sqrt\lambda\ket{\mathrm{stop}}\langle z|.
\]
They sum in squared norm to the identity since $2u-u^2=\lambda$.
On the stop level we use a separate Kraus operator that preserves the
flag and answers $-1$. Thus only the first success gives a prediction
of $+1$, and the flag requires no further memory.

The probability of staying active for one more step is
$s=1-\lambda/d$, independent of the entering state after averaging
over the question. For a density matrix $\omega$ over
the chosen field, the spherical fourth moments give, with $j=2/k$,
$\E P\omega P=(j\omega+\Id)/(d(d+j))$.
Consequently, conditional on staying active, the averaged state
changes by the channel
\[
 \frac{\E K_-\omega K_-^\dagger}{s}
 =\kappa\omega+(1-\kappa)\Id/d,\qquad
 \kappa=1-\frac{u^2}{(d+j)s}.
\]
At step $t$ the conditional mean squared overlap with $v$ is
$R_t=\kappa^{t-1}R+(1-\kappa^{t-1})/d$.
The accumulated overlap loss, weighted by the first success law, is
\begin{align*}
 Q&=\sum_{t\ge1}(1-s)s^{t-1}(1-R_t)\\
 &\le 1-R+\frac{s}{1-s}(1-\kappa)
 \le \xi+u^2/\lambda\le2\xi .
\end{align*}

The matrix $d\,\E_g[\Lambda P\mid v]$ has eigenvalue $A_d$ along
$v$ and eigenvalue $B_d=(d\mu-A_d)/(d-1)$ on its complement.
Independence of the Gaussian radius and direction implies
\[
 |A_d-A|\le\E\big[|d-\|g\|^2|\,|v^\dagger z|^2\big]
 \le\sqrt{2/(kd)} .
\]
The gain on round $t$ over the negative answer is therefore
$(1-s)s^{t-1}[A_d R_t+B_d(1-R_t)]$. With
$N=\lceil10d/\lambda\rceil$ the total is at least
\[
 (1-e^{-10}-Q)A_d-Q|B_d| .
\]
In the real case $A_d>0.3454$ for large $d$, $|B_d|\le1$ and
$Q\le2\cdot10^{-5}$, giving more than $0.3453$.
In the complex case $A_d\ge299\epsilon$, $|B_d|\le3\eta$ and
$Q\le2\cdot10^{-5}\eta$, giving more than $290\epsilon$.
The classical improvement summed over these polynomially many
questions is $o(1)$ and $o(\epsilon)$, respectively.

\emph{Finite problems.}
For each fixed $d,m$, we round $v$ to a finite sphere net and truncate
and round $g$ to a finite mesh avoiding zero. We use the independent
pushforward laws and the same deterministic label. Under this coupling
the probability of a label change tends to zero since the radial
discontinuities are countable. A classical strategy can round first,
so this bounds its accuracy change uniformly over all encoders and
decoders. In the fixed training net, two distinct rays almost surely
have different empirical scores. For each fixed label sequence a tie
is the zero set of a nonzero real quadratic polynomial in the training
questions. Coincident rays give the same projector. Thus the learned
projector eventually agrees almost surely, and all test operations
are continuous away from zero questions. Bounded convergence for the
finite training and test lengths gives the desired finite problems,
retaining both strict margins. \hfill$\square$

\subsection{Arbitrarily many bits per dimension}\label{sec:unbounded}

The preceding concentration estimate reaches $m/D=q/14$. For still larger messages, one prediction suffices for a lower bound of exponential order. We change the score near the hyperplane perpendicular to $v$. Answering positively can benefit the classical learner only where a nonnegative function is both small and sharply curved.

\begin{proposition}\label{prop:alltail}\pdfbookmark[3]{Proposition S8. The lower bound for arbitrarily large memories}{jump-prop-alltail}
For all sufficiently large $D=2^q$ and every $a=m/D\ge q/14$,
\[
 G(q,m)\ \ge\ cD^{-4}2^{-21m/[2(D-1)]}\ge c\,2^{-67a}.
\]
The problem may have a one-round test with binary answers.
\end{proposition}

\emph{Proof.}
For this one prediction we use all $D$ levels. The vector $v$ is uniform on the unit sphere in $\mathbb R^D$ and $g$ is an independent standard Gaussian vector in that space. Here training reveals $v$. Answering $-1$ scores $1/2$. Switching to $+1$ changes the score by
\[
 f(v\cdot g),\quad f(t)=\tfrac14[(t/\delta)^2-2]e^{-t^2/(2\delta^2)},
 \quad 0<\delta<1/4.
\]
Both scores lie in $[0,1]$. On the state $\ket v$ the projection onto $g$ succeeds with probability $Z^2/(Z^2+Y)$, where $Z=v\cdot g$ is standard normal and $Y$ is an independent $\chi^2_{D-1}$ variable. We predict $+1$ on success. Gaussian integration gives
\[
 \E[Z^2 f(Z)]=\frac{\delta^3(1-2\delta^2)}
 {4(1+\delta^2)^{5/2}} .
\]
Replacing $1/(Z^2+Y)$ by $1/Y$ in the gain makes an error at most $\E[Z^4|f(Z)|]\E[Y^{-2}]=O(\delta^5/D^2)$ by scaling $Z=\delta u$ in the integral. Here $\E Y^{-1}=1/(D-3)$ and $\E Y^{-2}=1/[(D-3)(D-5)]$. The gain is at least $c'\delta^3/D$.

\emph{A bound for every classical message.}
We denote the message by $w$ and let $\varphi_\delta$ be the centred normal density of variance $\delta^2$. The posterior determines a smooth nonnegative function
\[
 P(g)=\E[\varphi_\delta(v\cdot g)\mid w].
\]
Since $\|v\|=1$, the Laplacian in $g$ differentiates the density twice in its scalar argument. Thus
\begin{equation}
 \E[f(v\cdot g)\mid w,g]
 =\frac{\sqrt{2\pi}\delta}{4}\big(\delta^2\Delta P(g)-P(g)\big).
 \label{eq:curvature}
\end{equation}
The classical improvement is at most the mean positive part of Eq.~\eqref{eq:curvature}. With $z$ an independent standard Gaussian vector put $H(t)=P(g\cos t+z\sin t)$. Then
\[
 \E_z H''(0)=\Delta P(g)-g\cdot\nabla P(g)\ge\Delta P(g),
\]
because $P$ is nonincreasing along rays. Convexity bounds the positive part of the mean by the mean of the positive part. Averaging over rotations of $(g,z)$ then bounds the improvement by a constant times $\delta\,\E\int_0^{2\pi}(\delta^2 H''-H)_+\,dt$.

For any nonnegative $C^3$ function on the circle we have
\begin{equation}
 \int(\delta^2 H''-H)_+
 \le 2\delta^3\int|H'''|.
 \label{eq:arcs}
\end{equation}
On each component of $H''>0$ let $M=\sup H''$. The integrand can be positive only in the subinterval where $H<\delta^2 M$, since $H$ is convex on that component. Removing at most $\delta$ from each end of this subinterval costs at most $2\delta M$ in the integral of $H''$. On the remainder the secants of length $\delta$ to the left and right bound $|H'|$ by $\delta M$, so the integral of $H''$ there is at most $2\delta M$ as well. The contribution is at most $4\delta^3 M$. Since $H''$ goes from zero up to $M$ and back to zero, each component accounts for at least $2M$ of the variation of $H''$. Summing gives Eq.~\eqref{eq:arcs}.

\emph{Overlap of two vectors given the same message.}
Let $v,v'$ be independent posterior draws given $w$ and put $r=v\cdot v'$. The joint density at zero of the two projections with independent Gaussian noises of variance $\delta^2$ gives
\[
 \E_{g,z}[H(t)H(s)]
 =\frac1{2\pi}\E_{v,v'\mid w}
 \big[(1+\delta^2)^2-r^2\cos^2(t-s)\big]^{-1/2}.
\]
For $j=2,3$, differentiating $j$ times in each variable and then setting $t=s$ bounds $\E_{g,z}|H^{(j)}(t)|^2$ by $C\E_{v,v'\mid w}(1-r^2)^{-7/2}$. Indeed the denominator inside the power is $(1+\delta^2)^2-r^2+r^2\sin^2(t-s)$, so only the first $j$ powers of $\sin^2(t-s)$ contribute to the derivative. For each fixed $\delta>0$ the Gaussian moments justify differentiation.

For fixed $v$ and $0<u\le1/2$, the two spherical caps $\sqrt{1-r^2}\le u$ have uniform measure at most $(2u)^{D-1}$, by projection onto the equatorial ball of radius $u$ with surface area factor at most $(1-u^2)^{-1/2}$. The posterior density relative to uniform measure is at most $1/\Pr(w)$. Hence for the posterior pair, after averaging over $w$,
\[
 \Pr(\sqrt{1-r^2}\le u)\le\min\{1,2^m(2u)^{D-1}\}.
\]
Integrating this bound on either side of $u=2^{-1-m/(D-1)}$ gives $\E(1-r^2)^{-7/2}\le C2^{7m/(D-1)}$ for $D\ge10$. Thus Cauchy--Schwarz and Eq.~\eqref{eq:arcs} bound the classical gain by $O(\delta^4 2^{7m/[2(D-1)]})$. Choosing
\[
  \delta=c_* D^{-1} 2^{-7m/[2(D-1)]}
\]
with a sufficiently small absolute $c_*$ makes this at most half the quantum gain. For $a\ge q/14$, $4q+21m/[2(D-1)]\le67a$ once $D$ is sufficiently large.

For fixed $D,m$ we pass to finite alphabets as in Proposition~\ref{prop:linearbits}. The continuous scores and the projection probabilities converge almost surely under rounding. Every classical strategy on the rounded data is available before rounding, with score difference at most the mean absolute change of $f$. Thus the bound survives on a sufficiently fine finite mesh. \hfill$\square$

\emph{Correct predictions with deterministic labels.}
The two scores above can equivalently be replaced, up to a common additive term, by accuracies for a sign in $\{-1,+1\}$ with conditional mean $f(v\cdot g)$. Both scores change by $-f(v\cdot g)/2$, which cancels in the lead. We can even give the classical learner the entire deterministic rule.

We first approximate the finite marginals by rational ones and replicate atoms to obtain uniform rows and columns. We duplicate each row and column further so the resulting table has $L$ rows and $K$ columns. Before drawing the signs the extra row and column indices give only independent private randomness, so the optimal classical score is unchanged.

In each cell we independently draw a sign of the specified mean. For each fixed classical encoder and decoder, and for the given quantum strategy, the expected accuracy on the resulting table concentrates about its original value. The probability of a deviation exceeding $\xi$ is at most $2e^{-2LK\xi^2}$ by Hoeffding's inequality. There are at most $2^{mL+2^mK}$ deterministic classical strategies. For fixed $m,\xi$ and sufficiently many replications, the union bound gives a single table preserving all scores to within $\xi$. We choose $\xi$ smaller than a quarter of the proved gap.

The training sample can reveal the row. If two rows define the same rule, the quantum learner may instead use the better preparation for that rule. A finite labelled sample can identify the rule with arbitrarily high probability by seeing every column. Its size in this reduction need not be economical.

\subsection{The number of bits for a prescribed lead}
For $a=m/D$ above a sufficiently large constant, Sec.~\ref{sec:lattice} and Propositions~\ref{prop:firstclick} and~\ref{prop:alltail} give
\[
 c\,2^{-67a}\le G(q,m)\le C\,2^{-a}.
\]
The lower estimate holds for every $m\ge q$, improving to $c\,2^{-2a}$ for $a\le q/14$. This proves the exponential order in Eq.~\eqref{tail} of the article. The exact exponents are open. At every fixed ratio $a>0$, $G(q,\lfloor aD\rfloor)=\Theta_a(1)$ by the first rounding estimate. Hence a bounded ratio on any subsequence precludes convergence to zero, while a diverging ratio suffices.

For the tolerance $b$ of Eq.~\eqref{eq:fixedtolerance} these bounds yield, uniformly for large $q$,
\begin{equation}
 m_b(q)=\Theta\big(2^q\ln(1/b)\big),\qquad 0<b\le0.345 .
 \label{eq:smalltolerance}
\end{equation}
Indeed, decreasing $c$ to at most one, take $0<b\le c^2/4$ and $a=\log_2[c/(2b)]/67$. Then $a\ge\log_2(1/b)/134$ and $G(q,\lfloor aD\rfloor)\ge2b$. Conversely, the upper bound gives $G\le b$ as soon as the classical bit count satisfies $m\ge D\max\{c_0,\log_2(C/b)\}$ with $c_0$ large enough. For the remaining interval up to $0.345$ the first part of Proposition~\ref{prop:firstclick} supplies the uniform lower bound $10^{-5}D$, and $\ln(1/b)$ stays bounded. In particular a tolerance $q^{-s}$ for fixed $s>0$ costs $\Theta_s(D\ln q)$ bits. No finite number suffices at zero tolerance.

%% file: advantage.tex
\begin{figure}[!htbp]
\centering
\begin{tikzpicture}[x=15.3cm,y=14cm,font=\footnotesize,>=Stealth]
\foreach \y in {-.05,.05,.10,.15}{\draw[black!14] (0,\y)--(.42,\y);
\node[left] at (0,\y) {$\y$};}
\draw[->] (0,-.062)--(0,.188);
\draw[->] (0,0)--(.44,0);
\node[left] at (0,0) {$0$};
\foreach \x in {.1,.2,.3,.4}{
 \draw (\x,0)--++(0,-.003);
 \node[below] at (\x,-.057) {$\x$};}
\draw[blueQ,very thick,domain=0:.426,samples=60] plot (\x,{sqrt(2/pi)*\x-\x*\x});
\draw[orangeC,very thick,domain=0:.426,samples=60] plot (\x,{sqrt(2/pi)*exp(-1)*\x-\x*\x});
\fill[blueQ] (.398942,.159155) circle (1.7pt);
\fill[orangeC] (.146763,.021539) circle (1.7pt);
\node[blueQ] at (.193,.158) {First prediction};
\node[orangeC] at (.241,.045) {Prediction $d$};
\node[rotate=90] at (-.066,.064) {Gain $bd(A_t-C_0)$};
\node at (.21,-.102) {Scaled amplitude $b\sqrt{p_t d}$};
\end{tikzpicture}
\caption{\label{fig:rare}Gain over the accuracy $C_0$ of always answering $-1$, for known weights ($r=1$) and full transfer ($c=0$). Here $A_t-C_0=-bp_t+\sqrt n\,\alpha\,\delta_t\sqrt{p_t(1-p_t)/d}+O(1/d)$. As $d\to\infty$ with $1\ll\theta\ll\sqrt d$ and $x=b\sqrt{p_td}$ fixed, the scaled gain tends to $\sqrt{2/\pi}\,x-x^2$ in the first prediction and to $\sqrt{2/\pi}\,x/e-x^2$ in prediction $d$. The best scaled amplitude falls from $0.399$ to $0.147$, and keeping the initial value would cost accuracy by round $d$.}
\end{figure}
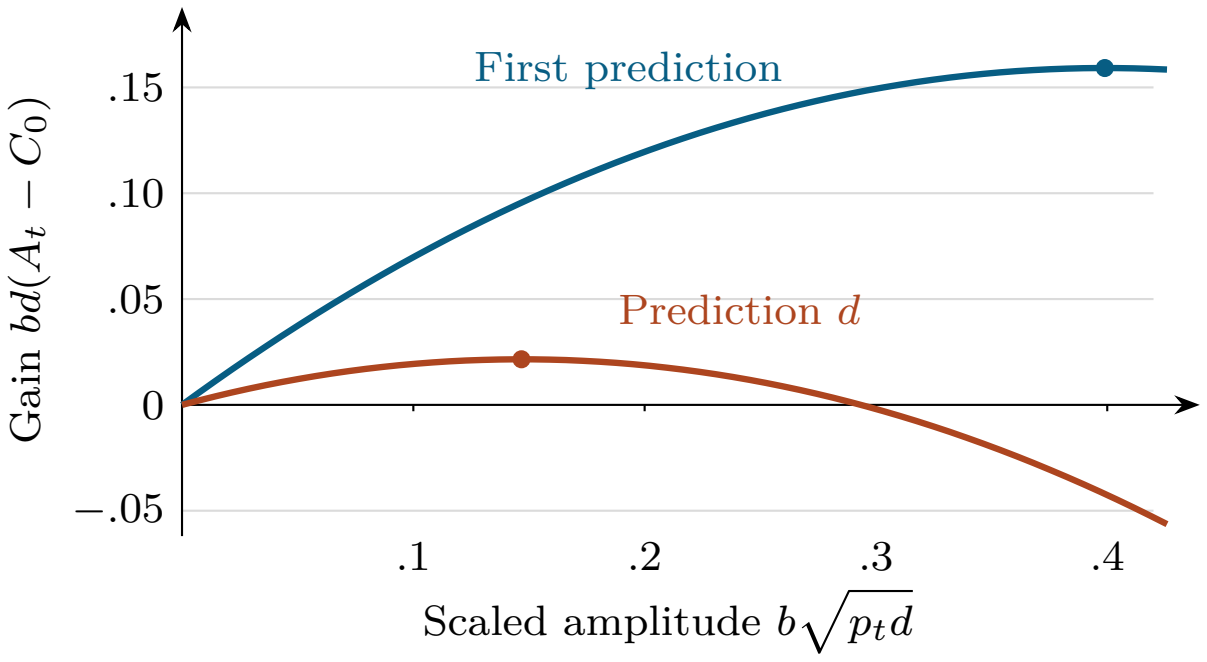